\documentclass[aps,onecolumn,preprintnumbers,nofootinbib,notitlepage]{revtex4-1}
\usepackage[a4paper, hdivide={1.91cm,,1.165cm}, vdivide={1.83cm,,3.8cm}]{geometry}
\usepackage{textcomp} % text version of symbols in TS1, e.g. \textrightarrow{}
\usepackage[dvipsnames]{xcolor}
\usepackage{graphicx,slashed,hyperref,float,tcolorbox}
\usepackage[export]{adjustbox}
\usepackage{amstext,amssymb}
\usepackage{bm}
\usepackage{ulem}

\usepackage{tikz}
\usetikzlibrary{decorations.pathmorphing,decorations.markings,arrows.meta,positioning,calc}
\tikzset{
  fermion/.style={thick, postaction={decorate},
    decoration={markings, mark=at position 0.55 with {\arrow{Stealth[length=2mm]}}}},
  phonon/.style={thick, dashed},   % scalar line
  vertex/.style={fill=black},
  blob/.style={circle, draw, thick, fill=gray!20, inner sep=1.5pt}
}

\usepackage[intlimits]{amsmath}
\usepackage{caption}
\usepackage{fancyhdr}
\newif\ifshowcitations\showcitationsfalse%
\newif\ifshowlinks\showlinksfalse%
\usepackage{xcolor}
\usepackage{ragged2e}
\usepackage{multirow}
\usepackage{booktabs}

\newcommand{\mchi}{m_\chi}
\newcommand{\mHe}{m_{\rm He}}

\newcommand{\vmin}{v_{\min}}

\ifshowlinks%
  \usepackage[
         colorlinks=true,
         urlcolor=blue,       % \href{...}{...} external (URL)
         ]{hyperref}
  \newcommand*{\inspireurl}[1]{\\\href{#1}{INSPIRE-HEP entry}}
\else
  \makeatletter
  \newcommand*{\inspireurl}[1]{\@bsphack\@esphack}
  \makeatother
\fi
\ifshowcitations%
  \newcommand*{\citations}[1]{\\* #1}
\else
  \makeatletter
  \newcommand*{\citations}[1]{\@bsphack\@esphack}
  \makeatother
\fi

\begin{document}
\title{
Low recoil energy direct detection of dark disk and solar system \\trapped dark matter}
\author{Raghuveer Garani}
\email{garani@iitm.ac.in}
\affiliation{Centre for Strings, Gravitation and Cosmology, Department of Physics, Indian Institute of Technology Madras, Chennai 600036, India}

\author{Thomas Hambye}
\email{thomas.hambye@ulb.be}
\affiliation{Service de Physique Th\'eorique  Universit\'e Libre de Bruxelles, Boulevard du Triomphe, CP225, 1050 Brussels, Belgium}

\author{Jorge Pe\~narrubia}
\email{jorpega@valer-f.es}
\affiliation{Institute of Corpuscular Physics (IFIC), CSIC–Universitat de València, 46980 Paterna, Valencia, Spain}
\affiliation{VALER, Calle Mayor, 83, 1, 12001 Castellón de la Plana, Spain}
\affiliation{Institute for Astronomy, University of Edinburgh, Royal Observatory, Blackford Hill, Edinburgh EH9 3HJ, UK}

\begin{abstract}
Particles from the Milky-Way halo are not the only dark matter (DM) particles that could cross the earth and be observed in direct detection experiments.  In this work we consider detecting two extra populations that have the specificity to have lower velocities: DM from a potential dark disk and DM that, streaming through the solar system, is gravitationally captured into highly eccentric heliocentric orbits, forming a quasi steady state population.
Particles captured from the Galactic DM halo contribute little to the local DM density at Earth, $\rho_{\rm tr}\simeq1.9\times10^{-3}\rho_{\rm MW}$. In contrast, the density of particles captured from a dynamically cold, co-rotating dark disk can be comparable to that of the Galactic halo, $\rho_{\rm tr}\sim\rho_{\rm MW}$.
 The trapped and dark-disk particles reach the Earth with typical speeds of $\sim30~{\rm km\,s^{-1}}$, an order of magnitude below the velocity of the halo dark matter particles. As a result the direct detection rate, which scales as the inverse of the velocity,  raises by a factor of $8$--$9$ for equal densities. 
The low kinetic energies of sub-GeV DM particles prevent them from  being detectable in current direct detection experiments, but such particles can excite phonons and rotons in superfluid $^4$He. We compute the corresponding rates from the dynamic structure factor of liquid $^4$He measured by neutron scattering. All in all for a light mediator and for masses between $\sim 30$~MeV and 0.5~GeV, we show that these 2 populations can increase the number of expected events,  and hence dark matter discovery sensitivities, by more than an order of magnitude. Instead, for a heavy mediator they do not dominate the overall signal, but still can lead to observable signals, being dominant for low recoil energies.
\end{abstract}

\maketitle

\section{Introduction}

In the milky way about 90\% of the matter is made of dark matter (DM). It forms a halo which extends itself well beyond where most of the visible matter is, i.e. well beyond the Milky way luminous disk (hereafter referred to as the `standard halo').
Any time, it is expected that DM particles from this halo would cross the earth, opening the possibility that it would be directly detected from its interaction with ordinary matter in earth based detectors~\cite{Cirelli:2024ssz, ParticleDataGroup:2026mpi}.
In addition to the standard halo, the local DM phase-space distribution may contain other dynamically distinct components.
With available \textit{Gaia} data their study is now becoming a data-driven field. Examples are the radially anisotropic debris of the \textit{Gaia}-Enceladus merger~\cite{Necib:2018iwb,Evans:2018bqy}, DM from the Large Magellanic Cloud, which dominates the highest-speed tail~\cite{Besla:2019xbx,Petersen_2020, Smith-Orlik:2023kyl}, and a dark disk co-rotating with the stellar disk~\cite{Read:2008fh,Read:2009iv,Purcell:2009yp,Bruch:2008rx,Fan:2013tia,Fan:2013yva,Kramer:2016dqu,Kramer:2016dew}. The latter can be produced by the accretion of satellites dragged into the disk plane~\cite{Read:2008fh,Read:2009iv,Purcell:2009yp}, or by a dissipative DM sub-component that cools and collapses like baryons~\cite{Fan:2013tia,Fan:2013yva}. Its local density is constrained by stellar kinematics, most recently by \textit{Gaia}~\cite{Schutz:2017tfp,Buch:2018qdr,Widmark:2021gqx}.
However, yet another population exists, which, instead, has been very little studied. This is the low velocity DM population that could have been captured through gravitational interactions within the Solar system potential, as explored in ref.~\cite{Penarrubia:2022fyt}.

This work concerns the dark disk and Solar System trapped populations, which are the slowest population of all.  Concerning the second population several mechanisms have been proposed to populate bound heliocentric orbits. Damour and Krauss showed that halo particles scattering in the outer layers of the Sun can be left on bound orbits that are then deformed by planetary perturbations so that they no longer cross the Sun~\cite{Damour:1998rh,Damour:1998vg}. Gould studied the gravitational diffusion of such particles by the planets~\cite{Gould:1987ww}, and the population has since been studied. Later works found a much smaller density at the Earth once solar depletion and the perturbations of Jupiter are included~\cite{Lundberg:2004dn,Peter:2009mi,Peter:2009mk,Peter:2009qj,Edsjo:2010bm}. In addition planetary ephemerides provide upper bounds to the total amount of DM that can be bound to the Sun~\cite{Pitjev:2013sfa}. 
More recently, Ref.~\cite{Penarrubia:2022fyt} showed that the Galactic tidal field itself continuously injects ambient particles onto weakly bound heliocentric orbits and strips them again, giving rise to a quasi-steady DM halo surrounding the Solar System. If one neglects the effect of gravitational encounters with planets, its key property follows from Liouville's theorem, capture of collisionless particles can rearrange phase space but cannot compress it. The trapped population therefore has a constant phase-space density inside the bound region, equal to the phase-space density of its parent population at low velocities relative to the Sun. For the standard halo model this gives a density at the Earth of only $\rho_{\rm tr}\simeq1.9\times10^{-3}\rho_{\rm MW}$.

The same argument applies to any other Galactic population
crossing the Solar System, i.e. the low velocity phase-space density of a parent population, set by its velocity dispersion, determines the amount of trapped particles.
In particular, if the Galactic DM halo contains a dark disk component co-rotating with the Sun and with a dispersion of a few tens of ${\rm km\,s^{-1}}$, its phase-space density would be much higher than that of a triaxial or spherical halo, which would significantly increase the amount of DM bound to the Solar System. As we will show, if the dark disk carries a fraction $f_{\text{DD}}\equiv \rho_{\text{DD}}/\rho_{\text{MW}}$ relative to halo local density, the trapped density sourced by it is $\rho_{\rm tr,DD}\simeq0.48\,f_{\text{DD}}\,\rho_{\rm MW}$ at the Earth. This is $\sim80$ times the halo-sourced value for $f_{\text{DD}}=0.3$, and comparable to the halo density itself for $f_{\text{DD}}\simeq2$, the largest value allowed by \textit{Gaia}~\cite{Widmark:2021gqx}.

The direct detection signal the dark disk and trapped populations could imply depends on the particle physics of the DM-target interaction and on the DM phase-space distribution at the position of the Earth. For a target of nuclear mass $m_N$, the event rate is proportional to
\begin{equation}
  \frac{{\rm d}R}{{\rm d}E}\;\propto\;\frac{\rho_\chi}{\mchi}\,\eta(\vmin),
  \qquad
  \eta(\vmin)=\int_{v>\vmin}{\rm d}^3v\,\frac{f(\mathbf v)}{v},
  \label{eq:intro_rate}
\end{equation}
where $\rho_\chi$ is the local density of the population, $f(\mathbf v)$ is the velocity distribution in the detector frame, and $\vmin$ is the smallest speed that can produce the observed energy deposit. Slow populations can matter for direct detection, because the rate is proportional to the inverse speed. When $\vmin$ is small  compared to the speeds of the DM particles crossing the earth, $\eta$ reduces to their average inverse speed, $\langle v^{-1}\rangle$, so that the slower the DM population is, the larger is the signal.
This is the key effect on which this work is based.
This quantity corresponds to $(270~{\rm km\,s^{-1}})^{-1}$ for the halo but, as discussed below, to $(34~{\rm km\,s^{-1}})^{-1}$ for dark disk DM and $(29~{\rm km\,s^{-1}})^{-1}$ for the trapped component. Per unit density, the slow populations therefore scatter $8$--$9$ times more often. Their kinetic energy is, however, very small. A trapped particle has $v\leq72~{\rm km\,s^{-1}}$ at the Earth and carries less than $1~{\rm eV}$ for $\mchi=30~{\rm MeV}$. As a result current nuclear-recoil and ionization searches, with eV-to-keV thresholds, are blind to this population. A detector sensitive to meV energy deposits is required.

Very promising detectors of this kind could be built considering a superfluid $^4$He target~\cite{Guo:2013dt}. Its elementary excitations, phonons, maxons and rotons, have meV energies, its light nucleus are kinematically well matched to sub-GeV DM, and it can be prepared with extremely low radioactive backgrounds. 
 These detectors are planned to be able to read out the quasiparticles by observing the quantum evaporation of atoms from the liquid surface together with the scintillation light~\cite{Maris:2017xvi,Hertel:2018aal,vonKrosigk:2022vnf}.

 On the theory side, the DM response of the superfluid has been computed for multi-excitation (two-phonon) emission and nuclear recoils~\cite{Schutz:2016tid,Knapen:2016cue}, in effective field theories of the superfluid phonon~\cite{Acanfora:2019con,Caputo:2019cyg,Caputo:2019xum}, and from the microscopic description of phonon creation~\cite{Baym:2020uos}, see also Refs.~\cite{Kahn:2021ttr,Essig:2022dfa} for reviews. These studies target keV-GeV DM in the usual MW halo. They rely on analytical theoretical response functions, ~\cite{Schutz:2016tid} or on dynamical many-body theory~\cite{Knapen:2016cue,Campbell:2015} and on experimentally measured response functions.

In this work we ask how much the slow populations, i.e.~the dark disk and the DM trapped Solar System bounded populations, can enhance the reach of a superfluid-$^4$He experiment. Instead of a theoretical response, we use, the dynamic structure factor $S(q,\omega)$ of liquid $^4$He measured by inelastic neutron scattering at $T=1.83~{\rm K}$ by Dmowski et al.~\cite{Dmowski2017}.  This data contain the single-quasi-particle branch, including the maxon and the roton, and the multi-excitation continuum, with their measured strengths and widths. For DM above a few MeV the single quasiparticles become kinematically accessible, and for the slow populations the roton, at momentum transfer $q\simeq3.8~{\rm keV}$, is reached for $\mchi\gtrsim10$--$15~{\rm MeV}$. In this regime the full $\langle v^{-1}\rangle$ enhancement of the slow populations is realized.
On the basis of, on the one hand the determination below of the trapped population number densities and velocity distribution and, on the other hand, the superfluid $^4$He detector response, we will show that between $\sim 10$~MeV and $\sim 2$~GeV masses  the dark disk and associated trapped populations can largely increase the prospects of directly detecting the DM particle. This holds in full generality for a direct detection cross section on ordinary matter mediated by a light mediator, and for low energy recoils for the heavy mediator case.

The paper is organized as follows. In Sec.~\ref{sec:solar_system_trapped_dm} we describe the DM populations crossing the Earth, the Milky-Way halo, the dark disk, and the populations trapped by the Solar System from each, whose phase-space distribution we derive following ref.~\cite{Penarrubia:2022fyt}. 
In Sec.~\ref{sec:comparing_distributions} we compare their velocity distributions in the detector frame, their inverse-speed integrals and their fluxes. Sec.~\ref{sec:scattering} presents the measured response of superfluid $^4$He, the kinematics of DM scattering and the resulting differential rates. In Sec.~\ref{sec:results} we derive, for both the heavy and light mediator cases, the projected cross-section limits, quantify the enhancement over the standard halo only case and compare with previous superfluid-helium projections and with existing limits. We conclude in Sec.~\ref{sec:conclusions}. Appendix~\ref{app:dark_disk} details the dark-disk model, and Appendix~\ref{app:jupiter} estimates the perturbation of the trapped population by Jupiter.

%%%%%%%%%%%%%%%%%%%%%%%%%%%%%%%%%%%%%%%%%%%%%%%%%%
\section{Dark matter in the Solar system}
\label{sec:solar_system_trapped_dm}

\subsection{Milky Way dark matter halo}

The Solar system is constantly crossed by DM particles out of potentially different DM reservoirs.  The standard example is the Milky-Way halo, which is characterized by a Maxwellian velocity distribution, truncated at the Galactic escape speed.\footnote{The truncated Maxwellian, or Standard Halo Model (SHM), is adopted here for
convenience and for comparison with the standard literature, but it is at best a rough approximation. Even for a halo in dynamical equilibrium, the local velocity distribution follows from the phase-space distribution function of the full Galactic potential and is in general not Gaussian. An exactly Maxwellian distribution arises only
for the singular isothermal sphere, $\rho\propto r^{-2}$, and the sharp truncation at the escape speed is then an ad hoc addition. For an NFW halo the distribution is non-Gaussian, and the gravitational potential of the stellar disk and bulge modifies it further. In addition, the Milky Way is not in equilibrium, the infall of the Large
Magellanic Cloud (LMC) currently perturbs the Galaxy and distorts the halo velocity distribution across it~\cite{Donaldson:2021byu,Smith-Orlik:2023kyl}. Dark matter stripped from the LMC and from other disrupted satellites is also expected to cross the Solar system. This adds structure to the local velocity distribution in the form of distinct peaks, the most prominent being an LMC component at high speeds~\cite{Donaldson:2021byu}. The SHM should therefore be regarded as a benchmark.}
 In the rest frame of an Earth-based detector, the distribution is
\begin{equation}\label{eq:veldist_MW_earth}
f_{\text{lab}}(\mathbf{v},t)= \frac{\exp \left[-|\mathbf{u}(t)|^2/u_0^2\right]} {N_{\rm esc}(\pi u_0^2)^{3/2}}\, \Theta \left(u_{\rm esc}^{\rm MW} -|\mathbf{u}(t)|\right),
\end{equation}
 where $\mathbf{u}(t)=\mathbf{v}+\mathbf{u}_{\rm lab}(t)$ is the dark matter velocity relative to the galactic frame, with $\mathbf{v}$ the dark matter velocity in the detector frame and $\mathbf{u}_{\rm lab}(t)$ the velocity of the detector in the galactic frame. In the following all velocity 3-dimensional vectors defined in the galactic, solar and detector frames are denoted with ``$\mathbf{u}$", "$\mathbf{w}$" and "$\mathbf{v}$" respectively (or with $u$, $w$ and $v$ for their norm respectively). One has
\begin{equation}
\mathbf{u}_{\rm lab}(t) \simeq \mathbf{u}_{\odot} +\mathbf{w}_{\text{lab}}(t), \qquad N_{\rm esc} =\mathrm{erf}(z)-\frac{2z}{\sqrt{\pi}}e^{-z^2}, \qquad z=\frac{u_{\rm esc}^{\rm MW}}{u_0}.
\label{vlab}
\end{equation}
where $\mathbf{u}_{\odot}$ is the velocity of the Sun in the galactic frame and $\mathbf{w}_{\text{lab}}(t)$ is the velocity of the Earth in the solar system frame. The $u_{\rm lab}$ boost makes the velocity distribution anisotropic. Typical central value of the corresponding velocity  is  $ u_0=270\,\mathrm{km\,s^{-1}}$ for the
3D root-mean-square halo speed, corresponding to a one-dimensional mean speed $u_0=\sqrt{2/3}\,\bar u\simeq220\,\mathrm{km\,s^{-1}}$.\footnote{Depending on convention it is sometimes written in the literature in terms of the velocity dispersion "$u_d$".} The Earth's orbital speed is $w_{\text{lab}}\approx30\,\mathrm{km\,s^{-1}}$. Its changing direction produces annual modulation \cite{Ling:2009cn}. For the escape velocity we take $u_{\rm esc}^{\rm MW}=544\,\mathrm{km\,s^{-1}}$~\cite{Cirelli:2024ssz}.  The local energy density is obtained  through Jeans modeling of vertical motion of stars in the solar position and subtracting the baryonic component~\cite{ParticleDataGroup:2026mpi}, given by
\begin{equation}\label{eq:rhodm}
    \rho_{\rm MW} = 0.47 \pm 0.05 \,{\rm GeV/cm^3}~.
\end{equation}

%%%%%%%%%%%%%%%%%%%%%%%%%%%%%%%%%%%%%%%%%%
\subsection{Dark-disk dark matter}
\label{subsec:dark_disk}
A dark disk (DD) is a flattened DM component that co-rotates with the stellar
disk. It is dynamically much colder than the halo and could supply a slow
population of DM crossing the Earth. Two physically different main realizations
have been discussed in the literature, and they lead to very different phase-space distributions
at the Sun.
\begin{itemize}
  \item A \emph{thin, dissipative} DD forms if a small fraction of the DM
        cools through interactions in a dark sector and collapses like the
        baryons~\cite{Fan:2013tia,Fan:2013yva}. Its scale height can be as
        small as $h_{\rm DD}\sim10$--$100$~pc. 
  \item A \emph{thick, accreted} DD forms in collisionless CDM when massive
        satellites are dragged into the disk plane by dynamical friction and
        disrupt there~\cite{Read:2008fh,Read:2009iv}. Its scale height and
        kinematics resemble those of the stellar thick disk $\sim 900$~pc.
\end{itemize}
The two cases are constrained by different data. We therefore treat them
separately. Details and further numbers are collected in
Appendix~\ref{app:dark_disk}.  We write the local DD density as
\begin{equation}
  \rho_{\rm DD}(z_\odot)=f_{\rm DD}\,\rho_{\rm MW},
  \label{eq:dark_disk_fraction}
\end{equation}
with $\rho_{\rm MW}$ the halo density of Eq.~\eqref{eq:rhodm}. Note that
$f_{\rm DD}$ is defined at the position of the Sun, not on the midplane. We model the vertical profile as an isothermal sheet,
\begin{equation}
  \rho_{\rm DD}(z)=\frac{\Sigma_{\rm DD}}{4h_{\rm DD}}\,
  {\rm sech}^2 \left(\frac{z}{2h_{\rm DD}}\right),
  \label{eq:dd_profile}
\end{equation}
which is the profile assumed in the dynamical analyses that constrain
$\Sigma_{\rm DD}$~\cite{Kramer:2016dqu,Schutz:2017tfp,Buch:2018qdr,Widmark:2021gqx}. The Sun lies above the midplane, at $z_\odot=20.8\pm0.3$~pc~\cite{BennettBovy2019} (see also $z_\odot=17\pm5$~pc~\cite{KarimMamajek2017}).
For a thin disk the density in the solar system is therefore lower than on the midplane,
$\rho_{\rm DD}(z_\odot)=\rho_{\rm DD}(0)\,{\rm sech}^2(z_\odot/2h_{\rm DD})$. This reduces the DD density by a factor $0.39$ for $h_{\rm DD}=10$~pc, $0.77$ for $20$~pc and $0.96$ for $50$~pc.

The vertical velocity dispersion (see eq.~(\ref{eq:dark_disk_veldist_galactic} below for its exact definition) follows from the vertical Jeans equation.
Both the DD itself and the background of stars, gas and halo DM, of local
density $\rho_{\rm bg}=0.097~M_\odot\,{\rm pc^{-3}}$~\cite{McKee2015},
contribute to the vertical force. For the profile of Eq.~\eqref{eq:dd_profile} (see Appendix~\ref{app:dark_disk}),
\begin{equation}
  \sigma_z^2(z)=2\pi G\,\Sigma_{\rm DD}h_{\rm DD}
  +16\pi G\rho_{\rm bg}h_{\rm DD}^2\cosh^2\!u\,
  \Big[\ln(2\cosh u)-u\tanh u\Big],\qquad u=\frac{z}{2h_{\rm DD}} .
  \label{eq:dark_disk_sigma}
\end{equation}
The first term is the self-gravitating result used in
Ref.~\cite{Kramer:2016dqu}. The second describes a disk of negligible mass in
the potential of the Galactic disk. It dominates for $h_{\rm DD}\gtrsim10$~pc,
so neglecting it underestimates $\sigma_z$ by up to a factor of three.

\begin{figure}[t]
\centering
\includegraphics[width=0.46\columnwidth]{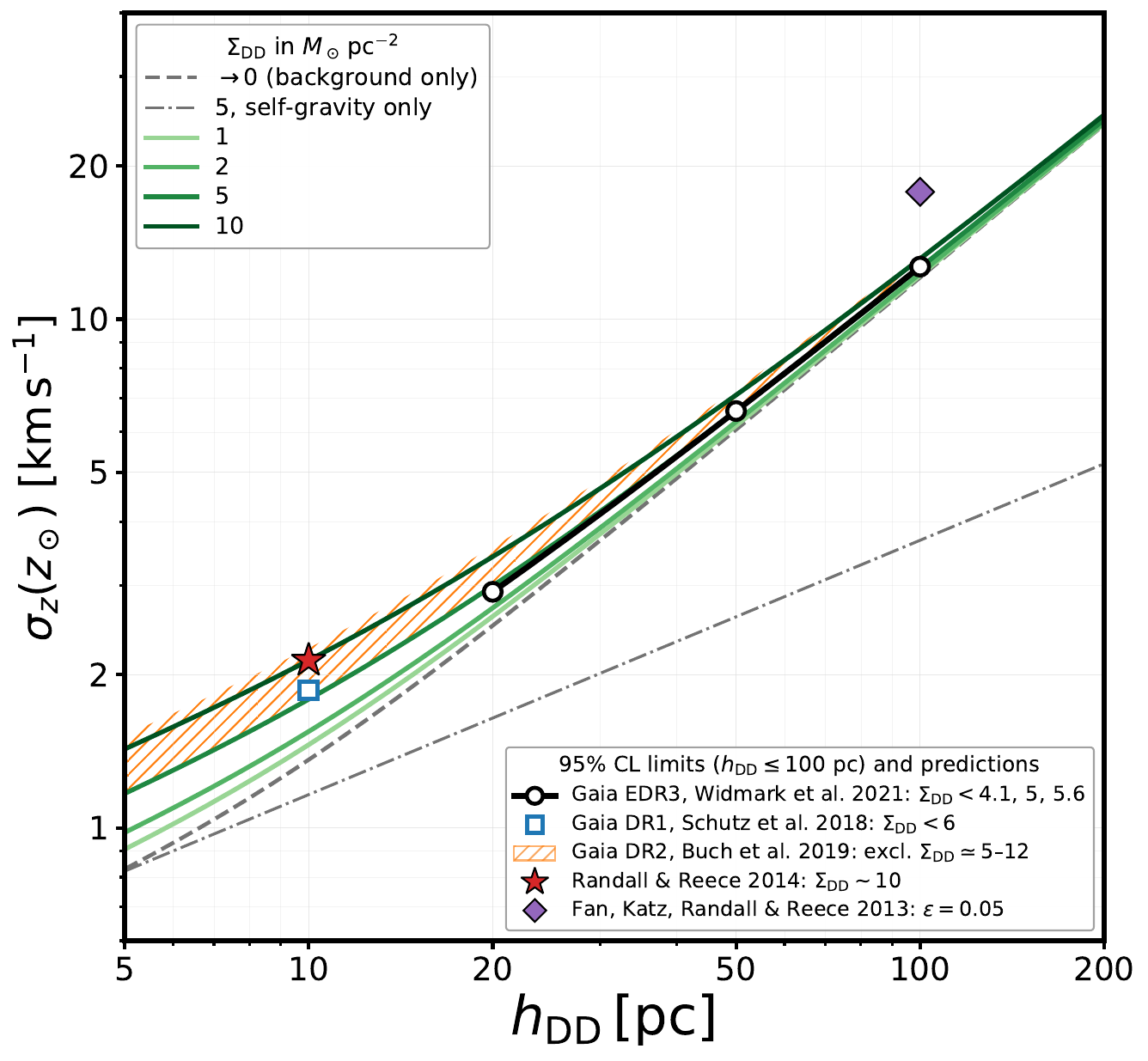} \includegraphics[width=0.46\columnwidth]{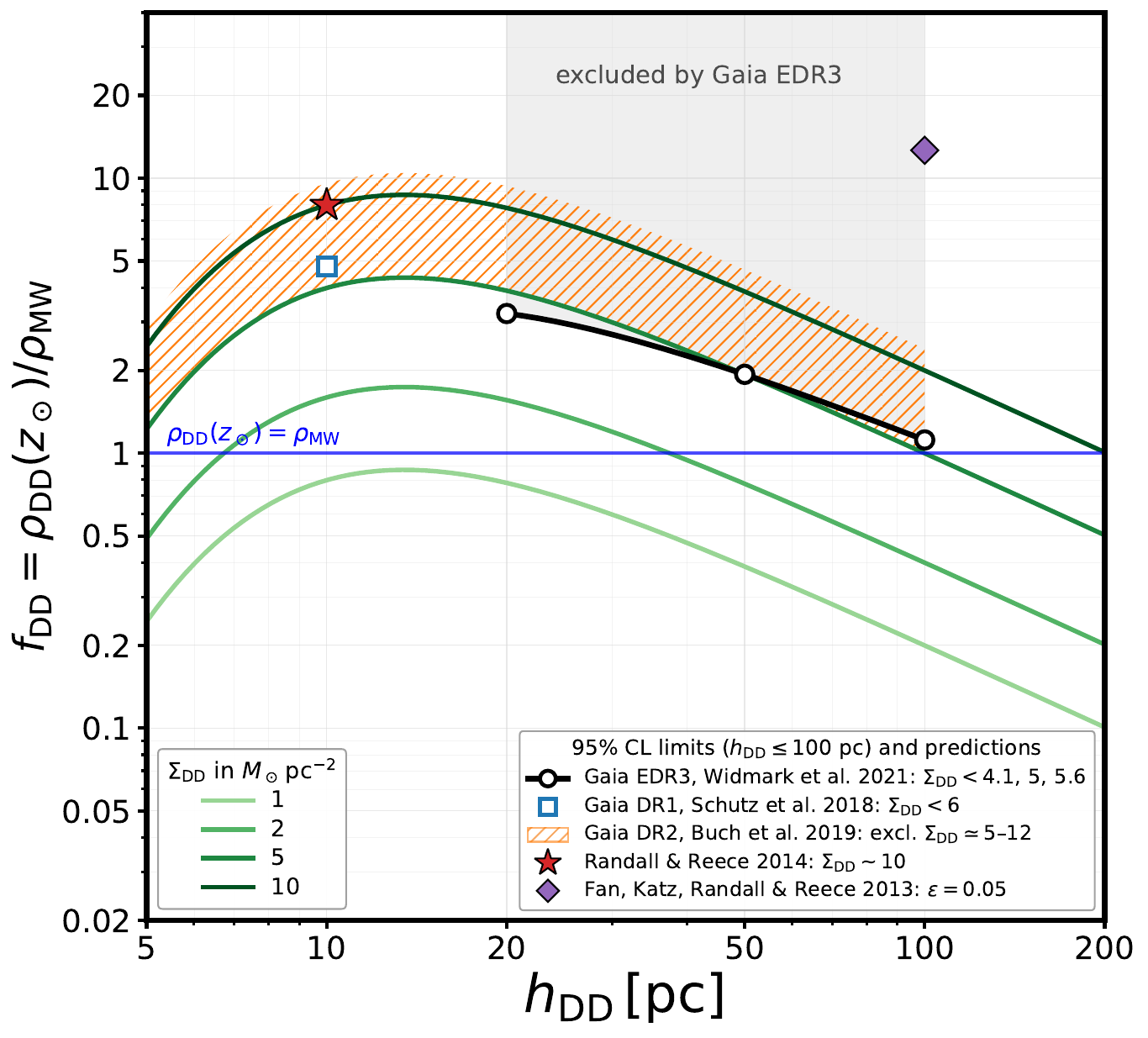}
\caption{\justifying {\it Left panel:} Vertical velocity dispersion of the dark disk at the position of the Sun, $z_{\odot}=20.8$~pc, as a function of the scale height $h_{\text{DD}}$, eq.~\ref{eq:dark_disk_sigma}, for fixed surface density $\Sigma_{\text{DD}}=1-10 \,M_\odot$~pc$^{-2}$ (green). The dashed curve is a 
massless disk in the background potential,
$\rho_{\rm bg}=0.097~M_\odot\,{\rm pc^{-3}}$~\cite{McKee2015}, and the
dash-dotted curve the self-gravitating dispersion
$(2\pi G\Sigma_{\rm DD}h_{\rm DD})^{1/2}$ for
$\Sigma_{\rm DD}=5~M_\odot\,{\rm pc^{-2}}$. The black curve saturates the
\textit{Gaia} EDR3 $95\%$ CL limits~\cite{Widmark:2021gqx},
$\Sigma_{\rm DD}<4.1$, $5$ and $5.6~M_\odot\,{\rm pc^{-2}}$ at $h_{\rm DD}=20$,
$50$ and $100$~pc (circles, interpolated in $\log h_{\rm DD}$). The square is
the \textit{Gaia} DR1 limit $\Sigma_{\rm DD}<6~M_\odot\,{\rm pc^{-2}}$ at
$10$~pc~\cite{Schutz:2017tfp}, and the hatched band the range
$\Sigma_{\rm DD}\simeq5$--$12~M_\odot\,{\rm pc^{-2}}$ excluded by \textit{Gaia}
DR2 for $h_{\rm DD}<100$~pc~\cite{Buch:2018qdr}. The star marks the DD prediction in
Ref.~\cite{Randall:2014lxa} ($\Sigma_{\rm DD}=10~M_\odot\,{\rm pc^{-2}}$,
$h_{\rm DD}=10$~pc), and the diamond the benchmark of Ref.~\cite{Fan:2013tia}
($\epsilon=0.05$, $h_{\rm DD}=100$~pc, midplane density
$6~{\rm GeV\,cm^{-3}}$, i.e.\ $\Sigma_{\rm DD}\simeq63~M_\odot\,{\rm pc^{-2}}$). {\it Right panel:} Dark-disk density at the position of the Sun relative to
the halo density, $f_{\rm DD}=\rho_{\rm DD}(z_\odot)/\rho_{\rm MW}$ with
$\rho_{\rm MW}=0.47~{\rm GeV\,cm^{-3}}$, from Eq.~\eqref{eq:dd_profile}. Same color codes as the left panel. The grey region is excluded by \textit{Gaia} EDR3~\cite{Widmark:2021gqx}.}
\label{fig:dd_sigmaz}
\end{figure}

Observationally the dark disk density factor $\Sigma_{\text{DD}}$ is bounded from above. The strongest bounds on a thin DD come from the vertical dynamics of
\textit{Gaia} stars. The analysis of the Gaia EDR3 phase-space spiral gives $\Sigma_{\rm DD}<4.1$, $\simeq5$ and $5.6~M_\odot\,{\rm pc^{-2}}$ at $95\%$ CL for $h_{\rm DD}=20$, $50$ and $100$~pc~\cite{Widmark:2021gqx}. This supersedes the earlier Gaia DR1~\cite{Schutz:2017tfp} and DR2~\cite{Buch:2018qdr} bounds. These analyses determine the vertical gravitational potential from stellar tracers.  For 3 values of the DD thickness, $h_{\text{DD}}=20,\,50,\,100$~pc, Table.~\ref{tab:dark_disk_benchmarks} gives the upper bound on $\Sigma_{\text{DD}}$
together with the corresponding density on the mid-plane, $\rho_{\text{DD}}(0)$, and in the solar system, $\rho_{\text{DD}}(z_\odot)$ (and the related value $f_{\text{DD}}$).
These  largest allowed DD
density at the Sun ranges from $f_{\rm DD}\simeq5$ for $h_{\rm DD}=10$~pc to $f_{\rm DD}\simeq1$ for $h_{\rm DD}=100$~pc.
The DD enters only through its mass profile,
Eq.~\eqref{eq:dd_profile}, so the limits do not depend on any assumption
about the DD velocity distribution. 
However, through eq.~(\ref{eq:dark_disk_sigma}), these upper bounds correspond to fixed values of the vertical velocity dispersion $\sigma_z$, also given in Table~{\ref{tab:dark_disk_benchmarks}}, growing from $2$ to $13~{\rm km\,s^{-1}}$ (the larger $h_{\text{DD}}$, the larger $\sigma_{z}$).
The vertical dispersion is almost independent of $\Sigma_{\rm DD}$ for $h_{\rm DD}\gtrsim20$~pc, where the background term of
Eq.~\eqref{eq:dark_disk_sigma} dominates. The DD kinematics at the Sun are
therefore fixed mainly by $h_{\rm DD}$, while $\Sigma_{\rm DD}$ sets the density.

The left and right panels in fig.~\ref{fig:dd_sigmaz}  show $\sigma_z(z_\odot)$ and
$f_{\rm DD}$ as functions of $h_{\rm DD}$ for several surface densities,
together with the Gaia limits. The 'star' is 
DD benchmark of Ref.~\cite{Randall:2014lxa}, with $\Sigma_{\rm DD}\sim10~M_\odot\,{\rm pc^{-2}}$
and $h_{\rm DD}\sim10$~pc, which could explain a periodicity in the crater
record, and the 'diamond' is the benchmark of Ref.~\cite{Fan:2013tia}, with a DD fraction
$\epsilon=0.05$ of the Galactic DM and $h_{\rm DD}=100$~pc. Both are now excluded.

A thick DD, with $h_{\rm DD}\gtrsim300$~pc, is not covered by these analyses. Over the volume used in local measurements it is indistinguishable from halo DM, and is therefore already part of the measured local DM density. In some collisionless
cosmological simulations of Milky Way-like galaxies an accreted DD forms
with $\rho_{\rm DD}/\rho_{\rm halo}\simeq0.25$--$1.5$ at the solar radius~\cite{Read:2009iv}. For the comparatively quiet merger history of the
MilkyWay the expected value is $\lesssim0.2$~\cite{Purcell:2009yp}, and
hydrodynamical simulations find even smaller or no accreted DDs
(see appendix~\ref{app:dark_disk}). To date, the Gaia-ESO survey has found no evidence for an accreted stellar disk. This disfavours a significant accreted DD, provided that the accreted satellites contained a significant amount of
stars~\cite{Ruchti2015}.

\begin{table}[t]
\centering
\begin{tabular}{l c c c c c c c}
Source & $h_{\rm DD}$ & $\Sigma_{\rm DD}$ & $\rho_{\rm DD}(0)$ & $\rho_{\rm DD}(z_\odot)$ & $f_{\rm DD}$ & $\sigma_z^{\rm self}$ & $\sigma_z(z_\odot)$ \\
 & [pc] & [$M_\odot\,{\rm pc^{-2}}$] & \multicolumn{2}{c}{[${\rm GeV\,cm^{-3}}$]} & & \multicolumn{2}{c}{[${\rm km\,s^{-1}}$]} \\
\hline
Gaia DR1~\cite{Schutz:2017tfp}    & 10  & 6    & 5.70 & 2.25 & 4.8 & 1.3 & 1.9 \\
Gaia EDR3~\cite{Widmark:2021gqx}  & 20  & 4.13 & 1.96 & 1.51 & 3.2 & 1.5 & 2.9 \\
Gaia EDR3~\cite{Widmark:2021gqx}  & 50  & 5    & 0.95 & 0.91 & 1.9 & 2.6 & 6.6 \\
Gaia EDR3~\cite{Widmark:2021gqx}  & 100 & 5.59 & 0.53 & 0.52 & 1.1 & 3.9 & 12.7 \\
Gaia DR2~\cite{Buch:2018qdr}      & 100 & 5--12 & 0.47--1.14 & 0.47--1.13 & 1.0--2.4 & 3.7--5.7 & 12.6--13.3 \\
\hline
accreted (thick)~\cite{Read:2009iv,Purcell:2009yp} & $\sim10^3$ & -- & -- & -- & $\lesssim0.2$ & -- & 39
\end{tabular}
\caption{\justifying Upper limits on a thin dark disk, converted into local
densities and dispersions. $\Sigma_{\rm DD}$ is the $95\%$ CL upper limit of
the quoted analysis. Densities follow from Eq.~\eqref{eq:dd_profile} on the
midplane and at $z_\odot=20.8$~pc, and
$f_{\text{DD}}=\rho_{\rm DD}(z_\odot)/\rho_{\rm MW}$ with
$\rho_{\rm MW}=0.47~{\rm GeV\,cm^{-3}}$. $\sigma_z^{\rm self}$ is the
self-gravitating dispersion, $(2\pi G\Sigma_{\rm DD}h_{\rm DD})^{1/2}$, and
$\sigma_z(z_\odot)$ includes the background,
Eq.~\eqref{eq:dark_disk_sigma} with $\rho_{\rm bg}=0.097~M_\odot\,{\rm pc^{-3}}$.
The last row gives the accreted-disk benchmark of
Refs.~\cite{Read:2009iv,Purcell:2009yp,Bruch:2008rx}.}
\label{tab:dark_disk_benchmarks}
\end{table}

%%%%%%%%%%%%%%%%%%%%%%%%%%%%%%%%%%%%%%%%%%%%%
\subsubsection{Velocity distribution}

In addition to the vertical motions, which matters for setting observational upper bound on the DD density, one also needs to know what are the motions in the other 2 directions. This is necessary for the DM gravitational trapping process as well as for direct detection.
To this end we build an approximate model for the kinematics of DD particles assuming that this Galactic component is in dynamical equilibrium.   The natural coordinates are Galactocentric cylindrical ones, $(R,\phi,z)$. An axisymmetric equilibrium population is described by a distribution function of the integrals of motion, which for a cold population
near the plane reduces locally to a Gaussian velocity ellipsoid with principal axes along $(\hat{\mathbf e}_R,\hat{\mathbf e}_\phi,\hat{\mathbf e}_z)$~\cite{BinneyTremaine2008}. For the velocity of a DD particle measured in the galactic frame, we write $u_R$ for the velocity component pointing away from the Galactic
centre, $u_\phi$ for the component along Galactic rotation and $u_z$ for the
component towards the north Galactic pole. The DD distribution is then
\begin{equation}
  f_{\rm DD}(\mathbf u)=\frac{1}{(2\pi)^{3/2}\sigma_R\sigma_\phi\sigma_z}
  \exp \left[-\frac{u_R^2}{2\sigma_R^2}
  -\frac{(u_\phi-u_{\rm circ}+v_{\rm lag})^2}{2\sigma_\phi^2}
  -\frac{u_z^2}{2\sigma_z^2}\right],
  \label{eq:dark_disk_veldist_galactic}
\end{equation}
centered on the mean rotation velocity of the dark disk in the galactic frame, $u_{\rm circ}-v_{\rm lag}$. 

At the position of the Sun the cylindrical unit vectors coincide with the axes of the heliocentric Galactic Cartesian frame.
In the detector frame, the velocity $\mathbf v$ of a DD particle, whose components are $(v_R,v_\phi,v_z)$, is given by $\mathbf u=\mathbf v+\mathbf u_{\rm lab}(t)$ with $\mathbf u_{\rm lab}(t)=u_{\rm circ}\hat{\mathbf e}_\phi+\tilde{\mathbf v}_\odot+\mathbf w_{\rm lab}(t)$.
Here $\mathbf w_{\rm lab}(t)$ is the orbital velocity of the Earth and $\tilde{\mathbf v}_\odot$ is the peculiar motion of the Sun with respect to the standard baryonic disk,  $(v_{\odot,R},v_{\odot,\phi},v_{\odot,z})=(-11.1,12.24,7.25)~{\rm km\,s^{-1}}$, with the negative sign for the radial component indicating that the Sun moves towards the galactic center.

The circular velocity cancels, and
\begin{equation}
  f^{\rm lab}_{\rm DD}(\mathbf v,t)=\frac{1}{(2\pi)^{3/2}\sigma_R\sigma_\phi\sigma_z}
  \exp\!\left[-\frac{(v_R+v_{\odot,R}+w_{{\rm lab},R})^2}{2\sigma_R^2}
  -\frac{(v_\phi+v_{\odot,\phi}+v_{\rm lag}+w_{{\rm lab},\phi})^2}{2\sigma_\phi^2}
  -\frac{(v_z+v_{\odot,z}+w_{{\rm lab},z})^2}{2\sigma_z^2}\right].
  \label{eq:dark_disk_veldist_detector}
\end{equation}

\begin{table}[t]
\centering
\begin{tabular}{l c c c c}
Model & $f_{\rm DD}$ & $(\sigma_R,\sigma_\phi,\sigma_z)$ & $v_{\rm lag}$ & $|\mathbf v_{\rm rel}|$ \\
 & & [${\rm km\,s^{-1}}$] & [${\rm km\,s^{-1}}$] & [${\rm km\,s^{-1}}$] \\
\hline\hline 
thin, $h_{\rm DD}=20$~pc         & 3.2 & (2.9, 1.9, 2.9)    & 0.3  & 18.2 \\
\quad $\sigma_R=2\sigma_z$       & 3.2 & (5.8, 3.9, 2.9)    & 0.7  & 18.5 \\
 & & & & \\
thin, $h_{\rm DD}=50$~pc         & 1.9 & (6.6, 4.4, 6.6)    & 1.3  & 19.0 \\
\quad $\sigma_R=2\sigma_z$       & 1.9 & (13.2, 8.7, 6.6)   & 3.7  & 20.7 \\
 & & & & \\
 thin, $h_{\rm DD}=100$~pc        & 1.1 & (12.7, 8.4, 12.7)  & 4.9  & 21.7 \\
\quad $\sigma_R=2\sigma_z$       & 1.1 & (25.4, 16.8, 12.7) & 13.6 & 29.0 \\
 & & & & \\
thick, accreted                  & $\lesssim0.2$ & (63, 39, 39) & 40--50 & 54--64 \\
\hline
\end{tabular}
\caption{\justifying Benchmark DD phase-space distributions,
Eq.~\eqref{eq:dark_disk_veldist_detector}. Thin disks are taken at the \textit{Gaia} EDR3 $95\%$ CL limit (Table~\ref{tab:dark_disk_benchmarks}), with $\sigma_z=\sigma_z(z_\odot)$, $\sigma_\phi=0.66\,\sigma_R$ and $v_{\rm lag}=(\sigma_R^2+\sigma_\phi^2+\sigma_z^2)/(80~{\rm km\,s^{-1}})$. $|\mathbf v_{\rm rel}|$ is the speed of the Sun relative to the mean DD flow.}
\label{tab:dark_disk_df}
\end{table}

A cold DD therefore reaches the detector as a stream. Its mean velocity
relative to the Sun is fixed by $\mathbf v_\odot$ and $v_{\rm lag}$, and is $18~{\rm km\,s^{-1}}$ for $v_{\rm lag}=0$. The Earth's orbital motion adds a large annual modulation. Throughout this work we describe the ambient DD at the Earth by Eq.~\eqref{eq:dark_disk_veldist_detector}, i.e. we neglect the gravitational focusing of unbound DD particles by the Sun. 

The ratio $\sigma_R/\sigma_z$ depends on how the DD formed and was heated. A disk that has remained cold since its dissipative collapse is roughly isotropic, $\sigma_R\simeq\sigma_z$. A disk heated over several Gyr by spiral structure and molecular clouds, like the stellar thin disk, has $\sigma_R\simeq2\sigma_z$~\cite{DehnenBinney1998}. We adopt $\sigma_R=\sigma_z(z_\odot)$ as our baseline and $\sigma_R=2\sigma_z(z_\odot)$ as an alternative.

For the thick, accreted DD we follow Refs.~\cite{Read:2009iv,Bruch:2008rx}.
Its kinematics resemble those of the stellar thick disk, $(\sigma_R,\sigma_\phi,\sigma_z)\simeq(63,39,39)~{\rm km\,s^{-1}}$ and $v_{\rm lag}\simeq40$--$50~{\rm km\,s^{-1}}$.

Table~\ref{tab:dark_disk_df} lists the resulting parameters of Eq.~\eqref{eq:dark_disk_veldist_detector}. In the following we use two benchmarks: a Gaia-saturating thin disk with $h_{\rm DD}=50$~pc and $f_{\rm DD}=1.9$ with $\sigma_R = 2\sigma_z$, and  thin disk with $h_{\rm DD}=100$~pc and $f_{\rm DD}=1.1$ for $\sigma_R = \sigma_z$. It is important to note that the \textit{Gaia} limits probe only the vertical structure of the DD, so its in-plane dispersions are not constrained by observations. For a thin disk two dynamical relations fix them in terms of $\sigma_R$ (Appendix~\ref{app:dd_kinematics}), e.g. the epicyclic approximation gives $\sigma_\phi/\sigma_R=0.66$ for the Oort constants of Ref.~\cite{Bovy2017}. 

%%%%%%%%%%%%%%%%%%%%%%%%
\subsection{Dark matter trapped by the solar system}

\subsubsection{Dark matter trapped from the MW halo}

We now turn to another potentially additional DM reservoir. 
Even in the absence of ordinary particle scattering, Galactic tides can place a small fraction of the ambient dark matter onto temporarily bound heliocentric orbits. These particles are subsequently removed by the same tidal field, so that the bound population reaches a quasi-steady state in which injection and stripping balance each other. \\

\underline{\it Velocity distribution:}
The formation and characteristics of the trapped population has been numerically considered in Ref.~\cite{Penarrubia:2022fyt}. There it was demonstrated that the numerical results can be analytically understood at the level of phase space distribution. The basic point put forward is the following: since DM is collisionless, its phase-space density is conserved along trajectories. Capture by the solar potential can therefore populate the region of phase space corresponding to bound heliocentric orbits, but it cannot create a phase-space density larger than the one inherited from the ambient Galactic reservoir. In other words, the trapped component has an approximately constant phase-space density inside the locally allowed bound region (in the Solar rest frame),
\begin{equation} f(\mathbf r,\mathbf w) \approx f_0 \Theta(w_{\text{esc}}(r)- w)~.
\label{eq:trapped_phase_space_constant}
\end{equation}
where the $\Theta$ function accounts for the fact that only the particles with velocity at detector smaller than the solar system escape velocity $w_{\text{esc}}$ are temporarily bound. The escape velocity is determined by the usual energy per test mass condition,
$E = {w^2\over 2} - {G M_\odot\over r} < 0$, which means that at distance $r$ from the Sun the velocity distribution in the Solar rest frame extend over the range
\begin{equation} 0 < w < w_{\rm esc}(r), \qquad w_{\rm esc}(r) = \left({2G M_\odot\over r}\right)^{1/2}.
\label{eq:solar_escape_speed}
\end{equation}
For clarity, it is worth noting that we are describing  the local approximation of a dynamical process involving 3-body trajectories within the combined potential of the Milky Way and the sun. The tidal approximation reduces a 3-body system down to a 2-body system with non-inertial external forces (tides).
This is the crucial distinction from the unbound Galactic halo population described by eq.~\eqref{eq:veldist_MW_earth}. The trapped population is not assumed to be Maxwellian in heliocentric velocity. Its velocity dependence is instead determined by the finite support of the bound phase-space region. The constant \(f_0\) is fixed by the phase-space density of the ambient reservoir from which the particles are captured.  Using the trapped density profile given in eq. (29) of Ref.~\cite{Penarrubia:2022fyt}, and direct integration over the allowed velocity sphere, the amplitude of the physical phase-space distribution is
\begin{equation}
f_0 = \frac{\rho_{\rm MW}}{m_\chi} \left(\frac{3}{2\pi \bar{u}^2}\right)^{3/2} \exp \left(-\frac{3u_\odot^2}{2\bar{u}^2}\right).
\label{f0value}
\end{equation}
which is independent of the radius $r$. Going from the solar system frame to the earth based lab frame, the momentum distribution becomes

\begin{equation}
\mathcal F_{\text{tr-MW}}^{\text{lab}}(\mathbf v) =f_0\,\Theta\!\left[ w_{\text{esc}}^2(r_\text{lab})-|\mathbf v+\mathbf w_{\text{lab}}|^2 \right]~ .
\end{equation}

\begin{equation}
n_{\rm tr}(r_\text{lab})=\int\mathrm{d}^3v\,
\mathcal F_{\text{tr-MW}}^{\text{lab}}
(\mathbf v) =\int_{w<w_{\rm esc}(r)} d^3 w\, f_0 = {4\pi\over 3} f_0\, w_{\rm esc}^3(r)~.
\label{eq:nh_from_phase_space}
\end{equation}
This leads to the velocity probability distribution, relevant for computing scattering rates at a  direct-detection experiment,
\begin{equation}\label{eq:veldist_trapped}
 {f}_{\text{tr-MW}}^{\text{lab}}(\mathbf v) =\frac{
\mathcal F_{\text{tr-MW}}^{\text{lab}}
(\mathbf v)} {n_{\rm tr}(r_\text{lab})} =\frac{3}{4\pi {w_{\text{esc}}}^3(r_\text{lab})} \Theta \left[ w_{\text{esc}}^2(r_\text{lab})-|\mathbf v+\mathbf w_\text{lab}|^2 \right]~, \qquad \qquad \int\mathrm{d}^3v\,
f_{\text{tr-MW}}^{\text{lab}}(\mathbf v)=1~.
\end{equation}
Note that the coefficient printed in Appendix A, equation (A5) of Ref.~\cite{Penarrubia:2022fyt}, differs from it by a factor of $\pi$.  This was corrected in
Section~2.1 of Ref.~\cite{Penarrubia:2024capture}, which also derives
Eqs.~\eqref{eq:nh_from_phase_space} and~\eqref{eq:veldist_trapped} from a
constant phase-space density. Further note that the trapped velocity distribution function will be the same for the standard halo as well as dark disk dark  matter (up to a global factor), as locally there is no memory of the origin (Liouville theorem).\\

Since \(w_{\rm esc}(r)\propto r^{-1/2}\), the number density scales as
\begin{equation}
n_{\text{tr-MW}}(r)\propto r^{-3/2}\,.
\label{eq:trapped_density_scaling}
\end{equation}
Simply multiplying the number density by the DM particle mass gives the corresponding energy density
\begin{equation}\label{eq:rho_tr}
\rho_{\text{tr-MW}}(r) =m_\chi n_{\text{tr-MW}}=
\frac{4\pi}{3}m_\chi f_0w_{\text{esc}}^3(r)\propto r^{-3/2}~. 
\end{equation}
From there one can define the ratio of the number density (or energy density) of trapped particles with the number density (or energy density) of halo DM particles at a given radius, $\delta_{\text{tr-MW}}(r)\equiv \rho_{\text{tr-MW}}/\rho_{\rm MW}$. In the collisionless steady-state approximation of \cite{Penarrubia:2022fyt}, its enhancement  over the ambient Galactic dark matter density is, from Eq.~\eqref{f0value}, given by
\begin{equation}
\delta_{\text{tr-MW}}(r) \equiv\frac{\rho_{\text{tr-MW}}(r)}{\rho_{\rm MW}} =
\frac{4\sqrt{3}}{\sqrt{\pi}} \left(\frac{GM_\odot}{r \bar{u}^2}\right)^{3/2} \exp\!\left(-\frac{3\bar{u}_\odot^2}{2\bar{u}^2}\right),\quad  \rho_{\rm MW}=0.46~{\rm GeV\,cm^{-3}}.
\end{equation}
where  $\rho_{\rm MW}$ is the standard DM halo energy density.
As a result of the $\rho_{\text{tr-MW}}(r)\propto r^{-3/2}$ and $\rho_{\text{MW}}\propto r^0$ scalings, $\delta_{\text{tr-MW}}(r)$ scales as $r^{-3/2}$.  

We next define $r_{\epsilon,MW}$ as the radius where both trapped and halo DM number densities are equal,  $\delta_{\text{tr-MW}}(r_{\epsilon,MW})=1$. Solving this condition gives
\begin{equation}
r_{\epsilon,MW} = \left(\frac{4\sqrt{3}}{\sqrt{\pi}}\right)^{2/3} \frac{GM_\odot}{\bar{u}^2} \exp \left(-\frac{u_\odot^2}{\bar{u}^2}\right) \simeq 1.55\times10^{-2}\,\mathrm{AU} \simeq 3.3R_\odot,
\label{eq:repsilon_main}
\end{equation}
where the numerical value uses $u_\odot=220\,\mathrm{km\,s^{-1}}$ and $\bar{u}=270\,\mathrm{km\,s^{-1}}$, as before. The profile thus reaches the ambient Galactic density a few solar radii from the Sun, well inside the Earth's orbit.

The derivation of the power law profile should not be extrapolated to arbitrarily small radii obviously. For the estimates below, we adopt the conservative prescription
\begin{equation}
\rho_{\text{tr-MW}}(r)=\rho_{\rm MW}\,\delta_{\text{tr-MW}}(r), \qquad
\delta_{\text{tr-MW}}(r)=
\begin{cases}
1, & r\leq r_{\epsilon,\rm{MW}},\\[1mm]
\displaystyle
\left(\frac{r_{\epsilon,X}}{r}\right)^{3/2},
& r>r_{\epsilon,\rm{MW}}.
\end{cases}
\label{eq:density_spike}
\end{equation}
 At Earth's orbit, the second condition applies and gives $\delta_\chi(1\,\mathrm{AU})\simeq1.9\times10^{-3}$, showing that the population of trapped DM particles is clearly sub-leading unless one lies very close to the Sun.

%%%%%%%%%%%%%%%%%%%%%%%%%%%%%%%%%%%%%%%%%%%%%
\subsubsection{Dark matter trapped from the dark disk}
\label{subsec:trapped_DD}

The same mechanism captures DD particles. We describe the parent population by the model of Sec.~\ref{subsec:dark_disk}, i.e. a triaxial Gaussian, Eq.~\eqref{eq:dark_disk_veldist_galactic}, with $\sigma_z$ fixed by the \textit{Gaia} limits and the background potential, Eq.~\eqref{eq:dark_disk_sigma}, $\sigma_\phi=0.66\,\sigma_R$, $\sigma_R=\sigma_z$ or $2\sigma_z$, and a lag given by the asymmetric drift (Table~\ref{tab:dark_disk_df}).

The argument that led to Eq.~\eqref{eq:nh_from_phase_space} applies without change. The tides capture DD particles that are nearly at rest relative to the Sun, and Liouville's theorem fills the bound sphere $w<w_{\rm esc}(r)$ of the DD phase-space density at the Sun's velocity, $f_0^{\rm DD}$, 

\begin{equation}
  f^{\rm DD}_0=\frac{\rho_{\rm DD}(z_\odot)}{m_\chi}\,f_{\rm DD}(\mathbf u_\odot)
  =\frac{\rho_{\rm DD}(z_\odot)}{m_\chi}\,
  \frac{1}{(2\pi)^{3/2}\sigma_R\sigma_\phi\sigma_z}
  \exp\!\left[-\frac{v_{\odot,R}^2}{2\sigma_R^2}
  -\frac{(v_{\odot,\phi}+v_{\rm lag})^2}{2\sigma_\phi^2}
  -\frac{v_{\odot,z}^2}{2\sigma_z^2}\right],
  \label{eq:f0_DD}
\end{equation}

\begin{equation}
  n_{\text{tr-DD}}(r) = \frac{4\pi}{3}\,f_0^{\rm DD}\,w_{\rm esc}^3(r) \propto r^{-3/2} .
  \label{eq:nh_from_phase_space_DD}
\end{equation}
Relative to the halo density,
\begin{equation}
  \delta_{\text{tr-DD}}(r) \equiv \frac{\rho_{\text{tr-DD}}(r)}{\rho_{\rm MW}}
  = f_{\rm DD}\,\kappa_{\rm DD}(r),\qquad
  \kappa_{\rm DD}(r)=\frac{4}{3\sqrt\pi}\left(\frac{GM_\odot}{r}\right)^{3/2}
  \frac{1}{\sigma_R\sigma_\phi\sigma_z}
  \exp \left[-\frac{u_{\odot,R}^2}{2\sigma_R^2}-\frac{(v_{\odot,\phi}+v_{\rm lag})^2}{2\sigma_\phi^2}-\frac{u_{\odot,z}^2}{2\sigma_z^2}\right],
  \label{eq:delta_DD_final}
\end{equation}
where $\kappa_{\rm DD}=\rho_{\text{tr-DD}}/\rho_{\rm DD}$ is the trapped density in units of the ambient DD density.  Then it can also be written as $\kappa_{\rm DD}=(r_{\epsilon,{\rm DD}}/r_{\epsilon,\text{MW}})^{3/2}$,
so that
\begin{equation}
  \frac{\rho_{\text{tr-DD}}}{\rho_{\text{tr-MW}}}=f_{\rm DD}
  \left(\frac{r_{\epsilon,{\rm DD}}}{r_\epsilon}\right)^{3/2} .
\end{equation}
The trapped DD density is therefore enhanced over the halo-fed population both by the DD density and by its larger phase-space density at low relative velocity.

Table~\ref{tab:dark_disk} gives the numbers at 1~AU for the benchmarks of Table~\ref{tab:dark_disk_df}. Three features stand out:
\begin{itemize}
  \item $\kappa_{\rm DD}$ depends exponentially on the ratio of the Sun's velocity relative to the DD flow, $\simeq18$--$22~{\rm km\,s^{-1}}$, to the DD dispersions. A cold, isotropic disk with $h_{\rm DD}\lesssim20$~pc, where $\sigma\lesssim3~{\rm km\,s^{-1}}$, feeds no trapped population at all. For $h_{\rm DD}\gtrsim50$~pc, $\kappa_{\rm DD}=0.1$--$2$.
  
  \item The trapped DD density can exceed the ambient DD density near the Sun, $\kappa_{\rm DD}>1$. This does not contradict Liouville's theorem: a cold parent occupies a velocity volume $\sim(2\pi)^{3/2}\sigma_R\sigma_\phi\sigma_z$ that is smaller than the bound sphere, $\frac{4\pi}{3}w_{\rm esc}^3$ with $w_{\rm esc}(1\,{\rm AU})=42~{\rm km\,s^{-1}}$. The solar potential concentrates the trapped particles in space, but the total trapped mass is negligible.
 
  \item The accreted DD feeds a trapped density only $6$--$8$ times that of the halo, because its dispersions are large and its allowed density is small.
\end{itemize}
Equation~\eqref{eq:delta_DD_final} is not the integral of the parent (dark disk) distribution over the bound sphere, $\int_{|\mathbf u-\mathbf u_\odot|<w_{\rm esc}}{\rm d}^3u\,f_{\rm DD}(\mathbf u)$. That integral counts parent particles moving at up to $w_{\rm esc}$ relative to the Sun, which are unbound once the solar potential is included, and it does not describe the trapped population. The bound orbits are filled from the parent at small relative velocity, so $f_0^{\rm DD}$ is the relevant quantity even when $w_{\rm esc}$ exceeds the DD dispersions.

Equation~\eqref{eq:delta_DD_final} assumes, however, that all bound orbits through 1~AU are filled up to $f_0^{\rm DD}$, and is therefore an upper bound. The analytic $N_b(r)$ of Eq.~(11) of Ref.~\cite{Penarrubia:2022fyt} requires $w_{\rm esc}(r)\ll\sigma$ and cannot be used for cold parents. For a parent with the kinematics of the stellar thin disk, $\sigma_R=\sigma_z=28~{\rm km\,s^{-1}}$ and $\sigma_\phi=\sigma_R/\sqrt2$, Eq.~\eqref{eq:delta_DD_final} gives $\kappa=0.89$ at 1~AU. The $N$-body-calibrated result of Ref.~\cite{Penarrubia:2022fyt} for the same kinematics is $\delta_{\rm thin}(1\,{\rm AU})=0.356$ (their Fig.~9), i.e.\ $40\%$ of the Liouville bound. We expect a comparable or larger suppression for the colder DD benchmarks. Planetary perturbations, which mainly affect the orbits that reach Jupiter, are discussed in Appendix~\ref{app:jupiter},
and further caveats in Appendix~\ref{app:dd_trapped}.

\begin{table}[t]
\centering
\begin{tabular}{l| c c c c c}
Model & $f_{\rm DD}$ & $\kappa_{\rm DD}(1\,{\rm AU})$ & $\delta_{\text{tr-DD}}(1\,{\rm AU})$ & $\rho_{\text{tr-DD}}(1\,{\rm AU})$ & $\rho_{\text{tr-DD}}/\rho_{\text{tr-MW}}$ \\
 & & & & [GeV\,cm$^{-3}$] & \\
\hline
thin, $h_{\rm DD}=20$~pc, $\sigma_R=\sigma_z$         & 3.2 & $3\times10^{-11}$ & $9\times10^{-11}$ & $4\times10^{-11}$ & $5\times10^{-8}$ \\
thin, $h_{\rm DD}=20$~pc, $\sigma_R=2\sigma_z$        & 3.2 & $7.7\times10^{-3}$ & $0.025$ & $0.011$ & 13 \\
 & & & & & \\
thin, $h_{\rm DD}=50$~pc, $\sigma_R=\sigma_z$          & 1.9 & 0.11 & 0.21 & 0.097 & 110 \\
thin, $h_{\rm DD}=50$~pc, $\sigma_R=2\sigma_z$        & 1.9 & 1.9  & 3.6  & 1.7   & 1900 \\
 & & & & & \\
thin, $h_{\rm DD}=100$~pc, $\sigma_R=\sigma_z$         & 1.1 & 1.06 & 1.16 & 0.53  & 600 \\
thin, $h_{\rm DD}=100$~pc, $\sigma_R=2\sigma_z$        & 1.1 & 0.87 & 0.96 & 0.44  & 490 \\
 & & & & & \\
thick, accreted                   & 0.2 & 0.056--0.082 & 0.011--0.016 & 0.005--0.008 & 6--8 \\
\end{tabular}
\caption{\justifying Liouville upper bound on the density of DD particles
trapped by the Sun, at 1~AU, Eq.~\eqref{eq:delta_DD_final}, for the DD
benchmarks of Table~\ref{tab:dark_disk_df}. $\kappa_{\rm DD}$ is the trapped
density relative to the ambient DD density, and
$\delta_{\text{tr-DD}}=f_{\rm DD}\kappa_{\rm DD}$ relative to the halo
density. $\rho_{\rm MW}=0.46~{\rm GeV\,cm^{-3}}$,
$w_{\rm esc}(1\,{\rm AU})=42.1~{\rm km\,s^{-1}}$ and
$\rho_{\text{tr-MW}}(1\,{\rm AU})=8.9\times10^{-4}~{\rm GeV\,cm^{-3}}$. For a
parent distribution with stellar-thin-disk kinematics the $N$-body-calibrated value is
$0.4$ times the Liouville bound~\cite{Penarrubia:2022fyt}.}
\label{tab:dark_disk}
\end{table}

\subsection{Summary}
\label{subsec:populations_summary}

Four dynamically distinct DM populations may coexist in the Solar System. We normalize each to the halo density $\rho_{\rm MW}$ through $\delta_i=\rho_i/\rho_{\rm MW}$. Tidal trapping erases the memory of the parent distribution (MilkyWay SHM or dark disk)  kinematics, so both trapped populations share the velocity distribution of Eq.~\eqref{eq:veldist_trapped} and differ only in normalization. We consider two DD benchmarks, a thin disk at the \textit{Gaia} EDR3 limit with $h_{\rm DD}=50$~pc, thick and warm enough to feed a sizeable trapped population, and an accreted thick disk.
\begin{enumerate}
  \item[(i)] \textbf{Milky Way halo:} $\delta_{\rm MW}=1$ by definition, with the truncated Maxwellian of Eq.~\eqref{eq:veldist_MW_earth}.
 
  \item[(ii)] \textbf{Trapped from the MW halo:} $\delta_{\text{tr-MW}}=1.9\times10^{-3}$ at 1~AU,  Eq.~\eqref{eq:density_spike}. Only a tiny fraction of the halo particles crossing the Solar System is ever captured.
  
  \item[(iii)] \textbf{Dark disk:} $\delta_{\rm DD}=f_{\rm DD}=1.9$ for the thin, Gaia-saturating disk and $0.2$ for the accreted disk (Sec.~\ref{subsec:dark_disk}), with the stream-like distribution of  Eq.~\eqref{eq:dark_disk_veldist_detector}. Thinner disks allow larger densities, up to $f_{\rm DD}\simeq3.2$ for $h_{\rm DD}=20$~pc, but feed no trapped population.
  \item[(iv)] \textbf{Trapped from the dark disk:} from Eq.~\eqref{eq:delta_DD_final} and Table~\ref{tab:dark_disk}, $\delta_{\text{tr-DD}}=0.21$ for the thin disk with $\sigma_R=\sigma_z$, up to $3.6$ for $\sigma_R=2\sigma_z$, and $0.011$--$0.016$ for the accreted disk. These are upper bounds. The $N$-body-calibrated value is about $0.4$ times smaller~\cite{Penarrubia:2022fyt}.
\end{enumerate}

%%%%%%%%%%%%%%%%%%%%%%%%%%%%%%%%%%%%%%%%%%%%%%%%%%%%%%%%%%%%%%%
\section{Velocity distributions and observable fluxes in the detector frame}
\label{sec:comparing_distributions}

\subsection{Earth frame velocity distributions}

\noindent\underline{\it Milky Way halo:}  
Neglecting the earth orbital velocity \( w_\text{lab}\) in eq.~\eqref{eq:veldist_MW_earth} and integrating this equation over the direction of the detector-frame velocity at fixed speed \(v\) gives
\begin{align}
\tilde{f}^{\rm MW}_\text{lab} (v)\equiv \int {\rm d}\Omega_{\mathbf v}\,f_\text{lab}(\mathbf v)
&=
\frac{1}{\sqrt{\pi}\,N_{\rm esc}u_0 v u_\odot}
\begin{cases}
e^{-(v-u_\odot)^2/u_0^2}
-e^{-(v+u_\odot)^2/u_0^2},
& 0<v<u_{\rm esc}^{\rm MW}-u_\odot,
\\[3pt]
e^{-(v-u_\odot)^2/u_0^2}
-e^{-(u_{\rm esc}^{\rm MW})^2/u_0^2},
& u_{\rm esc}^{\rm MW}-u_\odot\leq v
  <u_{\rm esc}^{\rm MW}+u_\odot,
\\[3pt]
0,
& v\geq u_{\rm esc}^{\rm MW}+u_\odot .
\end{cases}
\label{eq:MW_angular_integral}
\end{align}
 with $\int_0^\infty {\rm d}v\,v^2
\,\tilde{f}_\text{lab}(v)=1$. For \(u_\odot=220\,{\rm km\,s^{-1}}\) and \(u_{\rm esc}^{\rm MW}=544\,{\rm km\,s^{-1}}\), the angular cutoff affects the distribution for velocities above \(v=324\,{\rm km\,s^{-1}}\) and the distribution vanishes above \(v=764\,{\rm km\,s^{-1}}\).\\

\noindent\underline{\it Dark Disk DM:} Unlike the halo, $f_{\rm DD}^{\rm lab}(\mathbf v)$, eq.~\eqref{eq:dark_disk_veldist_detector}, is intrinsically triaxial ($\sigma_{{\rm DD},R}\neq\sigma_{{\rm DD},\phi}\neq\sigma_{{\rm DD},z}$ in general), so its angular integral at fixed speed does not reduce to a closed form the way the spherically symmetric halo distribution does. The quadratic form in the exponent is not constant on a sphere of fixed $|\mathbf v|$ unless the three dispersions coincide. Some of its properties can nevertheless be tackled if we adopt simplifying assumptions. First one can neglect the Sun's radial and vertical peculiar-velocity components, $u_{{\rm lab},R},u_{{\rm lab},z}\ll\Delta u_{\rm lag}$, so that the boost is effectively purely azimuthal. Second,  we can treat the velocity ellipsoid as a sphere with a single eigen dispersion $\sigma_{{\rm DD}}\equiv\sigma_{{\rm DD},R}\approx\sigma_{{\rm DD},\phi}\approx\sigma_{{\rm DD},z}$ to do the angular integral. Then Eq.~\eqref{eq:dark_disk_veldist_detector} collapses to the boosted Gaussian form, same as that of the standard halo, i.e. $f_{\rm DD}^{\rm det}(\mathbf v)\propto\exp[-|\mathbf v+u_{\rm lag}\hat{\boldsymbol\phi}|^2/\sigma_{\rm DD}^2]$ with $u_{\rm lag}\equiv|\Delta u_{\rm lag}|$, so integrating over solid angle at fixed speed $v$ gives, by the same steps as for eq.~\eqref{eq:MW_angular_integral},
\begin{align}
\tilde{f}_{\rm DD}(v)\equiv\int{\rm d}\Omega_{\mathbf v}\,f_{\rm DD}^{\rm lab}(\mathbf v)
&=
\frac{1}{\sqrt{\pi}\,N_{\rm DD}\,\sigma_{\rm DD}\,v\,u_{\rm lag}}
\begin{cases}
e^{-(v-u_{\rm lag})^2/\sigma_{\rm DD}^2}
-e^{-(v+u_{\rm lag})^2/\sigma_{\rm DD}^2},
& 0<v<u_{\rm esc}^{\rm MW}-u_{\rm lag},
\\[3pt]
e^{-(v-u_{\rm lag})^2/\sigma_{\rm DD}^2}
-e^{-(u_{\rm esc}^{\rm MW})^2/\sigma_{\rm DD}^2},
& u_{\rm esc}^{\rm MW}-u_{\rm lag}\leq v
  <u_{\rm esc}^{\rm MW}+u_{\rm lag},
\\[3pt]
0,
& v\geq u_{\rm esc}^{\rm MW}+u_{\rm lag},
\end{cases}
\label{eq:DD_angular_integral}
\end{align}
with $N_{\rm DD}=\mathrm{erf}(z_{\rm DD})-2z_{\rm DD}e^{-z_{\rm DD}^2}/\sqrt\pi$, $z_{\rm DD}\equiv v_{\rm esc}^{\rm MW}/\sigma_{\rm DD}$, the same truncated-Gaussian normalization as $N_{\rm esc}$ but evaluated at the dark disk's dispersion, and again $\int_0^\infty{\rm d}v\,v^2\,\tilde f_{\rm DD}(v)=1$. The functional form of eq.~\eqref{eq:DD_angular_integral} is identical to eq.~\eqref{eq:MW_angular_integral} with $(u_0,u_\odot)\to(\sigma_{\rm DD},u_{\rm lag})$, reflecting that both are boosted, truncated Maxwellians in this approximation; what distinguishes the dark disk is only that $\sigma_{\rm DD},u_{\rm lag}\ll u_0,u_\odot$. Note that eq.~(\ref{eq:DD_angular_integral}) is derived only for analytic illustration. All results shown below are instead based on the numerical integration of 
Eq.~\eqref{eq:dark_disk_veldist_detector}, taking the fact that the three principal dispersions are unequal (as discussed below this equation), so that the exponent depends on both spherical angles independently once $\mathbf v$ is written in
the $(\hat{\mathbf e}_R,\hat{\mathbf e}_\phi,\hat{\mathbf e}_z)$ frame. We 
parametrize the direction of $\mathbf v$ at fixed speed $v=|\mathbf v|$ by a polar angle $\theta\in[0,\pi]$ from $\hat{\mathbf e}_z$ and an azimuth
$\phi\in[0,2\pi]$ in the $(\hat{\mathbf e}_R,\hat{\mathbf e}_\phi)$ plane,
\begin{equation}
  \hat{\mathbf n}(\theta,\phi)=\sin\theta\cos\phi\,\hat{\mathbf e}_R
  +\sin\theta\sin\phi\,\hat{\mathbf e}_\phi+\cos\theta\,\hat{\mathbf e}_z ,
\end{equation}
the same frame in which $(\sigma_R,\sigma_\phi,\sigma_z)$ are defined, so that
\begin{equation}
  \tilde f_{\rm DD}(v) = \int_0^\pi{\rm d}\theta\,\sin\theta
  \int_0^{2\pi}{\rm d}\phi\; f^{\rm lab}_{\rm DD}\big(v\,\hat{\mathbf n}(\theta,\phi)\big).
  \label{eq:dd_angular_integral_num}
\end{equation}

 In the $(R,\phi,z)$ frame 
$\mathbf w_{\rm lab}=(-29.6,\,3.3,\,0.1)~{\rm km\,s^{-1}}$ (magnitude
$29.79~{\rm km\,s^{-1}}) $~\cite{Lee:2015qva}, taken to be independent of time. We fix these values corresponding to the vernal equinox. \\

\noindent\underline{\it Trapped DM:} We now perform the angular integral for the trapped population given by eq.~\eqref{eq:veldist_trapped}. It holds for both trapped populations, from the MilkyWay halo and from the dark disk. This yields 
\begin{equation}
\tilde{f}_{\rm tr}^{,\text{lab}}(v)\equiv \int {\rm d}\Omega_{\mathbf v}\, f_{\rm tr}^{\text{lab}}(\mathbf v) =
\begin{cases}
\displaystyle
\frac{3}{w_{\text{esc}}^3(r_\text{lab})},
& 0\leq v<w_{\text{esc}}(r_\text{lab})-w_\text{lab},
\\[8pt]
\displaystyle
\frac{3\left[w_{\text{esc}}^2(r_\text{lab})-(v-w_\text{lab})^2\right]}
     {4w_{\text{esc}}^3(r_\text{lab})\,v\,w_\text{lab}},
& w_{\text{esc}}(r_\text{lab})-w_\text{lab}\leq v
  <w_{\text{esc}}(r_\text{lab})+w_\text{lab},
\\[8pt]
0,
& v\geq w_{\text{esc}}(r_\text{lab})+w_\text{lab} .
\end{cases}
\label{eq:trapped_angular_integral}
\end{equation}
with $\int_0^\infty {\rm d}v\,v^2
\,
\tilde{f}_{\rm tr}^{\text{lab}}(v)=1.$

\begin{figure*}
    \centering
    \includegraphics[width=0.46\linewidth]{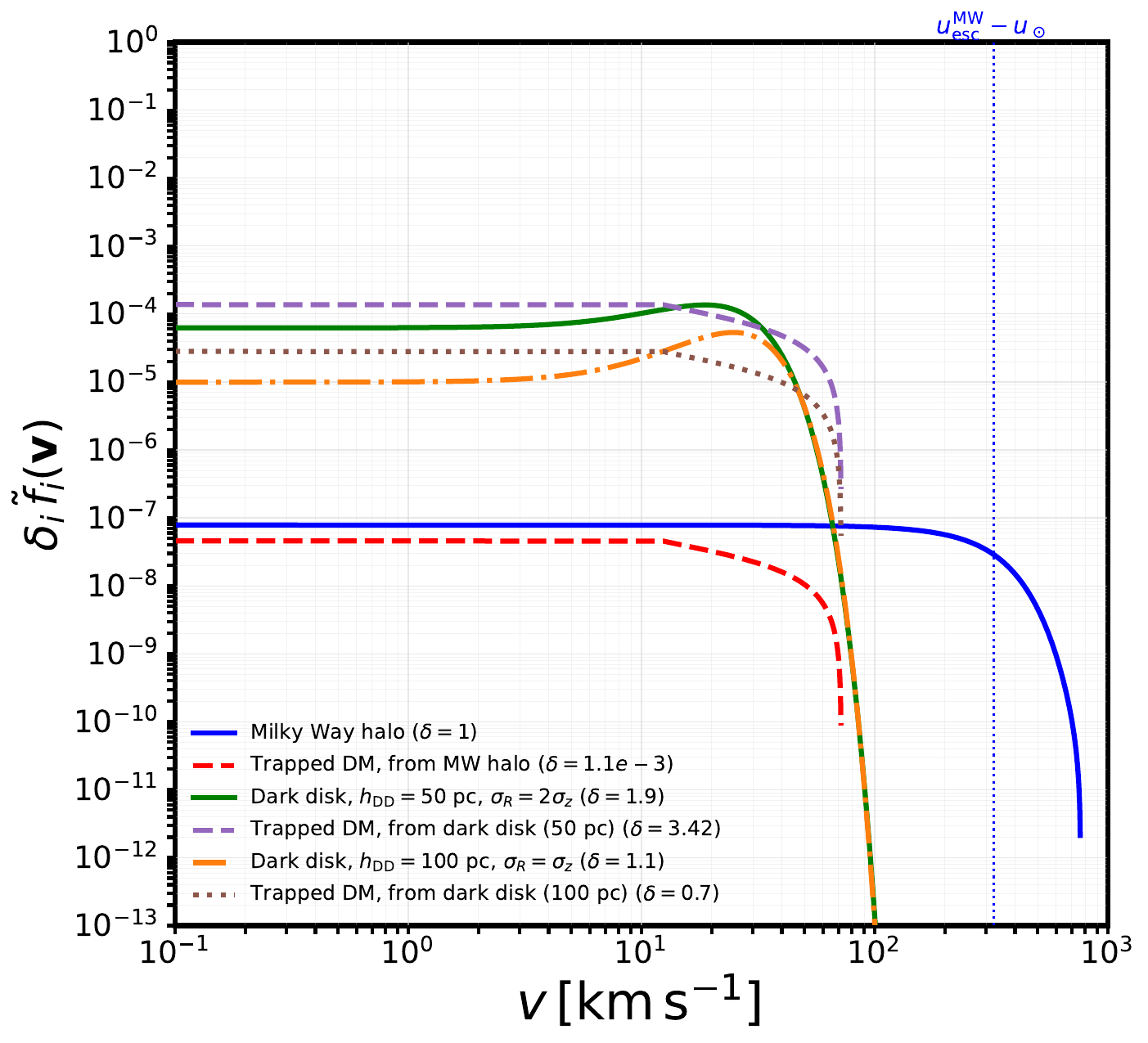}
    \includegraphics[width=0.46\linewidth]{ 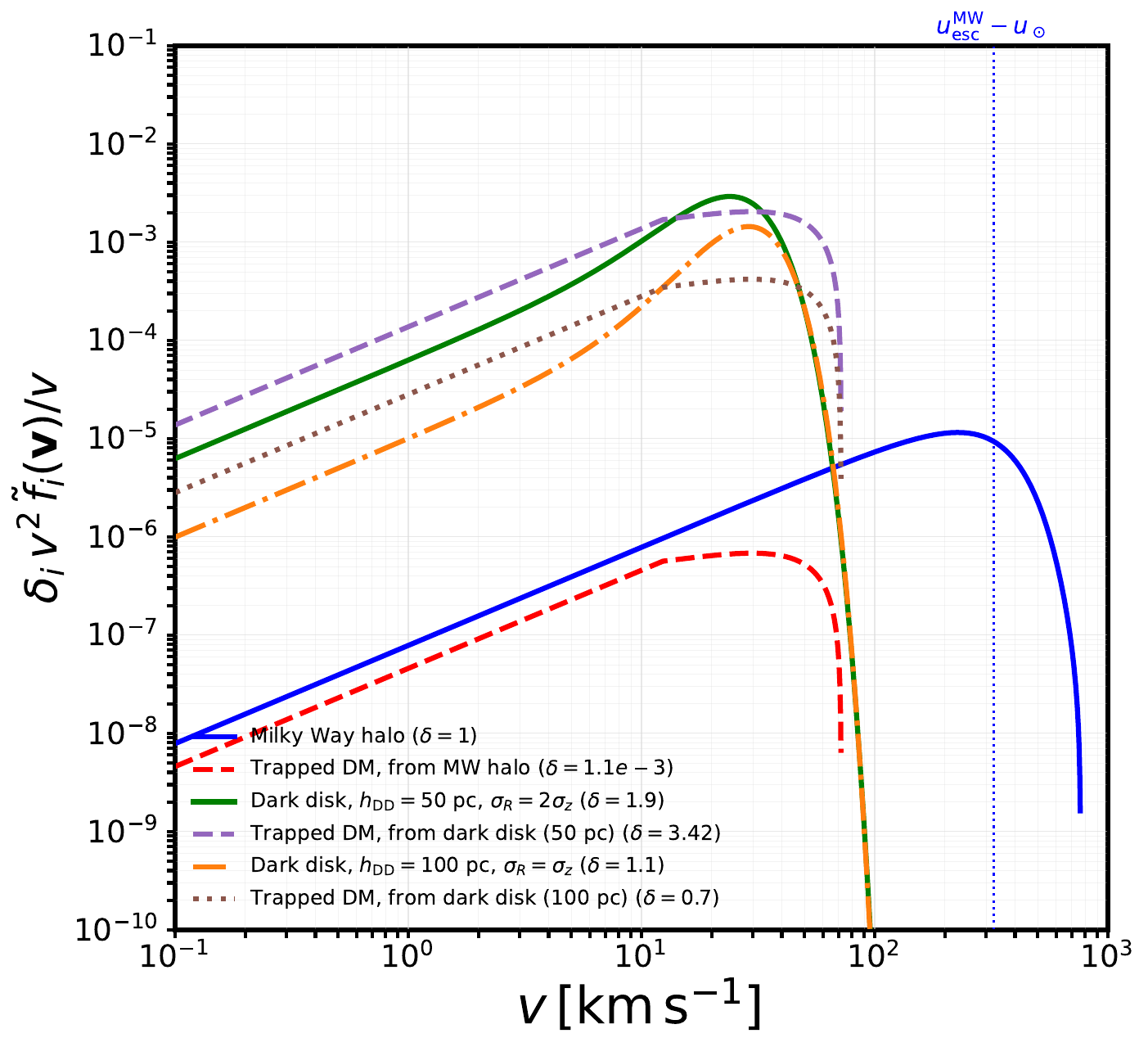}\\

 \caption{\justifying {\it Left panel:} Angular-integrated velocity distributions $\tilde{f}_i$ in the detector frame of the six populations considered: the Milky Way halo ($\tilde f^{\rm MW}_{\rm lab}$, Eq.~\eqref{eq:MW_angular_integral}, blue), DM trapped from the halo ($\tilde f_{\rm tr}^{\rm lab}$, Eq.~\eqref{eq:trapped_angular_integral}, red dashed), and, for the two benchmarks of Table~\ref{tab:dark_disk_df}, the ambient dark disk ($\tilde f_{\rm DD}$, Eq.~\eqref{eq:dd_angular_integral_num}; $h_{\rm DD}=50$~pc with $\sigma_R=2\sigma_z$, green; $h_{\rm DD}=100$~pc with $\sigma_R=\sigma_z$, orange dash-dotted) and DM trapped from it (Eq.~\eqref{eq:trapped_angular_integral}; purple dashed and brown dotted).   
 {\it Right panel:} weighted distributions $\delta_i\,v \,\tilde f_i(v)$. The weights are $\delta_i=\rho_i/\rho_{\rm MW}$ (Table~\ref{tab:fluxes}): $\delta_{\rm MW}=1$, $\delta_{\text{tr-MW}}=1.9\times10^{-3}$, $\delta_{\rm DD}=f_{\rm DD}=1.9$ and $1.1$, and $\delta_{\text{tr-DD}}=f_{\rm DD}\,\kappa_{\rm DD}=1.42$ and $0.47$. Both trapped populations share the same normalized distribution and differ only in their weight. The dark-disk distributions are integrated numerically over angles with the full triaxial velocity ellipsoid, the Sun's peculiar motion and $\mathbf w_{\rm lab}$ fixed at the vernal equinox. Other parameters are $u_0=u_\odot=220~{\rm km\,s^{-1}}$, $u_{\rm esc}^{\rm MW}=544~{\rm km\,s^{-1}}$~\cite{Cirelli:2024ssz}, $w_{\rm esc}(1\,{\rm AU})=42.1~{\rm km\,s^{-1}}$ and $w_{\rm lab}=29.8~{\rm km\,s^{-1}}$. The dotted vertical line marks $v=u_{\rm esc}^{\rm MW}-u_\odot$.}
\label{fig:veldists}
\end{figure*}

This leads to an average speed equal to
\begin{align}
\langle v\rangle &=\int_0^\infty {\rm d}v\,v^3 \int {\rm d}\Omega_{\mathbf v}\,
  f_{\rm tr}^{\text{lab}}(\mathbf v) =\frac{3}{4}w_{\text{esc}}(r_\text{lab})
 +\frac{w_\text{lab}^2}{2w_{\text{esc}}(r_\text{lab})} -\frac{w_\text{lab}^4}{20w_{\text{esc}}^3(r_\text{lab})} \simeq 41.6\,{\rm km\,s^{-1}},
\label{eq:trapped_mean_speed}\\
\end{align}
which is close to with the solar system escape velocity which we have set to the value \(w_{\text{esc}}(r_\text{lab})=42.1\,{\rm km\,s^{-1}}\) and
\(w_\text{lab}=29.8\,{\rm km\,s^{-1}}\).  We present the normalized distributions $\tilde{f}_i$ and weighted distribution $\delta_i \tilde{f}_i$ in the left and right panels of Fig.~\ref{fig:veldists} respectively. These plots show that, as emphasized above, both the DD and trapped populations peak at a much lower velocity than the halo population: $v_{max}=24, 32, 220$~km/sec for the DD, trapped and halo populations respectively.

%%%%%%%%%%%%%%%%%%%%%%%%%%%%%%%%

%%%%%%%%%%%%%%%%%%%%%%%%%%%%%%%%%%%%%%%%%%%%%%%%%%%%%%
\subsection{Minimum speed for direct detection}

The minimum velocity required to register an event above threshold is indicated by $v_{\min}$. Depending on this velocity the recoil rate will be sensitive to a part of this distribution. The part of the inverse speed integral that is relevant for direct detection is
\begin{align}
\eta_i(v_{\min}) &\equiv \int_{v>v_{\min}} dv\,v^2\,\frac{\tilde{f}_{\text{lab}, i}(v)}{v}~.
\label{eq:etadef}
\end{align}
where "i" stands for the DM population considered. Below we will consider possible direct detection from the 4 populations, $i \in \{{\rm MW},\,{\text{tr-MW}},\,{\text{DD}},\,{\text{tr-DD}}\}$,  that is to say from the halo, the disk as well as from both solar system trapped populations, which will allow a proper comparison of the various contributions to the signal.\\

\paragraph{Integral for the MW halo:} For the truncated Maxwellian distribution in Eq.~\eqref{eq:veldist_MW_earth}, taking \(v_{\rm lab}=u_\odot\) gives
\begin{equation}
\eta_{\text{MW}}(v_{\min}) = \frac{1}{2N_{\rm esc}u_\odot}
\begin{cases}
\displaystyle
\operatorname{erf}\!\left(\frac{v_{\min}+u_\odot}{u_0}\right)
-\operatorname{erf}\!\left(\frac{v_{\min}-u_\odot}{u_0}\right)
-\frac{4u_\odot}{\sqrt{\pi}u_0}e^{-z^2},
& 0\leq v_{\min}<u_{\rm esc}^{\rm MW}-u_\odot,
\\[7pt]
\displaystyle
\operatorname{erf}(z)
-\operatorname{erf}\!\left(\frac{v_{\min}-u_\odot}{u_0}\right)
-\frac{2(v_{\rm esc}^{\rm MW}+u_\odot-v_{\min})}
       {\sqrt{\pi}u_0}e^{-z^2},
& u_{\rm esc}^{\rm MW}-u_\odot\leq v_{\min}
  <u_{\rm esc}^{\rm MW}+u_\odot,
\\[7pt]
0,
& v_{\min}\geq u_{\rm esc}^{\rm MW}+u_\odot .
\end{cases}
\label{eq:inverse_speed_MW}
\end{equation}

\paragraph{Dark disk DM:} As explained at the end of Section~\ref{sec:solar_system_trapped_dm}, for the dark disk population we do not use the analytical expression for $\tilde{f}_{\rm lab, DD}$ given by eq.~\eqref{eq:DD_angular_integral} but instead numerically evaluate all the integrals starting from the distribution function $f^{\rm lab}_{\rm DD}$ given by eq.~\eqref{eq:dark_disk_veldist_detector}.\\

\paragraph{Trapped DM:} Similarly for the trapped distribution given by Eq.~\eqref{eq:veldist_trapped} or (\ref{eq:trapped_angular_integral}), one gets
\begin{equation}
\eta_{\rm tr}(v_{\min}) =
\begin{cases}
\displaystyle
\frac{3w_{\text{esc}}^2(r_\text{lab})-w_\text{lab}^2-3v_{\min}^2}
     {2w_{\text{esc}}^3(r_\text{lab})},
& 0\leq v_{\min}<w_{\text{esc}}(r_\text{lab})-w_\text{lab},
\\[9pt]
\displaystyle
\frac{
 [w_{\text{esc}}(r_\text{lab})+w_\text{lab}-v_{\min}]^2
 [2w_{\text{esc}}(r_\text{lab})-w_\text{lab}+v_{\min}]
}{
 4w_{\text{esc}}^3(r_\text{lab})w_\text{lab}
},
& w_{\text{esc}}(r_\text{lab})-w_\text{lab}\leq v_{\min}
  <w_{\text{esc}}(r_\text{lab})+w_\text{lab},
\\[9pt]
0,
& v_{\min}\geq w_{\text{esc}}(r_\text{lab})+w_\text{lab} .
\end{cases}
\label{eq:inverse_speed_trapped}
\end{equation}

\begin{figure*}
    \centering
    \includegraphics[width=0.46\linewidth]{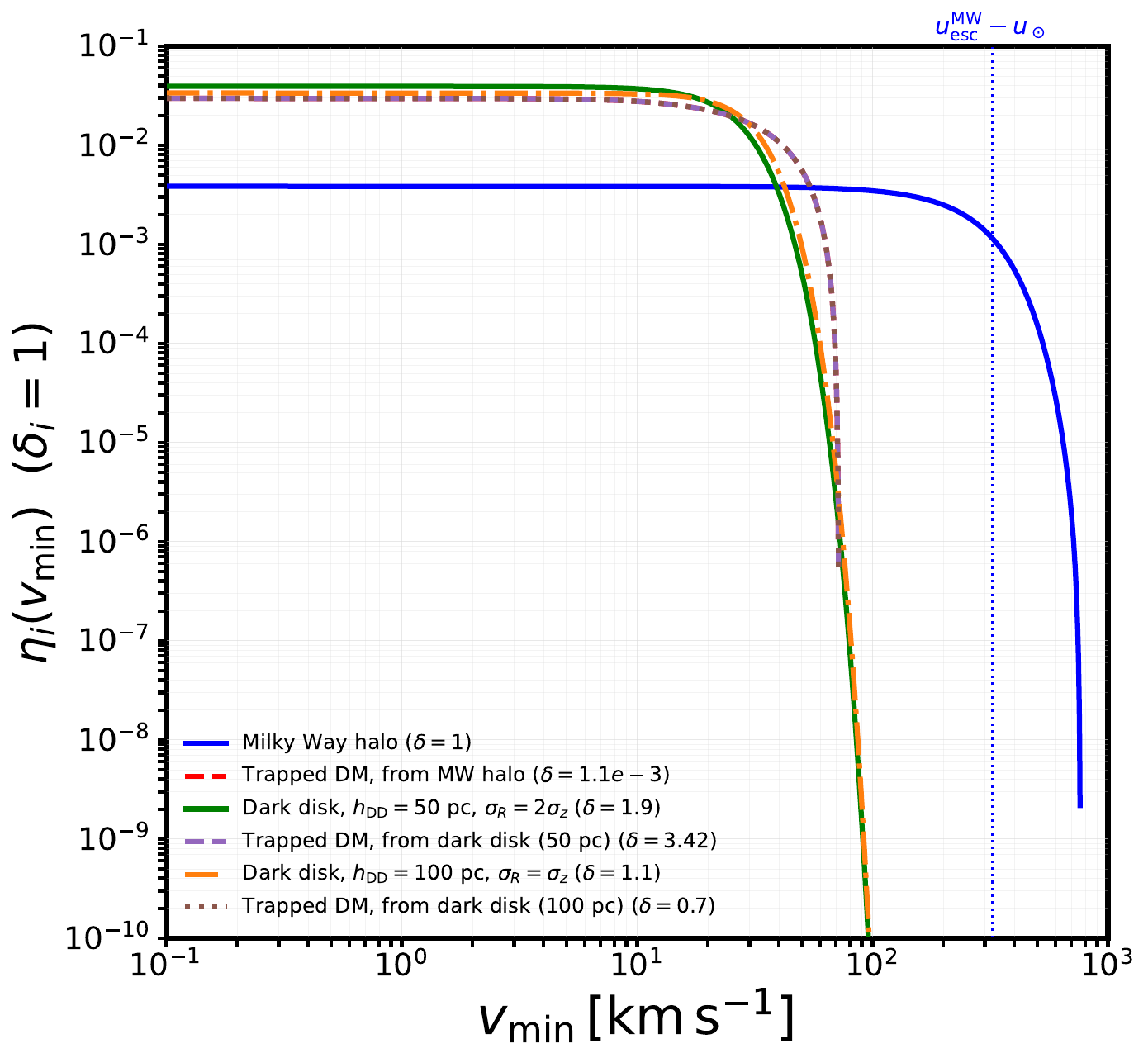}
    \includegraphics[width=0.46\linewidth]{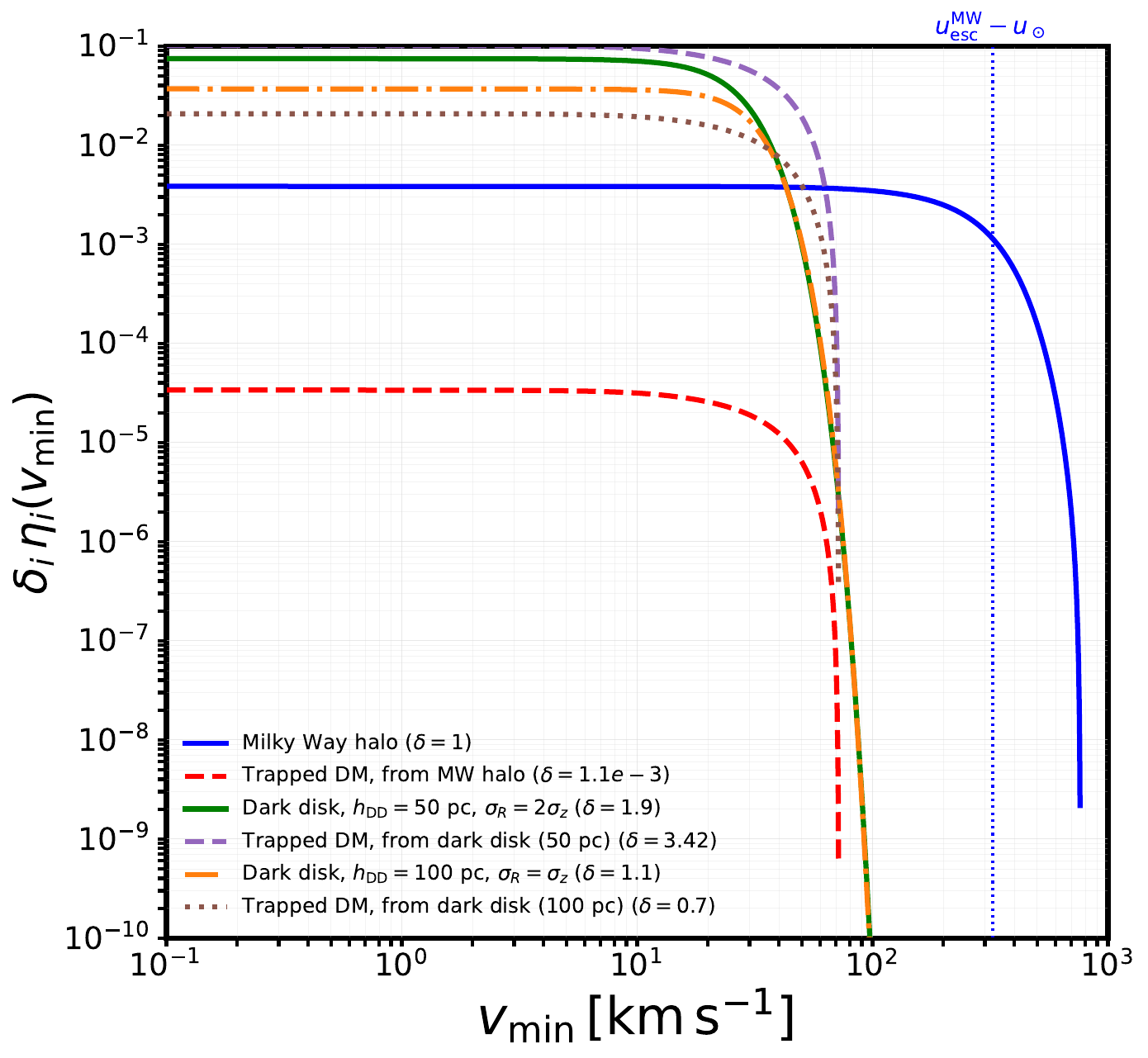}   
 \caption{\justifying Inverse-speed integrals $\eta_i(v_{\min})$, Eq.~\eqref{eq:etadef}, for the populations of Fig.~\ref{fig:veldists}, with the same colour coding. 
 {\it Left panel:} unweighted, $\eta_i(v_{\min})$. 
 {\it Right panel:} weighted by density, $\delta_i\,\eta_i(v_{\min})$, with the same weights as in Fig.~\ref{fig:veldists}. For $v_{\min}\to0$, $\eta_i\to\langle v^{-1}\rangle_i$, with $\langle v^{-1}\rangle^{-1}=260~{\rm km\,s^{-1}}$ for the halo, $33.7~{\rm km\,s^{-1}}$ for both trapped populations, and $34.0$ ($34.6$)~${\rm km\,s^{-1}}$ for the dark disk with $h_{\rm DD}=50$ ($100$)~pc. Per unit density the slow populations therefore scatter $7.5$--$7.7$ times more often at low $v_{\min}$. Their $\eta_i$ vanish above $\simeq70$--$110~{\rm km\,s^{-1}}$, while the halo extends to $764~{\rm km\,s^{-1}}$. The dotted vertical line marks $v_{\min}=u_{\rm esc}^{\rm MW}-u_\odot$.}
\label{fig:etas}
\end{figure*}

 We present the inverse speed integrals $\eta_i$ and the weighted inverse speed integrals in the left and right panels of Fig.~\ref{fig:etas} respectively. 
 As expected there will be no suppression of the signal due to the lower velocity cutoff $v_{min}$, as long as $v_{min}$ is approximatively below the
 velocity where a given distribution peaks, $\sim 200$~km~s$^{-1}$ for the standard halo population and  $\sim 30$~km s$^{-1}$ for the other distributions. 

%%%%%%%%%%%%%%%%%%%%%%%%%%%%%%%%%%
\subsection{Flux}

We now determine the flux of DM particles through the detector carried by each population. These fluxes do not enter directly into the calculation of the direct detection sensitivities, since the detector response is not the same for all particles crossing the detector,  but it is useful to compare the fluxes obtained for the various populations to get an intuition on what is crossing the detector. For population $i$, with density $\rho_i=\delta_i\,\rho_{\rm MW}$ and detector-frame normalized velocity distribution $\tilde{f}_i(\mathbf v)$, the flux is
\begin{equation}
  \Phi_i=\delta_i\,\frac{\rho_{\rm MW}}{m_\chi}\int{\rm d}^3v\;v\,\tilde{f}_i(\mathbf v)
  =\delta_i\,\frac{\rho_{\rm MW}}{m_\chi}\,\langle v\rangle_i~,
  \label{eq:flux}
\end{equation}
where $\langle v\rangle_i$ is the mean speed of population $i$ in the detector frame. Table~\ref{tab:fluxes} lists $\Phi_i$ for $m_\chi=1$~GeV and the four populations:
\begin{enumerate}
  \item the Milky Way halo, $\delta_{\rm MW}=1$, with the boosted, truncated Maxwellian of Eq.~\eqref{eq:veldist_MW_earth}.
  
  \item DM trapped from the halo, $\delta_{\text{tr-MW}}=1.9\times10^{-3}$, Eq.~\eqref{eq:density_spike}. Its phase-space density is $f_0\,\Theta[w_{\rm esc}^2-|\mathbf v+\mathbf w_{\rm lab}|^2]$, with $f_0$ of Eq.~\eqref{f0value}, i.e.\ uniform inside the bound velocity sphere.
  
  \item The dark disk, $\delta_{\rm DD}=f_{\rm DD}$, with the stream-like distribution of Eq.~\eqref{eq:dark_disk_veldist_detector}, for the two benchmarks of Table~\ref{tab:dark_disk_df}: $h_{\rm DD}=50$~pc with $\sigma_R=2\sigma_z$ ($f_{\rm DD}=1.9$) and $h_{\rm DD}=100$~pc with $\sigma_R=\sigma_z$ ($f_{\rm DD}=1.1$). 
  
  \item DM trapped from the dark disk. Its phase-space density fills the same bound velocity sphere, but at the level set by the dark disk, $f_0^{\rm DD}\,\Theta[w_{\rm esc}^2-|\mathbf v+\mathbf w_{\rm lab}|^2]$, with $f_0^{\rm DD}$ of Eq.~\eqref{eq:f0_DD} instead of $f_0$. Its density is therefore $\delta_{\text{tr-DD}}=\frac{4\pi}{3}w_{\rm esc}^3\,m_\chi f_0^{\rm DD}/\rho_{\rm MW}=f_{\rm DD}\,\kappa_{\rm DD}$, Eq.~\eqref{eq:delta_DD_final}. This analytical estimate corresponds to the maximum of trapped population resulting from Liouville theorem. Simulations~\cite{Penarrubia:2022fyt} indicate the trapped densities to be at least $0.4$ times the analytical estimate (Table~\ref{tab:dark_disk}).  In units of $n_{\rm MW}=\rho_{\rm MW}/m_\chi$, the filling levels are $f_0=6.1\times10^{-9}\,n_{\rm MW}\,({\rm km\,s^{-1}})^{-3}$ for the halo and $0.4\,f_0^{\rm DD}=4.5\times10^{-6}$ and $1.5\times10^{-6}\,n_{\rm MW}\,({\rm km\,s^{-1}})^{-3}$ for the $h_{\rm DD}=50$ and $100$~pc disks, i.e.\ $750$ and $250$ times larger. Since only the level differs, not the support of the velocity sphere, the normalized velocity distribution, Eq.~\eqref{eq:veldist_trapped}, and the mean speed are the same as for population~2.
\end{enumerate}

\begin{table}[t]
\centering
\begin{tabular}{l c c c}
Population $i$ & $\delta_i=\rho_i/\rho_{\rm MW}$ & $\langle v\rangle_i$~[km\,s$^{-1}$] & $\Phi_i$~[cm$^{-2}$\,s$^{-1}$] \\
\hline\hline
Milky Way halo                                 & $1$                & 322  & $1.48\times10^{7}$ \\
Trapped (from MW halo)                         & $1.9\times10^{-3}$ & 41.6 & $3.6\times10^{3}$ \\
\hline
Dark disk, $h_{\rm DD}=50$~pc, $\sigma_R=2\sigma_z$  & $1.9$  & 38.3 & $3.4\times10^{6}$ \\
Trapped (from dark disk, $h_{\rm DD}=50$~pc)         & $1.42$ & 41.6 & $2.7\times10^{6}$ \\
\hline
Dark disk, $h_{\rm DD}=100$~pc, $\sigma_R=\sigma_z$  & $1.1$  & 39.8 & $2.0\times10^{6}$ \\
Trapped (from dark disk, $h_{\rm DD}=100$~pc)        & $0.47$ & 41.6 & $8.9\times10^{5}$ \\
\hline
\end{tabular}
\caption{\justifying Density relative to the halo, mean detector-frame speed averaged over the year, and flux, Eq.~\eqref{eq:flux}, of each DM population for $m_\chi=1$~GeV and $\rho_{\rm MW}=0.46~{\rm GeV\,cm^{-3}}$. The fluxes scale as $1/m_\chi$.}
\label{tab:fluxes}
\end{table}

Even when their densities are comparable to or larger than the halo density, the slow populations carry $4$--$17$ times less flux, because their mean speeds, $\simeq40~{\rm km\,s^{-1}}$, are set by the motion of the Earth and the Sun rather than by the Galactic potential. Their importance for low-threshold detection comes instead from the inverse-speed weighting of the scattering rate, which is discussed in the next sections.

%%%%%%%%%%%%%%%%%%%%%%%%%%%%%%%%%%%%%%%%%%%%%%%%%%%%%%%%%%%%%%%

\section{Scattering rates in futuristic direct detection experiments}\label{sec:scattering}

\subsection{ Superfluid $^4$He experimental features}
\label{sec:scatteringA}

Among the various types of experiments that will be potentially efficient for probing a low velocity population, the superfluid $^4$He ones are quite promising, see~\cite{Schutz:2016tid}. In this section we determine which sensitivities they are expected to have. To this end,  we use the measured structure functions of $^4$He as reported in Ref.~\cite{Dmowski2017}. This allows for a more accurate determination of these sensitivities for the trapped population as well as for the standard halo component in general (independently of this trapped population).

The first prototype of a superfluid $^4$He detector, the $\simeq10~{\rm g}$ HeRALD of the SPICE/HeRALD collaboration, measured a quantum-evaporation gain of $0.15\pm0.01$ and reached a nuclear-recoil threshold of $145~{\rm eV}$ at $5\sigma$, which corresponds to sensitivity to DM masses above $\simeq220~{\rm MeV}$~\cite{SPICE:2023tru}. DELight, which reads out the evaporated atoms with large-area magnetic microcalorimeters, has commissioned a demonstrator cell. It targets a $20~{\rm eV}$ threshold for a $1~{\rm kg\,day}$ first phase and $10~{\rm eV}$ for a second phase~\cite{vonKrosigk:2022vnf,Solmaz:2025xiq}. A superfluid-$^3$He bolometer, QUEST-DMC, projects sub-eV nuclear-recoil thresholds~\cite{QUEST-DMC:2023nug}. Reaching the meV scale requires sensitivity to single quasiparticles. A roton or phonon, with  binding energy of an atom to the liquid surface above $0.62~{\rm meV}$, can evaporate a single atom. That atom can then be counted calorimetrically~\cite{Hertel:2018aal,Maris:2017xvi}. 
Projections for such detectors exist. Ref.~\cite{Hertel:2018aal} consider successive generations with (threshold, target mass, run time) of $(40~{\rm eV},10~{\rm g},100~{\rm d})$, $(10~{\rm eV},1~{\rm kg},1~{\rm yr})$, $(0.1~{\rm eV},10~{\rm kg},1~{\rm yr})$ and $(1~{\rm meV},100~{\rm kg},1~{\rm yr})$.  Ref.~\cite{Maris:2017xvi} also shows that single-atom sensitivity would extend the reach to DM masses  down to $\sim0.6~{\rm MeV}$ masses. The energy window $0.62$--$4~{\rm meV}$ adopted in this work corresponds to this ultimate threshold. Similar considerations have been made in refs.~\cite{Schutz:2016tid,Knapen:2016cue}. 
Because the slow DM populations we consider in this work carry kinetic energies below $\sim10~{\rm eV}$ for $\mchi\lesssim0.5~{\rm GeV}$, and only a moderate fraction of this kinetic energy can be absorbed by the detector material, the enhancement we find is accessible only to detectors with thresholds well below an eV.

A key property of superfluid $^4$He detectors is that, for  momentum transfers below a few keV, a DM particle no longer scatters off an isolated helium nucleus. The momentum it transfers, $q\lesssim2\mchi v$, corresponds to wavelengths $2\pi/q\gtrsim3~{\rm \AA}$, comparable to or larger than the interatomic spacing ($\simeq3.6~{\rm \AA}$ in the liquid).
DM therefore couples to the density of the superfluid as a whole. If the nuclear interaction is a contact one, the DM couples to the Fourier component $\rho_{\bm q}=\sum_j e^{i\bm q\cdot\bm r_j}$ of the nuclear density. The medium-dependent part of the rate is then entirely contained in the dynamic structure factor
\begin{equation}
  S(\bm q,\omega)=\frac{1}{N}\sum_f \big|\langle f|\rho_{\bm q}|0\rangle\big|^2\,
  \delta\!\big(\omega-E_f\big)~.
  \label{eq:Sdef}
\end{equation}
This is the probability per nucleon per unit energy that a density perturbation of momentum $\bm q$ deposits energy $\omega$ in the liquid and $\rho_q$ is the energy density operator. The sum runs over all final states $f$ of the $N$-atom system, not only over one-quasiparticle states. For an isotropic liquid $S$ depends only on $q=|\bm q|$. The normalization is $\int{\rm d}\omega\,\omega\,S(q,\omega)=q^2/2\mHe$ (the $f$-sum rule). For a gas of free atoms $S$ would collapse onto the free-recoil line $\omega=q^2/2\mHe$. In He-II (superfluid phase of $^4{\rm He}$) this happens only for $Q\gg2~{\rm \AA^{-1}}$.

We use the dynamic structure factor measured by inelastic neutron scattering by Dmowski et al.~\cite{Dmowski2017}, taken from the numerical data behind their Fig.~1(a). The data were recorded in the superfluid phase of liquid $^4$He (He-II, below the lambda point $T_\lambda=2.17~{\rm K}$) at $T=1.83~{\rm K}$, on an absolute scale (${\rm meV^{-1}}$), on a grid $0.345\le Q\le3.0~{\rm \AA^{-1}}$ (step $0.015~{\rm \AA^{-1}}$) and $-0.45~{ \rm meV}\le\omega\le4.01~{\rm meV}$ (step $0.02~{\rm meV}$).\footnote{Negative energy transfers correspond to neutrons that gain energy from the liquid by absorbing a thermally excited quasiparticle. At finite temperature the two sides of the spectrum are related by detailed balance, $S(-q,-\omega)=e^{-\omega/k_BT}\,S(q,\omega)$. At $T=1.83~{\rm K}$, where $k_BT\simeq0.16~{\rm meV}$, the energy-gain side is suppressed by $e^{-\Delta/k_BT}\sim10^{-2}$ at the roton gap. The region around $\omega=0$ also contains the quasi-elastic line, broadened by the instrumental resolution, which extends to small negative $\omega$. Only energy deposition, $\omega>0$, is relevant here.}

\begin{figure}
    \centering
    \includegraphics[width=0.48\linewidth]{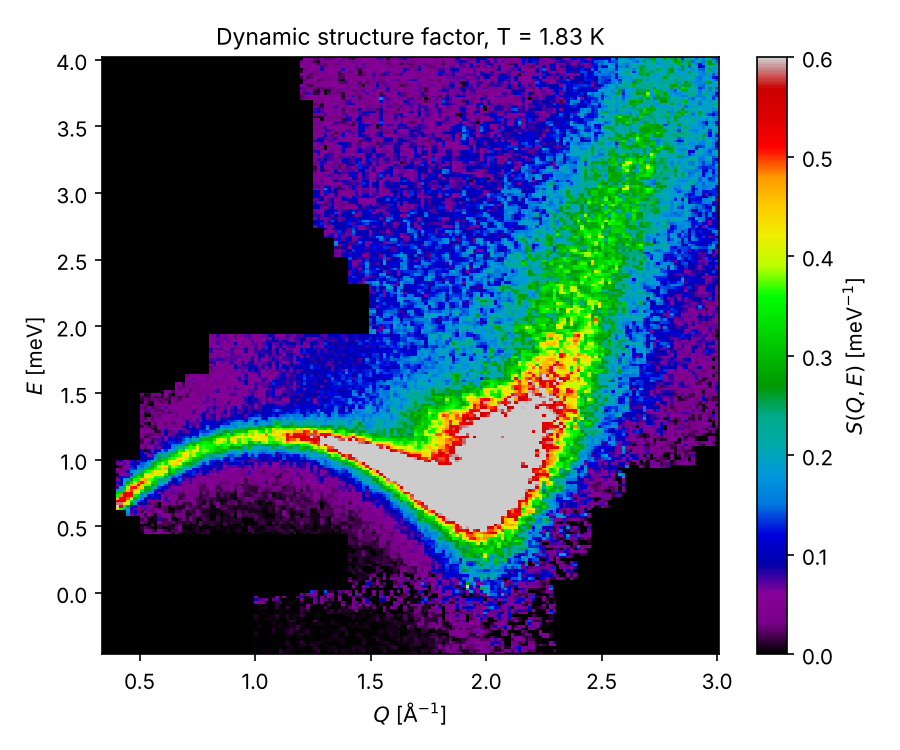}\includegraphics[width=0.48\linewidth]{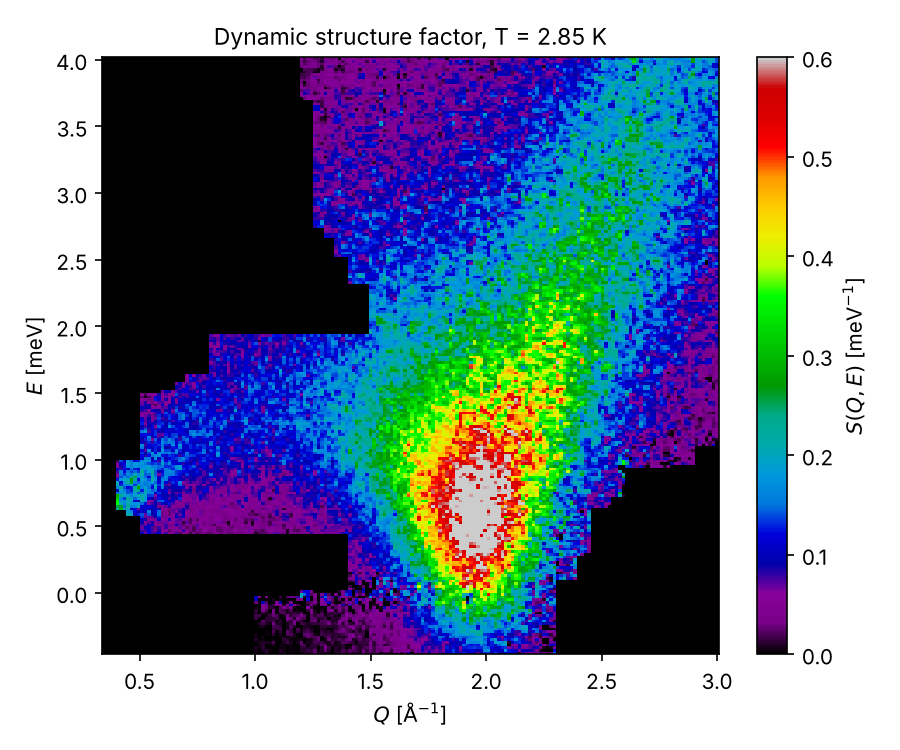}
    \caption{\justifying
    Dynamic structure factor $S(Q,\omega)$ of liquid $^4$He measured by Dmowski et al.~\cite{Dmowski2017} at $T=1.83~{\rm K}$ (superfluid phase (left) used throughout this work) and $2.85~{\rm K}$ (normal fluid, right), reconstructed from the numerical data of their Fig.~1(a), in absolute units of ${\rm meV}^{-1}$. The phonon-maxon-roton branch and the continuum above it are clearly visible (see text). The rate calculation uses this measured response directly instead of the free-recoil relation $\omega=q^2/(2\mHe)$.}
    \label{fig:He_Sqw}
\end{figure}

They are shown in Fig.~\ref{fig:He_Sqw}, together with data for the normal liquid (He-I) at $2.85~{\rm K}$ for comparison. Momenta are converted with $q=(\hbar c)\,Q$, $\hbar c=1973.27~{\rm eV\,\AA}$, so the grid covers $0.68\le q\le5.9~{\rm keV}$. 
In the superfluid the response (left panel) is dominated by a sharp single-quasiparticle branch, at the roton momentum, $Q\simeq1.93~{\rm \AA^{-1}}$, $S(Q,\omega)$ peaks at $\omega\simeq0.71~{\rm meV}$ with value of $2.1~{\rm meV^{-1}}$. In the normal liquid (right panel) the quasiparticles (low momenta region) are strongly damped. A superfluid target therefore concentrates the response in narrow, well-defined excitations, which is what makes it attractive for DM detection.

Two features dominate the measured response. The first is the single-quasiparticle branch $\omega=\epsilon(q)$. It is linear at small $q$, with $\epsilon\simeq c_sq$ and sound speed $c_s\simeq238~{\rm m\,s^{-1}}\simeq7.9\times10^{-7}\,c$ (phonons). It rises to the maxon, $\epsilon\simeq1.2~{\rm meV}$ at $Q\simeq1.1~{\rm \AA^{-1}}$, and falls to the roton minimum $\Delta\simeq0.74~{\rm meV}$ at $Q_R\simeq1.93~{\rm \AA^{-1}}$ ($q_R\simeq3.8~{\rm keV}$). The roton peak is the strongest feature of the data, $S\simeq2.4~{\rm meV^{-1}}$. The second structure is a multi-excitation continuum above the branch. Only at the largest $Q$ of the grid does the response start to approach the free-recoil line.

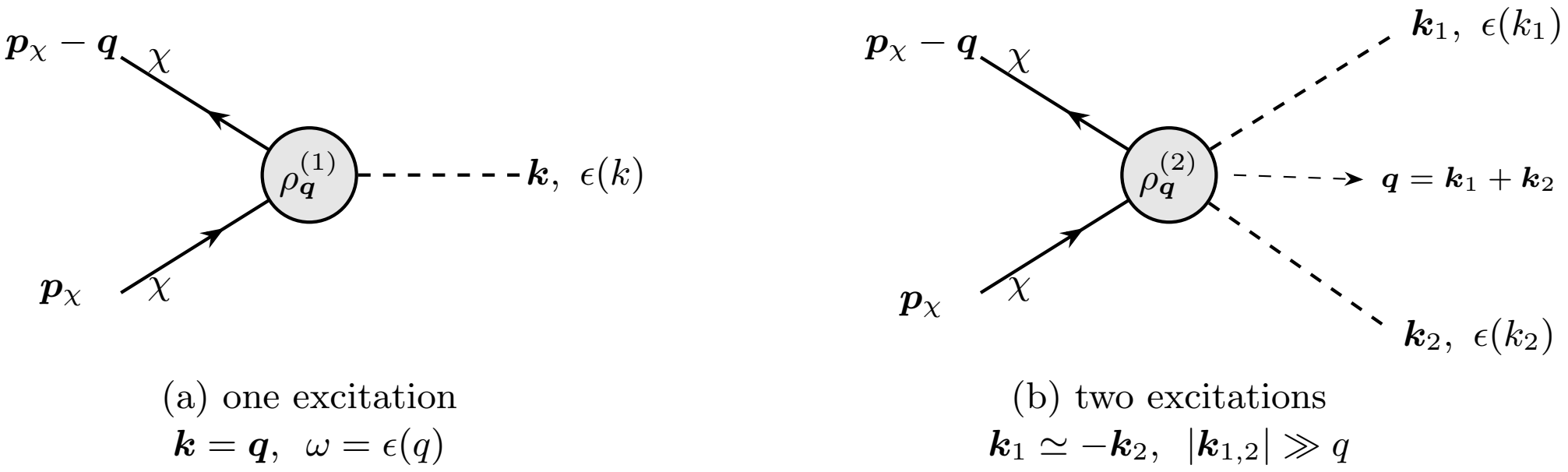
\begin{figure*}[t]
\centering
\begin{tikzpicture}[scale=1.0, every node/.style={font=\small}]
 \begin{scope}
  \coordinate (Va) at (0,0);
  \draw[fermion] (-1.6,-1.0) -- (Va) node[midway, below left=10pt] {$\chi$};
  \draw[fermion] (Va) -- (-1.6, 1.0) node[midway, above left=10pt] {$\chi$};
 % \filldraw[vertex] (Va) circle (3.6pt);
  \node[blob] (B) at (Va) {$\rho^{(1)}_{\bm q}$};
  \draw[phonon] (B) -- ++(1.8,0);
  \node at (2.35,0) {$\bm k,\ \epsilon(k)$};
  \node at (-2.1,-1.) {$\bm p_\chi$};
  \node at (-2.1, 1.1) {$\bm p_\chi-\bm q$};
  \node[align=center] at (0,-2.1) {(a) one excitation\\[1pt] $\bm k=\bm q$, $\ \omega=\epsilon(q)$ };
 \end{scope}
 \begin{scope}[xshift=7.3cm]
  \coordinate (Vb) at (0,0);
  \draw[fermion] (-1.6,-1.0) -- (Vb) node[midway, below left=10pt] {$\chi$};
  \draw[fermion] (Vb) -- (-1.6, 1.0) node[midway, above left=10pt] {$\chi$};
  \node[blob] (B) at (Vb) {$\rho^{(2)}_{\bm q}$};
  \draw[phonon] (B) -- ++(32:2.3) coordinate (K1);
  \draw[phonon] (B) -- ++(-35:2.3) coordinate (K2);
  \node at ($(K1)+(0.75,0.05)$) {$\bm k_1,\ \epsilon(k_1)$};
  \node at ($(K2)+(0.75,-0.05)$) {$\bm k_2,\ \epsilon(k_2)$};
  \draw[-{Stealth[length=1.6mm]}, dashed] ($(B)+(0.55,0)$) -- ++(-2:1.1) node[right=1pt] {\scriptsize $\bm q=\bm k_1+\bm k_2$};
  \node at (-2.1,-1.1) {$\bm p_\chi$};
  \node at (-2.1, 1.1) {$\bm p_\chi-\bm q$};
  \node[align=center] at (0,-2.1) {(b) two excitations\\[1pt] $\bm k_1\simeq-\bm k_2$, $\ |\bm k_{1,2}|\gg q$};
 \end{scope}
\end{tikzpicture}
\caption{\justifying
The two channels by which DM couples to the density operator $\rho_{\bm q}$ of the superfluid. (a) The linear piece of $\rho_{\bm q}$ creates a single quasiparticle (phonon, maxon or roton) whose momentum equals the net momentum transfer $\bm q$, so the energy deposit lies on the dispersion curve, $\omega=\epsilon(q)$. (b) The quadratic piece, present because the liquid is strongly interacting, creates a pair whose momenta need only add up to $\bm q$. A nearly back-to-back pair carries an energy $\omega=\epsilon(k_1)+\epsilon(k_2)$ far above $\epsilon(q)$ at small net momentum transfer.}
\label{fig:phonon_vs_multiphonon}
\end{figure*}

Because helium is a strongly interacting superfluid, the density operator is not linear in the quasiparticle fields. Expanded in creation and annihilation operators, $\delta\rho_{\bm q}=\rho^{(1)}_{\bm q}+\rho^{(2)}_{\bm q}+\dots$, the linear piece creates one quasiparticle and the quadratic piece creates a pair. The two terms give the two structures of $S(q,\omega)$, and they have very different kinematics (Fig.~\ref{fig:phonon_vs_multiphonon}).

In the one-excitation channel (left panel, Fig.~\ref{fig:phonon_vs_multiphonon}), momentum conservation at the vertex fixes the quasiparticle momentum to the momentum lost by the DM, $\bm k=\bm q$. The energy deposit is then fixed by the dispersion relation, $\omega=\epsilon(q)$. Since $q$ is itself bounded by the DM kinematics, $q\le2\mu_{\chi{\rm He}}v\simeq2\mchi v$ for $\mchi\ll\mHe$, so is the energy. On the linear phonon branch
\begin{equation}
    \omega\le c_s\,q_{\max}\simeq2\,c_s\,\mchi v ,
    \qquad
    \frac{\omega}{\tfrac12\mchi v^2}\le\frac{4c_s}{v}.
    \label{eq:onephonon_bound}
\end{equation}
A single phonon can thus absorb at most a fraction $4c_s/v$ of the DM kinetic energy. This fraction is $3\times10^{-3}$ for $v=300~{\rm km\,s^{-1}}$ and $1.3\times10^{-2}$ for $v=72~{\rm km\,s^{-1}}$, the largest Earth-frame speed of the trapped population. Requiring this maximal deposit to exceed the analysis threshold $\omega_{\min}=0.62~{\rm meV}$ gives $\mchi\gtrsim\omega_{\min}/(2c_sv_{\max})$. This is $\simeq0.15~{\rm MeV}$ for halo DM ($v_{\max}=764~{\rm km\,s^{-1}}$) but $\simeq1.6~{\rm MeV}$ for trapped DM, i.e. lighter particles cannot produce an observable single phonon at all.

In the two-excitation channel (right panel, Fig.~\ref{fig:phonon_vs_multiphonon}) the vertex emits two quasiparticles, and only their vector sum is fixed,
\begin{equation}
  \bm k_1+\bm k_2=\bm q ,\qquad \omega=\epsilon(k_1)+\epsilon(k_2).
\end{equation}
Here $\bm q$ is the net momentum transfer, the total momentum lost by the DM and absorbed by the liquid as a whole. This is not the momentum carried by either quasiparticle. Because only the sum is constrained, the pair can be emitted nearly back to back, $\bm k_1\simeq-\bm k_2$ with $k_{1,2}\gg q$. Each member then carries a large momentum and energy while the net momentum stays small. The energy deposit in the detector is no longer tied to $q$, and a light DM particle can transfer an $\mathcal{O}(1)$ fraction of its kinetic energy. This is the process that extends the reach of superfluid helium to sub-MeV masses~\cite{Schutz:2016tid}. In the measured data it appears as the continuum above the single-excitation branch.

\subsection{Kinematics and the minimum speed}
\label{subsec:vmin}

A DM particle of mass $\mchi$ and velocity $\bm v$ that transfers momentum $\bm q$ to the liquid deposits energy
\begin{equation}
  \omega=\bm q\cdot\bm v-\frac{q^2}{2\mchi}.
\end{equation}
Since $\bm q\cdot\bm v\le qv$, a given point $(q,\omega)$ of the response can be reached only if
\begin{equation}
  v\ \ge\ v_{\rm min}(q,\omega)=\frac{\omega}{q}+\frac{q}{2\mchi}.
  \label{eq:vmin}
\end{equation}

 The first term, $\omega/q$, is the phase velocity of the excitation that is created. The second, $q/2\mchi$, is the recoil the DM must absorb to give up momentum $q$. 
 At fixed $\omega$ the minimum over $q$ is reached at $q_*=\sqrt{2\mchi\omega}$, where $v_{\min}=\sqrt{2\omega/\mchi}$. 

\begin{figure*}
    \centering
    \includegraphics[width=0.42\linewidth]{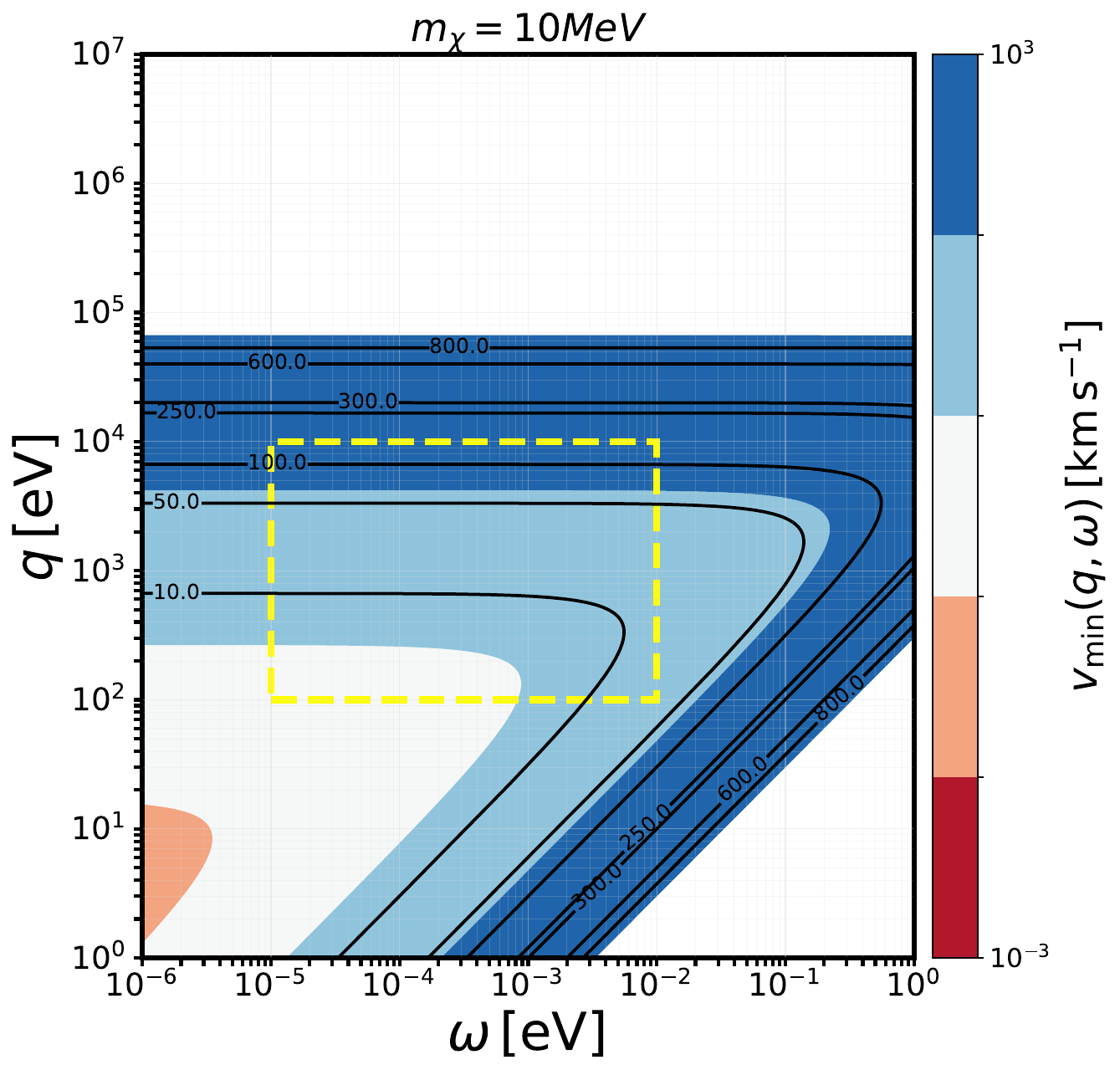}\hspace{0.04\linewidth}
    \includegraphics[width=0.42\linewidth]{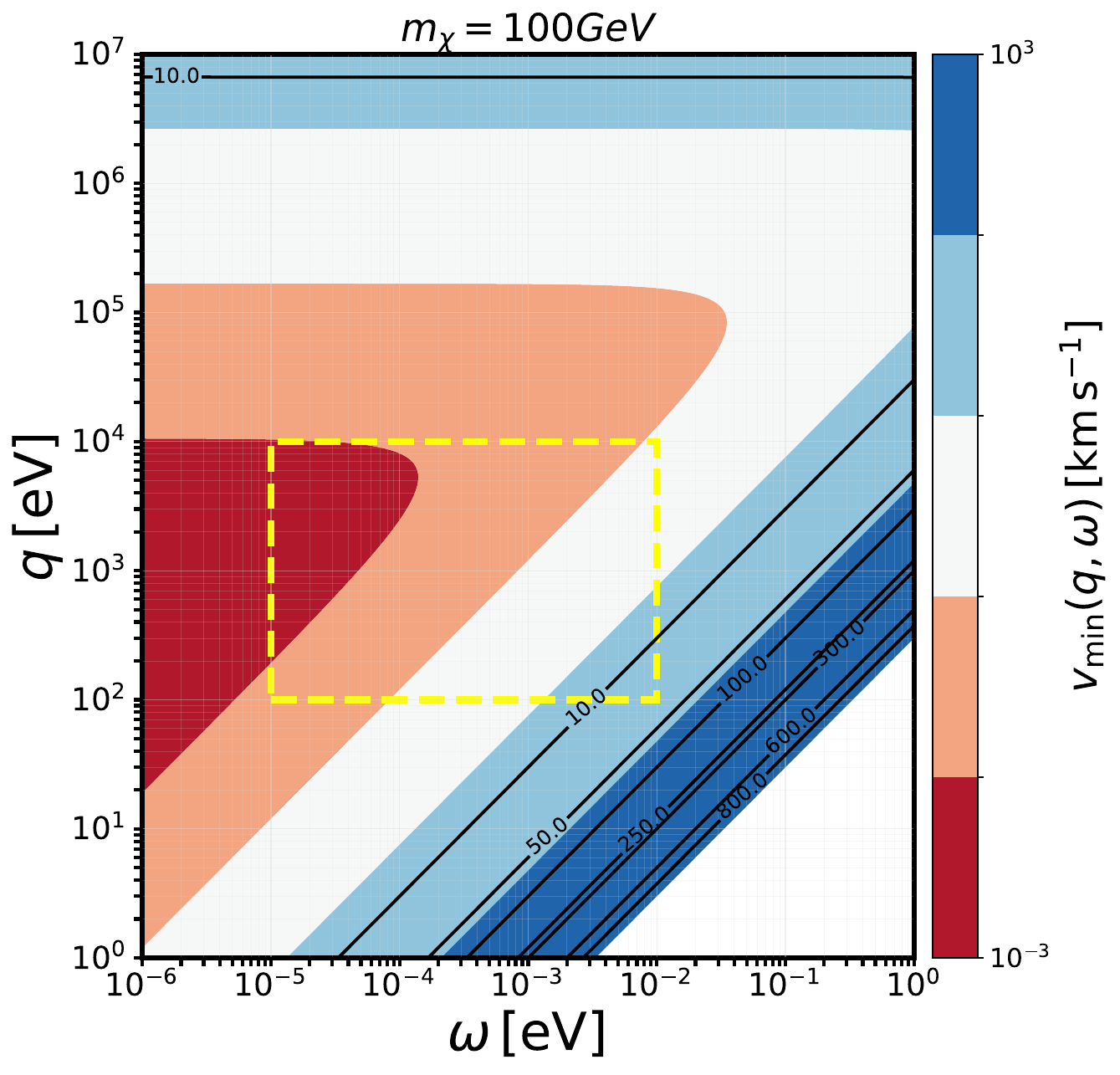}
    \caption{\justifying
    Minimum DM speed $v_{\min}(q,\omega)$ of Eq.~\eqref{eq:vmin}, in ${\rm km\,s^{-1}}$, for $\mchi=10~{\rm MeV}$ (left) and $100~{\rm GeV}$ (right). The dashed box marks the $(q,\omega)$ region of the low-energy He response; the measured grid of Fig.~\ref{fig:He_Sqw} lies inside it ($0.68\le q\le5.9~{\rm keV}$, $\omega\le4~{\rm meV}$). The in-line labeled contours (10--800~${\rm km\,s^{-1}}$) cover the speeds of the different populations: trapped DM ($\le72~{\rm km\,s^{-1}}$ in the Earth frame), the dark disk (dispersion $28~{\rm km\,s^{-1}}$) and the halo (up to $764~{\rm km\,s^{-1}}$).}
    \label{fig:vmin}
\end{figure*}

Fig.~\ref{fig:vmin} shows $v_{\min}(q,\omega)$ for $\mchi=10~{\rm MeV}$ and $100~{\rm GeV}$; the dashed box marks the $(q,\omega)$ region of the low-energy He response. At $10~{\rm MeV}$ the recoil term dominates throughout the measured grid. There $v_{\min}$ grows from $\simeq10~{\rm km\,s^{-1}}$ at $q=0.7~{\rm keV}$ to $\simeq57~{\rm km\,s^{-1}}$ at the roton and to $\simeq90~{\rm km\,s^{-1}}$ at $q=5.9~{\rm keV}$. Phonons are within reach of all populations, but the roton region only for the faster part of each. At $100~{\rm GeV}$ the recoil term is negligible, and $v_{\min}\lesssim2~{\rm km\,s^{-1}}$ everywhere on the measured grid. Every particle of every population, including the slowest trapped and dark-disk particles, can then excite the full measured response.\\

\subsection{Single-atom scattering and the full energy range}
\label{subsec:single_atom}

The measured response of Fig.~\ref{fig:He_Sqw} ends at $Q=3~{\rm \AA^{-1}}$ and $\omega=4.01~{\rm meV}$. A DM particle can, however, transfer much more than this. Its largest momentum transfer is $q_{\max}=2\mu_{\chi{\rm He}}v$. Its largest
energy deposit, reached when the struck atom recoils freely, is
\begin{equation}
  \omega_{\max}=\frac{2\mu_{\chi{\rm He}}^2v_{\max}^2}{\mHe}~.
  \label{eq:wmax}
\end{equation}
For halo DM ($v_{\max}=764~{\rm km\,s^{-1}}$) this gives $8.5~{\rm eV}$ at $\mchi=50~{\rm MeV}$ and $45~{\rm keV}$ at $100~{\rm GeV}$. For the trapped population ($v_{\max}=72~{\rm km\,s^{-1}}$) the corresponding values are $75~{\rm meV}$ and $0.4~{\rm keV}$. Most of the phase space available to halo DM therefore lies outside the measured grid. Here the struck atom no longer excites collective modes of the liquid but recoils as a single particle. The dynamic structure factor, Eq.~\eqref{eq:Sdef}, describes both regimes by construction.

The phonon-roton structure of $S(q,\omega)$ appears when the momentum transfer is comparable to the inverse interatomic spacing and the energy transfer is comparable to the He-He interaction energy. The relevant energy scales are the depth of the pair potential, $\simeq0.9~{\rm meV}$, and the zero-point kinetic energy per atom, $\langle K\rangle\simeq1.2~{\rm meV}$. When $q$ and $\omega$ are both large compared with these scales, the struck atom leaves its neighbours before it can interact with them. The scattering then probes only the momentum distribution $n(\bm p)$ of a single atom in the liquid. This is the impulse approximation (IA),
\begin{equation}
  S_{\rm IA}(q,\omega)=\int{\rm d}^3p\;n(\bm p)\,
  \delta\!\left(\omega-\frac{q^2}{2\mHe}-\frac{\bm q\cdot\bm p}{\mHe}\right),
  \qquad \int{\rm d}^3p\;n(\bm p)=1 .
  \label{eq:S_IA_general}
\end{equation}
The recoil line $\omega=q^2/2\mHe$ is broadened by small Doppler motions of the atom. For a Gaussian $n(\bm p)$ with one-dimensional width $\sigma_p^2=\tfrac23\mHe\langle K\rangle$, i.e.\ $\sigma_p\simeq1.7~{\rm keV} \simeq0.9~{\rm \AA^{-1}}$,
\begin{equation}
  S_{\rm IA}(q,\omega)=\frac{1}{\sqrt{2\pi}\,\sigma_\omega}
  \exp\!\left[-\frac{(\omega-q^2/2\mHe)^2}{2\sigma_\omega^2}\right],
  \qquad \sigma_\omega=\frac{q\,\sigma_p}{\mHe}~.
  \label{eq:S_IA}
\end{equation}
The relative width $\sigma_\omega/(q^2/2\mHe)=2\sigma_p/q$ decreases with $q$. At large $q$, $S_{\rm IA}$ therefore collapses onto the free-atom line, $S\to\delta(\omega-q^2/2\mHe)$. We neglect the Bose condensate and  final-state interactions, which shift and reshape the
peak at $Q\lesssim10~{\rm \AA^{-1}}$. Neither changes the integrated rates
appreciably.

Equation~\eqref{eq:S_IA} satisfies the two sum rules that any $S(q,\omega)$ must obey at large $q$:
\begin{equation}
  \int{\rm d}\omega\,S_{\rm IA}(q,\omega)=1,\qquad
  \int{\rm d}\omega\,\omega\,S_{\rm IA}(q,\omega)=\frac{q^2}{2\mHe}.
  \label{eq:sumrules}
\end{equation}
The first moment is the $f$-sum rule, which holds for the liquid at every $q$. The measured response and the single-atom response are thus two limits of the same function. In the liquid the energy $q^2/2\mHe$ is carried by quasiparticles at small $q$. At large $q$ it moves onto the recoil line. The
measured grid shows this transition directly.

%%%%%%%%%%%%%%%%%%%%%%%%%%%%%%%%%%%%%%%%%%%%%%%%%%
\subsection{DM-nucleus interaction}
\label{subsec:DM_nucleus}

The response and the kinematics are common to all DM models. 
The remaining ingredient is the DM-helium cross section, which for a heavy mediator sets the overall normalization and, for a light mediator, sets an additional dependence on $q$. For a mediator of mass $m_\phi$ coupling to protons and neutrons with strengths $f_p$ and $f_n$, the DM--nucleus cross section is
\begin{equation}
 \sigma_N(q)= \frac{16\pi\alpha_p\alpha_\chi\,\mu_{\chi{\rm He}}^2\,[f_p Z+f_n(A-Z)]^2/f_p^2} {(q^2+m_\phi^2)^2},
\end{equation}
with $Z=2$, $A=4$ and $\mu_{\chi{\rm He}}$ the DM-helium reduced mass. 
We normalize to the DM-proton cross section $\bar\sigma_p$ and take isospin-conserving couplings, $f_p=f_n$, so that $[f_pZ+f_n(A-Z)]^2/f_p^2=A^2=16$. For a heavy mediator, $m_\phi\gg q$, one has then
\begin{equation}
 \sigma_N= \bar\sigma_p\,A^2\,\frac{\mu_{\chi{\rm He}}^2}{\mu_{\chi p}^2},
 \label{eq:sigmaN_heavy}
\end{equation}
while a light mediator, $m_\phi\ll q$, introduces the momentum dependence
\begin{equation}
 \sigma_N(q)= \bar\sigma_p\,A^2\,\frac{\mu_{\chi{\rm He}}^2}{\mu_{\chi p}^2}
 \left(\frac{q_{\rm ref}}{q}\right)^4,\qquad q_{\rm ref}=v_0\,\mchi ,
 \label{eq:sigmaN_light}
\end{equation}
with $v_0=220~{\rm km\,s^{-1}}$, the reference momentum is chosen to match that of  Ref.~\cite{Schutz:2016tid}.

%%%%%%%%%%%%%%%%%%%%%%%%%%%%%%%%%%%%%%%%%%%%%%%%%%%%%%%%%%
\subsection{Differential scattering rate and spectra}
\label{subsec:rates}

Consider a single DM particle with velocity $\bm v$ moving through superfluid helium of mass density $\rho_0=0.145~{\rm g\,cm^{-3}}$, i.e.\ a number density $\rho_0/\mHe$ of helium atoms. In the Born approximation, Fermi's golden rule gives its scattering rate as
\begin{equation}
 \Gamma(\bm v)=\frac{\rho_0}{\mHe}\int\frac{{\rm d}^3q}{(2\pi)^3}\int{\rm d}\omega \frac{\pi\,\sigma_N(q)}{\mu_{\chi{\rm He}}^2} 2\pi\,S(q,\omega) \delta\Big(\omega-\bm q\cdot\bm v+\frac{q^2}{2\mchi}\Big).
 \label{eq:golden_rule}
\end{equation}
Here $S(q,\omega)$ is the dynamic structure factor per atom, normalized such that $\int{\rm d}\omega\,\omega\,S(q,\omega)=q^2/2\mHe$, and $\sigma_N(q)$ is the DM--$^4$He cross section of Eqs.~\eqref{eq:sigmaN_heavy}--\eqref{eq:sigmaN_light}, which fixes the squared Fourier transform of the interaction, $|\tilde V(q)|^2=\pi\sigma_N/\mu_{\chi{\rm He}}^2$. The $\delta$-function says that the DM loses an energy $\omega$ when it transfers momentum $\bm q$. The scattering medium is assumed to be isotropic and $\sigma_N$ depends only on $q$, so the direction of $\bm q$ appears only in the $\delta$-function. Let $\theta$ be the angle between $\bm q$ and $\bm v$. Energy conservation fixes $\cos\theta_0=v_{\min}/v$, which lies in the integration range only if $v\geq v_{\min}(q,\omega)=\omega/q+ q/(2\mchi)$.
With ${\rm d}^3q=2\pi q^2{\rm d}q\,{\rm d}\cos\theta$, the rate per unit momentum transfer and per unit energy deposit is~\cite{Schutz:2016tid}
\begin{equation}
 \frac{{\rm d}^2\Gamma}{{\rm d}q\,{\rm d}\omega}= \frac{\rho_0}{\mHe}\,\frac{\sigma_N(q)\,q}{2\mu_{\chi{\rm He}}^2\,v}\,S(q,\omega)\,\Theta\big(v-v_{\min}(q,\omega)\big)~.
 \label{eq:SZrate}
\end{equation}
The factor $q/v$ combines the phase space $q^2{\rm d}q$ with the factor $1/(qv)$ coming from $\delta-$function integration. For a free atom, $S=\delta(\omega-q^2/2\mHe)$, Eq.~\eqref{eq:SZrate} integrates to $\Gamma=(\rho_0/\mHe)\,\sigma_N v$, as it should. Eq.~\eqref{eq:SZrate} is Eq.~(9) of Ref.~\cite{Schutz:2016tid} with $p_i=\mchi v$. The only difference is that Ref.~\cite{Schutz:2016tid} normalizes $\sigma_N$ with $\mchi^2$ instead of $\mu_{\chi{\rm He}}^2$. The two conventions agree for $\mchi\ll m_p$, and only the ratio $\sigma_N/\mu_{\chi{\rm He}}^2=A^2\bar\sigma_p/\mu_{\chi p}^2$ enters the rate.

The factor $1/v$ in Eq.~\eqref{eq:SZrate} is its only dependence on the DM velocity. The event rate per unit detector mass from population $i$ follows by multiplying by the DM number density $\rho_i/\mchi$, averaging over the lab-frame distribution $f_i(\bm v)$, normalized as $\int{\rm d}^3v\,f_i=1$, and dividing by $\rho_0$:
\begin{equation}
\begin{split}
 \frac{{\rm d}R_i}{{\rm d}\omega}  &=\frac{\rho_i}{\mchi}\int{\rm d}q\,\frac{\sigma_N(q)\,q}{2\mu_{\chi{\rm He}}^2\,\mHe}\,S(q,\omega)
   \left[\int{\rm d}^3v\,\frac{f_i(\bm v)}{v}\,\Theta\big(v-v_{\min}(q,\omega)\big)\right].
\end{split}
 \label{eq:rate_i}
\end{equation}
The factor $\rho_0$ cancels, and the order of integration can be exchanged because $\sigma_N(q)$ and $S(q,\omega)$ do not depend on $\bm v$. The bracket is the inverse-speed integral of Eq.~\eqref{eq:etadef}, which depends on $(q,\omega)$ only through $v_{\min}$. For $v_{\min}\to0$ it tends to $\langle v^{-1}\rangle_i$, and it vanishes for $v_{\min}>v_{\max,i}$, which enforces the kinematic limit $q\leq2\mu_{\chi{\rm He}}v_{\max,i}$ automatically. Summing over populations, the total differential event rate is
\begin{equation}
 \frac{{\rm d}R}{{\rm d}\omega} = \sum_i\frac{\rho_i}{\mchi}\int {\rm d}q\,
 \frac{\sigma_N(q)\,q}{2\mu_{\chi{\rm He}}^2\,\mHe}\, S(q,\omega)\;\eta_i\big[v_{\min}(q,\omega)\big],
 \label{eq:master}
\end{equation}
where $i\in\{{\rm MW},{\text{tr-MW}},{\rm DD},{\text{tr-DD}}\}$ and $\rho_i=\delta_i\rho_{\rm MW}$, with $\rho_{\rm MW}=0.46~{\rm GeV\,cm^{-3}}$, $\delta_{\text{tr-MW}}=1.9\times10^{-3}$, $\delta_{\rm DD}=f_{\rm DD}$ and $\delta_{\text{tr-DD}}=f_{\rm DD}\,\kappa_{\rm DD}$. For the two benchmarks of Table~\ref{tab:dark_disk_df} these are $\delta_{\rm DD}=1.9$ ($1.1$) and $\delta_{\text{tr-DD}}=1.42$ ($0.47$) for $h_{\rm DD}=50$ ($100$)~pc, with the $N$-body-calibrated $\kappa_{\rm DD}$ of Table~\ref{tab:dark_disk}.

Equation~\eqref{eq:master} is the central expression of this work. The response $S(q,\omega)$ and the cross section $\sigma_N(q)$ are the same for all populations, and each population enters only through its density $\rho_i$ and its inverse-speed integral $\eta_i$.

%%%%%%%%%%%%%%%%%%%%%%%

We integrate over all energy deposits $\omega\geq0.62~{\rm meV}$, up to the kinematic endpoint, Eq.~\eqref{eq:wmax}. The measured $S(q,\omega)$ is used for $0.405\leq Q\leq3~{\rm \AA^{-1}}$ and $\omega\leq4.01~{\rm meV}$, and the single-atom response, Eq.~\eqref{eq:S_IA}, everywhere else. The lower edge lies just below the roton gap $\Delta\simeq0.74~{\rm meV}$, so the roton peak is retained. It excludes the quasi-elastic region near $\omega=0$, which contains the elastic line and thermally populated (energy-gain) features of the $1.83~{\rm K}$ data. Below $Q=0.4~{\rm \AA^{-1}}$ single phonons have $\omega=c_sq<0.63~{\rm meV}$ and lie below threshold.\\

\begin{figure*}
    \centering
    \includegraphics[width=0.46\linewidth]{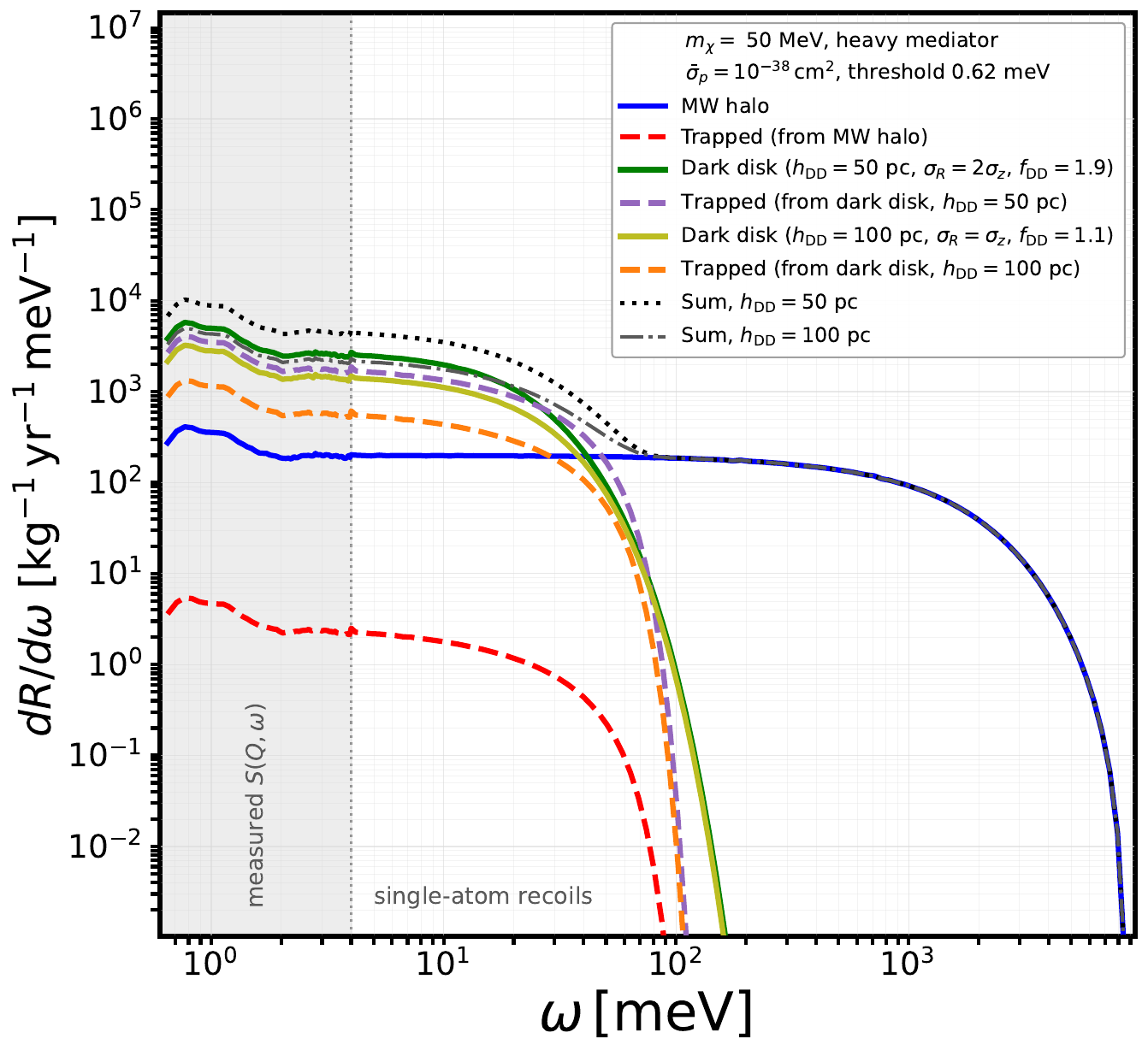}
    \includegraphics[width=0.46\linewidth]{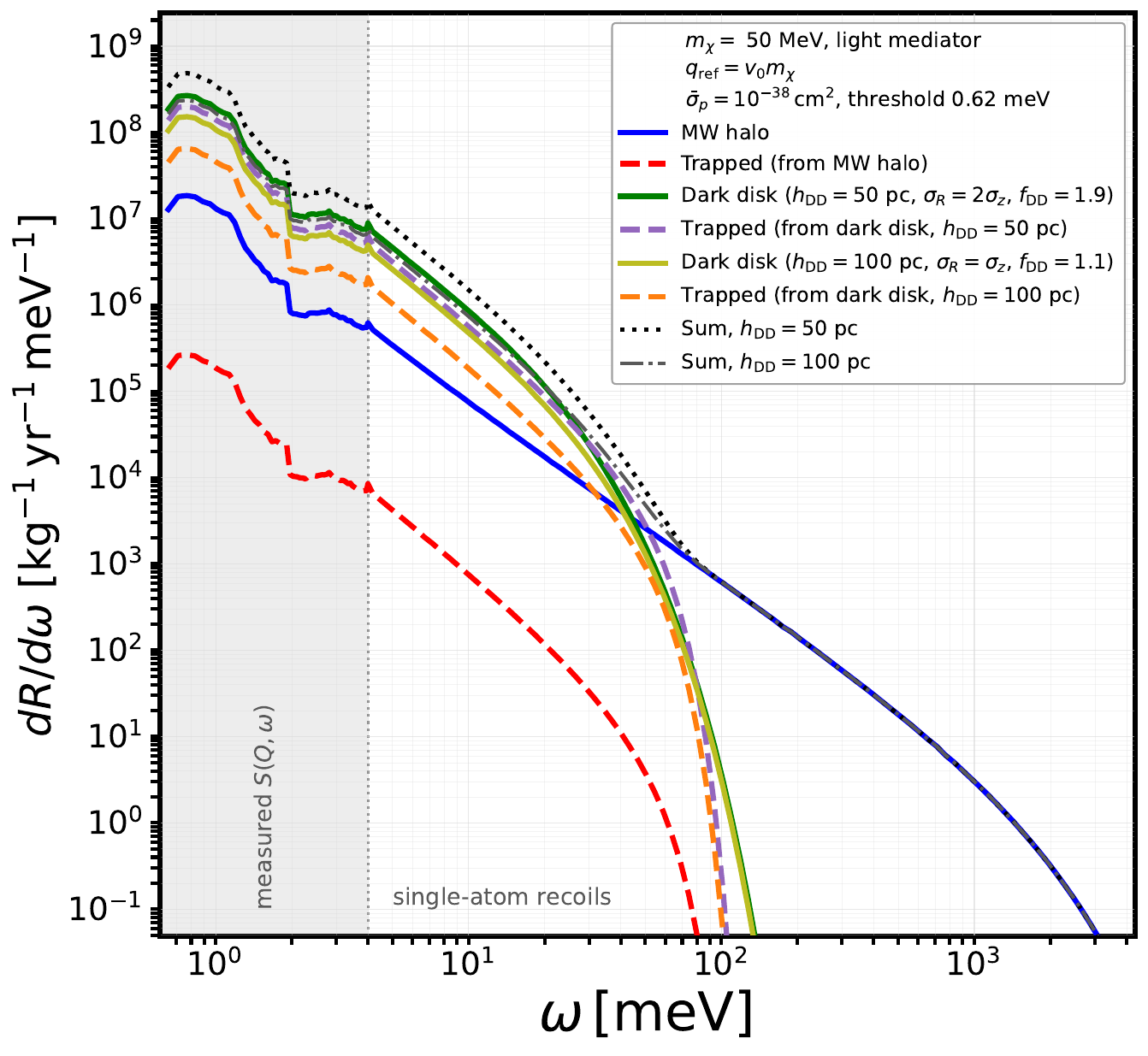}\\
    \includegraphics[width=0.46\linewidth]{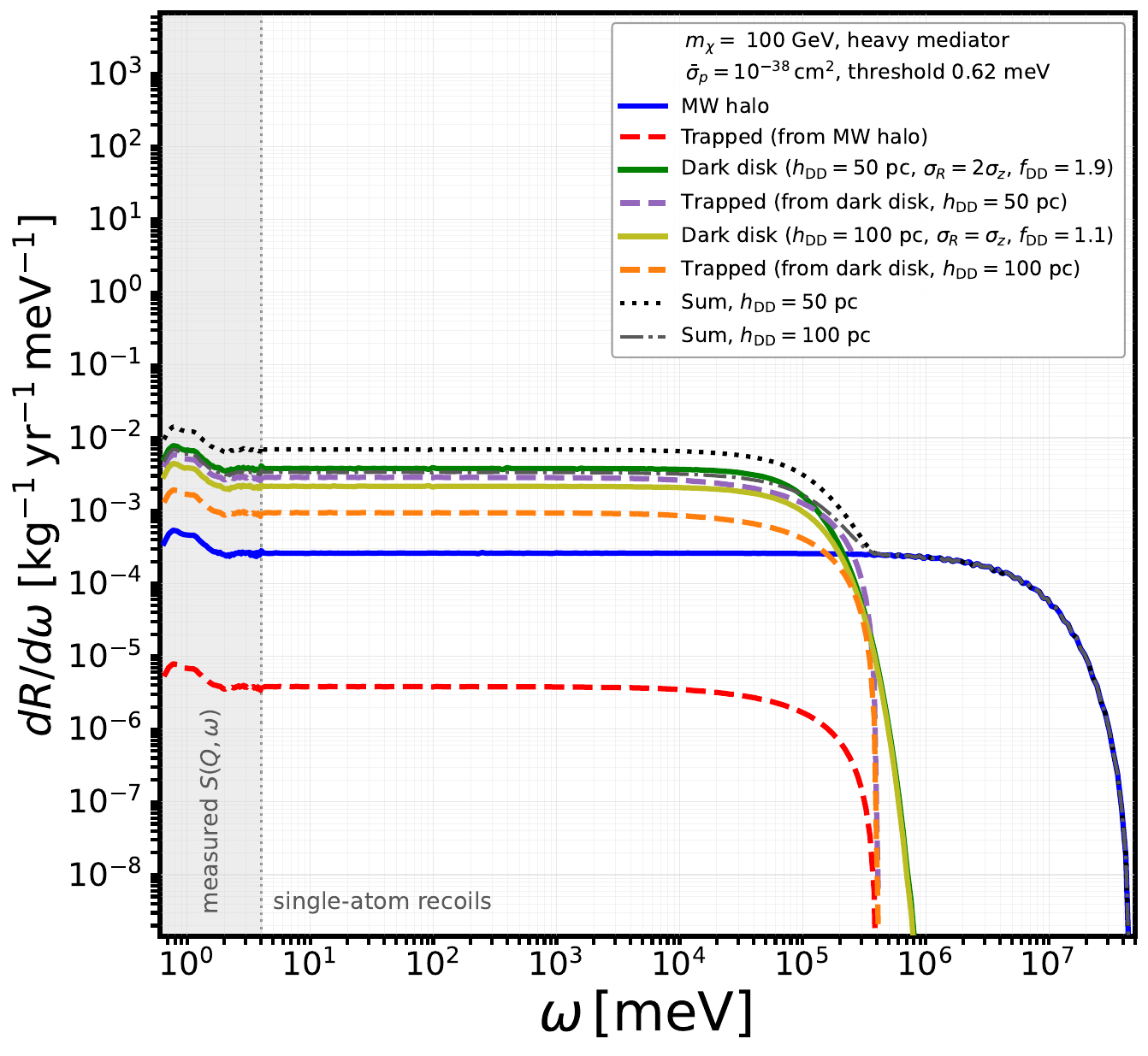}
    \includegraphics[width=0.46\linewidth]{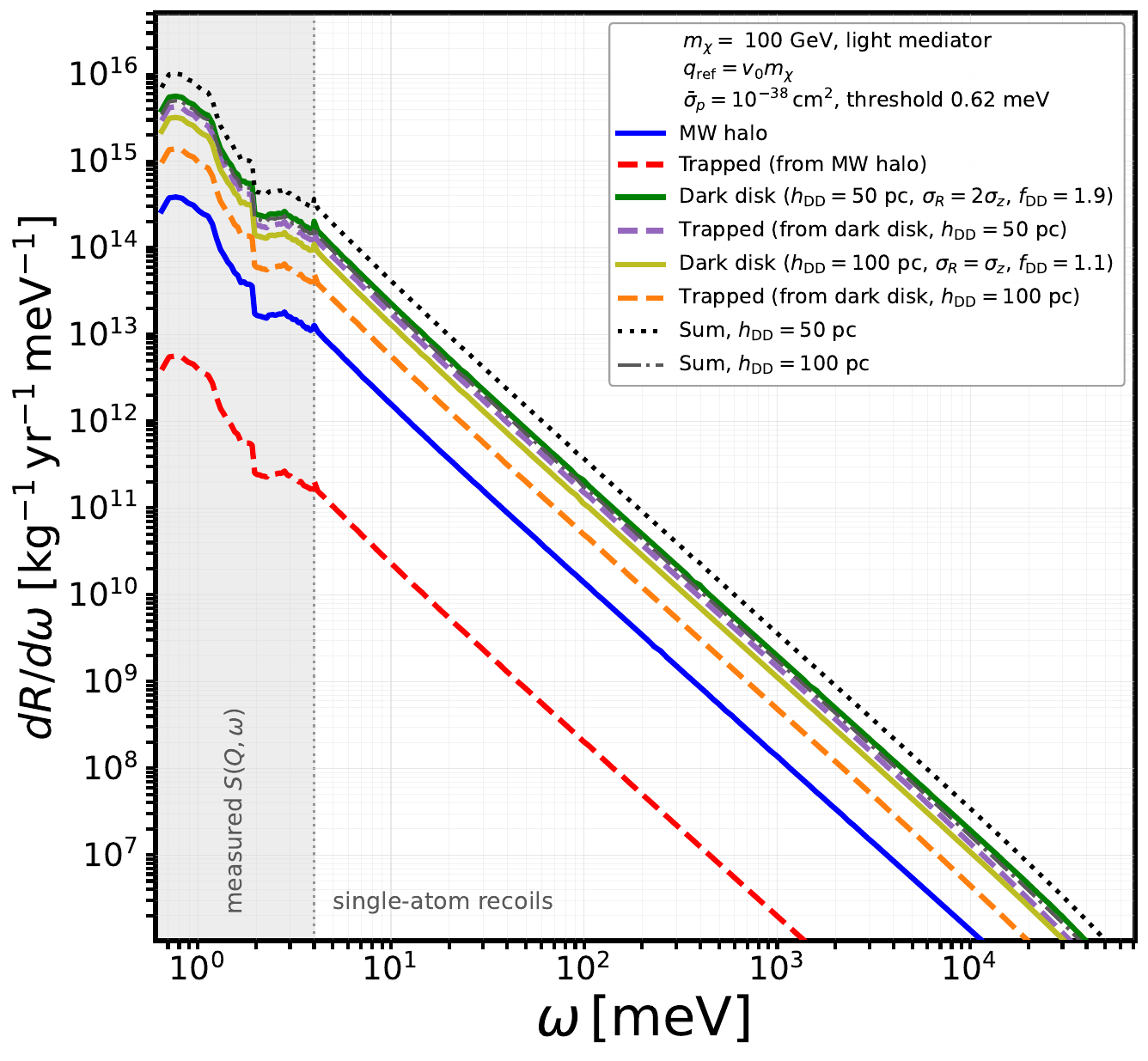}

    \caption{\justifying
    Differential scattering rate in superfluid $^4$He, Eq.~\eqref{eq:master}, for $\mchi=50~{\rm MeV}$ (top) and $100~{\rm GeV}$ (bottom), for a heavy (left) and a light (right, $q_{\rm ref}=v_0\mchi$) mediator. In the shaded band, $0.62\leq\omega\leq4.01~{\rm meV}$, the rate folds the dynamic structure factor of Dmowski et al.~\cite{Dmowski2017} measured at $1.83~{\rm K}$; above it, it uses single-atom scattering in the impulse approximation, Eq.~\eqref{eq:S_IA}. The various curves show the results for the following populations. MW halo (blue). Trapped from the halo with $\delta_{\text{tr-MW}}=1.9\times10^{-3}$ (red dashed). Dark disk for $h_{\rm DD}=50$~pc, $\sigma_R=2\sigma_z$: ambient dark disk with $f_{\rm DD}=1.9$ (green) and trapped from it with $\delta_{\text{tr-DD}}=1.42$ (purple dashed); for $h_{\rm DD}=100$~pc, $\sigma_R=\sigma_z$: ambient dark disk with $f_{\rm DD}=1.1$ (olive) and trapped from it with $\delta_{\text{tr-DD}}=0.47$ (orange dashed); and the sums for the two benchmarks (black dotted and grey dash-dotted). All curves use $\bar\sigma_p=10^{-38}~{\rm cm^2}$ and $\rho_{\rm MW}=0.46~{\rm GeV\,cm^{-3}}$.}
    \label{fig:He_rates}
\end{figure*}
%%%%%%%%%%%%%
Fig.~\ref{fig:He_rates} shows the resulting spectra for a reference cross section $\bar\sigma_p=10^{-38}~{\rm cm^2}$. For a heavy mediator the measured window follows the response of the He target, i.e. the spectra peak at the roton gap, $\omega\simeq0.75~{\rm meV}$, show the maxon shoulder near $1.2~{\rm meV}$, and fall slowly through the continuum. Above $4~{\rm meV}$ the single-atom recoils produce a flat spectrum that ends at the kinematic endpoint of each population, Eq.~\eqref{eq:wmax}. This endpoint separates the populations. At $50~{\rm MeV}$ the halo extends to $8.5~{\rm eV}$, the trapped populations ($v\leq72~{\rm km\,s^{-1}}$) end at $\simeq75~{\rm meV}$ and the dark disk at $\simeq0.1$--$0.15~{\rm eV}$. At $100~{\rm GeV}$ the corresponding values are $45~{\rm keV}$, $0.4~{\rm keV}$ and $0.6$--$0.8~{\rm keV}$. Within the shaded window, instead, all populations have nearly the same spectral shape, because $v_{\min}\ll v$ and every $\eta_i$ reduces to $\langle v^{-1}\rangle_i$.

To present the results we will distinguish 2 deposit energy ranges, the ``measured" energy window $0.62$--$4.01~{\rm meV}$, and the "full" energy window above $0.62$~meV without upper energy cutoff other than the kinematical end point.
For a heavy mediator and $\mchi=50~{\rm MeV}$, the rates integrated over the measured window, are
\begin{equation}
  \begin{aligned}
    R_{\rm MW}&=5.8\times10^{2}, & R_{\text{tr-MW}}&=7.6,\\
    R_{\rm DD}&=8.2\times10^{3}\ (4.6\times10^{3}), & R_{\text{tr-DD}}&=5.7\times10^{3}\ (1.9\times10^{3}),
  \end{aligned}
  \label{eq:totalrates}
\end{equation}
in units of ${\rm kg^{-1}\,yr^{-1}}$, where the values without (with) parentheses are for $h_{\rm DD}=50$ ($100$)~pc. In this window the total rate is $24.7$ ($12.0$) times the halo-only rate. The dark disk and its trapped component provide $96\%$ ($92\%$) of the events, while the population trapped from the halo provides only $0.05\%$ ($0.1\%$). 
At $100~{\rm GeV}$ the ratio in the measured window reaches its asymptotic value $\sum_i\delta_i\langle v^{-1}\rangle_i/\langle v^{-1}\rangle_{\rm MW}=26.5$ ($12.9$), with the composition MW : tr-MW : DD : tr-DD $=3.8:0.06:54.8:41.4\%$ ($7.8:0.1:64.3:27.9\%$).
Over the full energy range the rates obtained are
\begin{equation}
  \begin{aligned}
    R_{\rm MW}&=2.4\times10^{5}, & R_{\text{tr-MW}}&=57,\\
    R_{\rm DD}&=5.3\times10^{4}\ (3.2\times10^{4}), & R_{\text{tr-DD}}&=4.3\times10^{4}\ (1.4\times10^{4}),
  \end{aligned}
  \label{eq:totalrates_fullrange}
\end{equation}
and the total is only $1.39$ ($1.19$) times the halo rate.   Over this full range the asymptotic values reached are $\sum_i\delta_i\langle v\rangle_i/\langle v\rangle_{\rm MW}=1.41$ ($1.20$), with the composition $70.9:0.02:16.0:13.0\%$ ($83.6:0.02:11.4:5.0\%$). This means that for a heavy mediator it is to be expected that a DM discovery from direct detection experiment would come anyway first from the observation of the standard MW halo flux, whose larger velocity part will dominate. But still, for low energy recoil the dark disk and associated trapped populations would dominate the signal, directly allowing to probe the existence and properties of a DD and of the associated trapped population.

The case of a light mediator is even more interesting. In this case the $q^{-4}$ scaling concentrates the signal at small momentum transfer, near the lower edge of the measured grid and close to threshold. Free recoils add only $\simeq17\%$ to the halo rate, and the slow populations keep their full $\langle v^{-1}\rangle$ advantage. The total rate is $25.0$ ($12.1$) times the halo-only rate at $50~{\rm MeV}$ and $26.5$ ($12.9$) times at $100~{\rm GeV}$. This overall dominance of the signal by the dark disk and associated trapped populations means that these populations boost the overall sensitivity for discovering DM in the first place by about these factors. In the next section we determine these sensitivities and the range of DM masses where this conclusion applies.

%%%%%%%%%%%%%%%%%%%%%%%%%%%%%%%%%%%%%%%%%%%%%%%%
\section{Projected direct detection cross-section sensitivities}\label{sec:results}

For an ideal exposure $\mathcal{E}$, the number of signal events expected from population $i$ is
\begin{equation}
    N_i(\bar\sigma_p) = \mathcal{E} \int_{\omega_{\min}}^{\omega_{\max}} {\rm d}\omega\, \frac{{\rm d}R_i}{{\rm d}\omega},
    \qquad i \in \{{\rm MW},\,{\text{tr-MW}},\,{\text{DD}},\,{\text{tr-DD}}\},
    \label{eq:Nevents}
\end{equation}
with ${\rm d}R_i/{\rm d}\omega$ given by Eq.~\eqref{eq:master} evaluated with $\rho_i=\delta_i\,\rho_{\rm MW}$ and the corresponding inverse-speed integral $\eta_i$.
%%%%%%%%%%%%%%%%%%%%%
As for eq.~(\ref{eq:totalrates_fullrange}) we will first integrate over all energy deposits above $\omega_{\min}=0.62~{\rm meV}$, up to the kinematic endpoint, combining the measured $S(q,\omega)$ at $T=1.83~{\rm K}$~\cite{Dmowski2017} with single-atom scattering outside the measured grid (Sec.~\ref{subsec:single_atom}), and assume
\begin{equation}
    \mathcal{E}=1~{\rm kg\,yr}~,
\end{equation}
with unit detection efficiency and zero background. For zero observed events the one-sided $90\%$ C.L.\ Poisson upper limit is
\begin{equation}
    N_{90}=2.303 .
\end{equation}
Since every rate is linear in $\bar\sigma_p$, a single reference calculation fixes the limit,
\begin{equation}
    \bar\sigma_p^{90} = \bar\sigma_p^{\rm ref}\, \frac{N_{90}}{N(\bar\sigma_p^{\rm ref})} .
    \label{eq:sigma_limit}
\end{equation}
The populations add incoherently, 
\begin{equation}
    N_{\rm tot}= N_{\rm MW}+N_{\rm tr}+N_{\rm DD}+N_{\rm tr,DD}~.
    \label{eq:Ntot}
\end{equation}
%%%%%%%%
Here too we consider the two dark-disk benchmarks of Table~\ref{tab:dark_disk_df}, both at the \textit{Gaia} EDR3 limit: $h_{\rm DD}=50$~pc with $\sigma_R=2\sigma_z$ and $f_{\rm DD}=1.9$, and $h_{\rm DD}=100$~pc with $\sigma_R=\sigma_z$ and $f_{\rm DD}=1.1$. The density weights are $\delta_{\text{tr-MW}}=\delta_\chi(1~{\rm AU})=1.9\times10^{-3}$, see Eq.~\eqref{eq:density_spike}, $\delta_{\rm DD}=f_{\rm DD}$, and $\delta_{\text{tr-DD}}=f_{\rm DD}\,\kappa_{\rm DD}=1.42$ and $0.47$, with the simulation-calibrated $\kappa_{\rm DD}$ of Eq.~\eqref{eq:delta_DD_final} and Table~\ref{tab:dark_disk}, and $\rho_{\rm MW}=0.46~{\rm GeV\,cm^{-3}}$.  For the light mediator the reference momentum is $q_{\rm ref}=v_0\mchi$ with $v_0=220~{\rm km\,s^{-1}}$. A convenient measure of the gain from the slow populations with respect to the standard MW halo case is the ratio
\begin{equation}
    F \equiv \frac{\bar\sigma_p^{90}({\rm MW})}{\bar\sigma_p^{90}({\rm tot})} = \frac{N_{\rm tot}}{N_{\rm MW}},
    \label{eq:Fgain}
\end{equation}
and the share of the signal carried by population $i$ is $N_i/N_{\rm tot}=\bar\sigma_p^{90}({\rm tot})/\bar\sigma_p^{90}(i)$.

\begin{figure}
    \centering
    \includegraphics[width=0.46\linewidth]{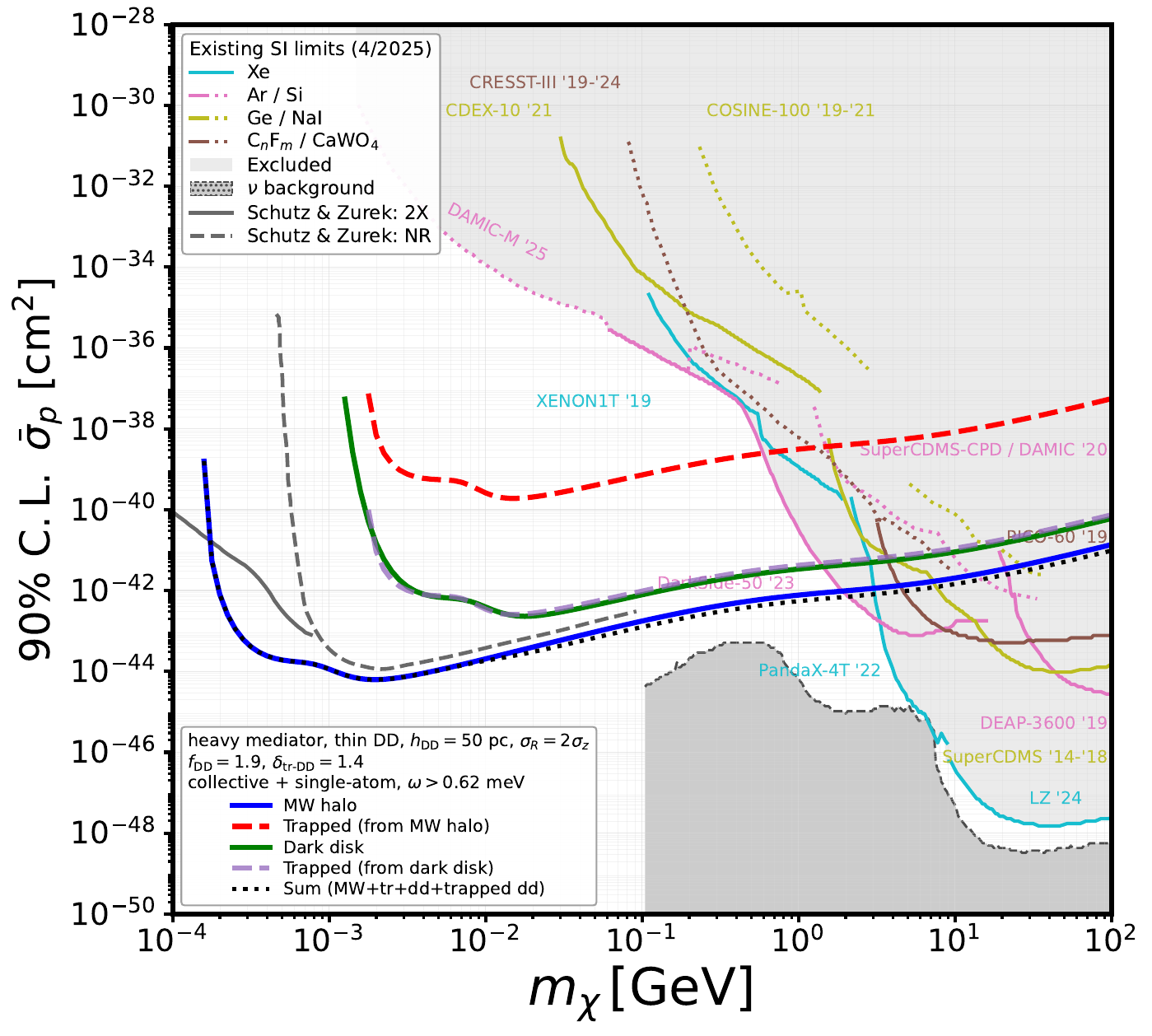}
    \includegraphics[width=0.46\linewidth]{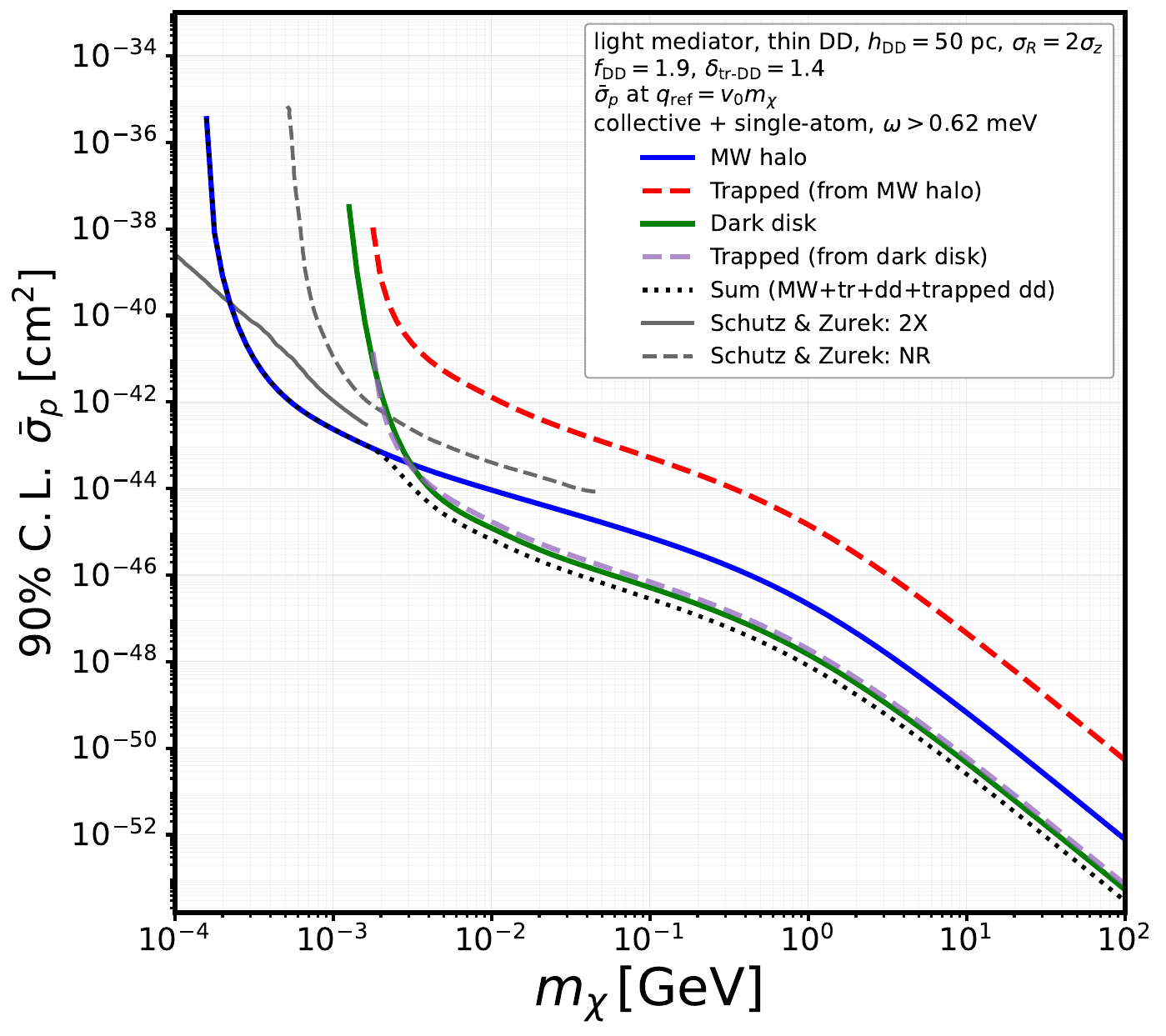} \\
    \includegraphics[width=0.46\linewidth]{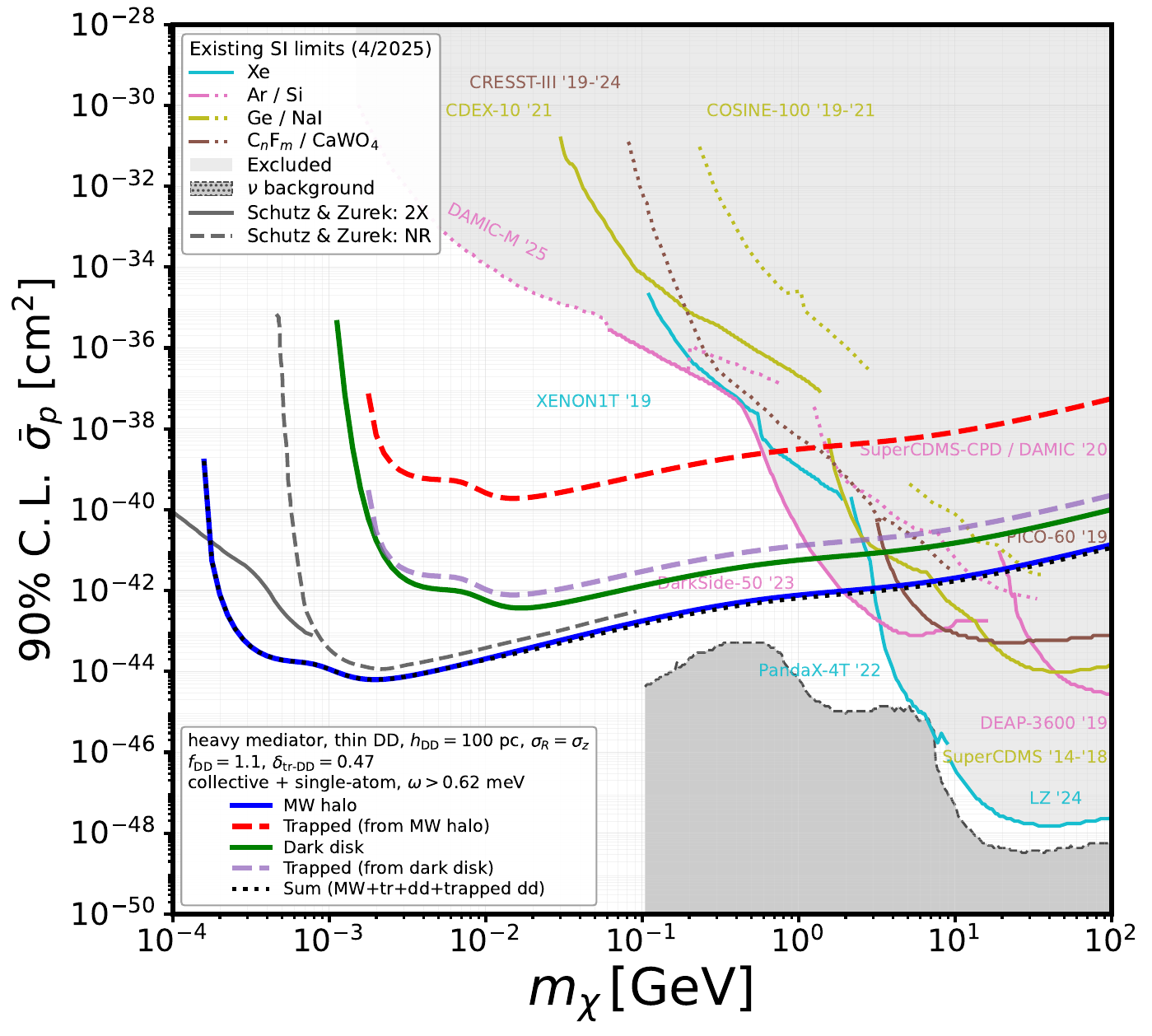}
    \includegraphics[width=0.46\linewidth]{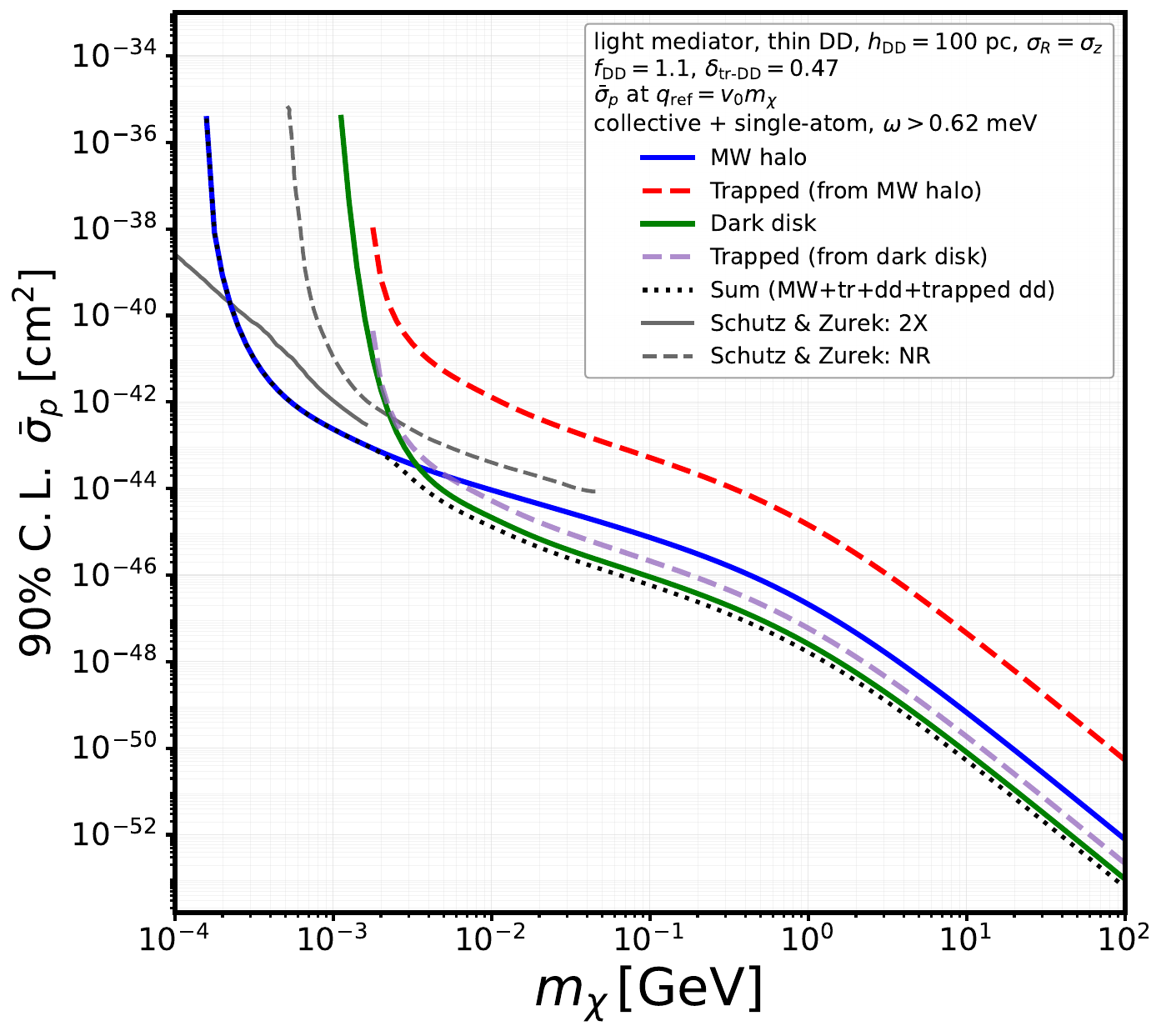}
        \caption{\justifying
    Background-free $90\%$ C.L.\ projected sensitivity to the spin-independent DM--proton cross section for an idealized $1~{\rm kg\,yr}$ superfluid-$^4$He exposure, for a heavy (left) and a light (right) mediator. The top row uses the dark-disk benchmark $h_{\rm DD}=50$~pc, $\sigma_R=2\sigma_z$, $f_{\rm DD}=1.9$, and the bottom row $h_{\rm DD}=100$~pc, $\sigma_R=\sigma_z$, $f_{\rm DD}=1.1$.  The curves show the MW halo (blue), the Solar-System-trapped population sourced by the halo with $\delta_{\text{tr-MW}}=1.9\times10^{-3}$ (red dashed), the ambient dark disk (green), the trapped population sourced by the dark disk with $\delta_{\text{tr-DD}}=1.42$ (top) and $0.47$ (bottom) (purple dashed), and their sum, Eq.~\eqref{eq:Ntot} (black dotted). In the heavy-mediator panels the thin coloured lines are current spin-independent limits~\cite{Cirelli:2024ssz} (Xe: cyan. Ar and Si: pink, solid and dotted. Ge and NaI: olive, solid and dotted. C$_n$F$_m$ and CaWO$_4$: brown, solid and dotted); the light-grey region is excluded and the dark-grey region is the neutrino background. The dark-grey curves are the superfluid-He projections of Ref.~\cite{Schutz:2016tid} for two-excitation (2X, solid) and nuclear-recoil (NR, dashed) signals, rescaled from $95\%$ to $90\%$ C.L. Light-mediator cross sections are quoted for $q_{\rm ref}=v_0\mchi$.}
    \label{fig:He_limits}
\end{figure}

\begin{table*}
\centering
\setlength{\tabcolsep}{6pt}
\begin{tabular}{c|cc|cc|cc}
\hline\hline
 & \multicolumn{2}{c|}{$F$, heavy, all $\omega$} & \multicolumn{2}{c|}{$F$, heavy, $0.62$--$4$~meV} & \multicolumn{2}{c}{$F$, light} \\
$\mchi$ & $h_{\rm DD}=50$~pc & $100$~pc & $50$~pc & $100$~pc & $50$~pc & $100$~pc \\
\hline
$5~{\rm MeV}$   & 1.03 & 1.01 & 1.14 & 1.07 & 7.8  & 4.3  \\
$10~{\rm MeV}$  & 1.11 & 1.06 & 2.85 & 1.91 & 14.0 & 7.1  \\
$20~{\rm MeV}$  & 1.32 & 1.15 & 14.9 & 7.6  & 20.4 & 10.1 \\
$30~{\rm MeV}$  & 1.37 & 1.18 & 21.3 & 10.4 & 23.1 & 11.3 \\
$50~{\rm MeV}$  & 1.39 & 1.19 & 24.7 & 12.0 & 25.0 & 12.1 \\
$100~{\rm MeV}$ & 1.41 & 1.19 & 26.1 & 12.7 & 26.0 & 12.6 \\
$\gtrsim0.3~{\rm GeV}$ & 1.41 & 1.20 & 26.5 & 12.9 & 26.5 & 12.9 \\
\hline\hline
\end{tabular}
\caption{\justifying Gain $F=N_{\rm tot}/N_{\rm MW}$, Eq.~\eqref{eq:Fgain}, for the two dark-disk benchmarks: heavy mediator integrated over all energy deposits, heavy mediator restricted to the measured window $0.62$--$4~{\rm meV}$, and light mediator.}
\label{tab:gain}
\end{table*}

Integrating over the full energy deposit range, Fig.~\ref{fig:He_limits} shows the projected sensitivity for the two dark-disk benchmarks for heavy and light mediators. 

%%%%%%%%%%%%%%%%%%%%%
\subsection{Heavy mediator direct detection sensitivities}

Fig.~\ref{fig:He_limits} (left) shows the projected sensitivity for a heavy mediator. The halo-only curve reaches $\bar\sigma_p^{90}\simeq6\times10^{-45}~{\rm cm^2}$ near $\mchi\simeq2~{\rm MeV}$ and weakens slowly at larger masses, where the rate is dominated by single-atom recoils. The slow populations leave the sensitivity unchanged below $\mchi\simeq5~{\rm MeV}$. Above $\mchi\simeq10~{\rm MeV}$ ($14~{\rm MeV}$ for $h_{\rm DD}=100$~pc) the gain $F=N_{\rm tot}/N_{\rm MW}$, Eq.~\eqref{eq:Fgain}, exceeds $1.1$, and above $\sim0.1~{\rm GeV}$ it saturates at
\begin{equation}
    F \to 1.41 \quad (h_{\rm DD}=50~{\rm pc}), \qquad F\to 1.20 \quad (h_{\rm DD}=100~{\rm pc}).
\end{equation}
Intermediate values are listed in Table~\ref{tab:gain}. For the total heavy-mediator rate the gain is therefore modest.

The size of the gain, however, depends on which energy deposits are counted. We distinguish the ``measured window'', $0.62\leq\omega\leq4.01~{\rm meV}$, where $S(q,\omega)$ is measured, and the ``full range'', $\omega\geq0.62~{\rm meV}$ without upper cut. In the measured window about $90\%$ of the heavy-mediator signal comes from the single-quasiparticle response at $Q\gtrsim1.5~{\rm \AA^{-1}}$, i.e.\ $q\gtrsim3~{\rm keV}$. For $\mchi\gtrsim0.1~{\rm GeV}$ the minimum speed $\vmin=\omega/q+q/(2\mchi)$ needed to deposit $\omega\sim{\rm meV}$ at such $q$ is $\lesssim5~{\rm km\,s^{-1}}$, far below the speeds of all populations. Every particle can then scatter, and the rate is proportional to $\delta_i\,\eta_i(0)=\delta_i\langle v^{-1}\rangle_i$, with
\begin{equation}
    \langle v^{-1}\rangle^{-1}_{\rm MW}=260~{\rm km\,s^{-1}},\qquad
    \langle v^{-1}\rangle^{-1}_{\rm tr}=33.7~{\rm km\,s^{-1}},\qquad
    \langle v^{-1}\rangle^{-1}_{\rm DD}=34.0\ (34.6)~{\rm km\,s^{-1}},
\end{equation}
so that per unit density a trapped particle is $7.7$ times, and a dark-disk particle $7.7$ ($7.5$) times, more effective than a halo particle. Above $4~{\rm meV}$, however, the struck atom recoils freely. The spectrum of population $i$ is then proportional to $\eta_i(\vmin)$ with $\vmin=(\mHe\,\omega/2\mu_{\chi{\rm He}}^2)^{1/2}$ and ends at $\omega_{\max,i}=2\mu_{\chi{\rm He}}^2v_{\max,i}^2/\mHe$, so that its integral over $\omega$ gives the rate $n_i\sigma_N\langle v\rangle_i/\mHe$, with $n_i=\rho_i/\mchi$. As anticipated in Sec.~\ref{subsec:rates}, this favours the fast halo particles, $\langle v\rangle_{\rm MW}=322~{\rm km\,s^{-1}}$, over the slow populations, $\langle v\rangle\simeq40~{\rm km\,s^{-1}}$ (Table~\ref{tab:fluxes}). 

For $h_{\rm DD}=50$ ($100$)~pc this gives $F_{\rm window}=1+0.015+14.5\ (8.3)+11.0\ (3.6)=26.5\ (12.9)$ and $F_{\rm full}=1+0.0002+0.23\ (0.14)+0.18\ (0.06)=1.41\ (1.20)$, where the terms are, in order, the MW halo, the population trapped from the halo, the ambient dark disk and the trapped dark disk. The slow populations therefore dominate the signal of a detector that measures, or selects, energy deposits below their kinematic endpoint, $\simeq0.1~{\rm eV}$ at $\mchi=50~{\rm MeV}$ and $\simeq0.5~{\rm keV}$ at $100~{\rm GeV}$. In the full heavy-mediator rate they are subdominant: the trapped dark disk carries $13\%$ ($5\%$) and the ambient dark disk $16\%$ ($11\%$) of the events, against $71\%$ ($84\%$) for the halo.

The trapped population sourced by the MW halo carries at most $0.1\%$ of the signal in the measured window and $0.02\%$ over the full range. Its enhanced $\langle v^{-1}\rangle$ cannot compensate for its small density, $\delta_{\text{tr-MW}}=1.9\times10^{-3}$, which follows from the phase-space argument of Sec.~\ref{sec:solar_system_trapped_dm}. The trapped signal is therefore entirely a dark-disk effect.

For the halo alone and over the full range, our sensitivity agrees within $\simeq20\%$ with the nuclear-recoil projection of Ref.~\cite{Schutz:2016tid} for $\mchi\gtrsim2~{\rm MeV}$. At lower masses it is stronger: by a factor $\simeq2$ at $1~{\rm MeV}$, and by a factor $10$--$50$ relative to their two-excitation projection at $0.3$--$0.5~{\rm MeV}$. The difference arises because, for $\mchi\lesssim2~{\rm MeV}$, the accessible momentum transfers, $q\lesssim2\mchi v\simeq4~{\rm keV}$, fall where the measured $S(q,\omega)$ is dominated by the single-quasiparticle branch. On its phonon and maxon part, $Q\lesssim1.4~{\rm \AA^{-1}}$, the quasiparticle energy exceeds the free-recoil energy $q^2/2\mHe$, so deposits that would fall below threshold for a free atom are lifted above it. Ref.~\cite{Schutz:2016tid} instead describes this regime by free nuclear recoils and by an analytic multiphonon response, which is suppressed at small $q$.

These $^4$He sensitivities lie far below the existing limits shown in Fig.~\ref{fig:He_limits}, for example from DAMIC-M and DarkSide-50. For a heavy mediator the projected sensitivity is below the envelope of current limits up to $\mchi\simeq2.1~{\rm GeV}$ ($2.0~{\rm GeV}$ for $h_{\rm DD}=100$~pc). At $30~{\rm MeV}$ it is about eight orders of magnitude below the Si (DAMIC-M) bound, at $0.3~{\rm GeV}$ about five and a half orders of magnitude below the Ar (DarkSide-50) bound, and at $1~{\rm GeV}$ still a factor $60$ ($50$) below it. These experiments require the DM kinetic energy $\tfrac12\mchi v^2$ to exceed an eV-to-keV ionization or recoil threshold and are therefore essentially blind to the slow populations: a trapped particle ($v\leq72~{\rm km\,s^{-1}}$) carries at most $0.9~{\rm eV}$ for $\mchi=30~{\rm MeV}$ and $9~{\rm eV}$ for $\mchi=0.3~{\rm GeV}$, and a typical dark-disk particle carries less.\\

\subsection{Light mediator direct detection sensitivities}
For a light mediator, $\sigma_N\propto q^{-4}$, the signal is concentrated at small momentum transfer close to threshold, where the slow populations keep their $\langle v^{-1}\rangle$ advantage. The ambient dark disk overtakes the halo already for $\mchi\simeq3~{\rm MeV}$, and the gain rises from $F=14$ ($7.1$) at $10~{\rm MeV}$ to $26.5$ ($12.9$) above $\sim0.1~{\rm GeV}$. The signal comes from the measured response at $Q\gtrsim0.4~{\rm \AA^{-1}}$ near threshold, while free recoils add only $\simeq17\%$. Two-excitation emission at $Q<0.4~{\rm \AA^{-1}}$, which could extend the low-mass reach, is not included.
Thus, as anticipated at the end of Section~\ref{subsec:rates}, for a light mediator the low velocity DD and associated trapped population increase the overall sensitivities, that is to say the direct detection DM discovery potential by more than one order of magnitude with respect to the case where there would be only the standard MW halo population.

At large masses the sensitivity scales as $\bar\sigma_p^{90}\propto\mchi^{-3}$. This reflects the choice $q_{\rm ref}=v_0\mchi$. Scattering occurs at fixed $q\simeq q_{\min}$, so the cross section is enhanced relative to its value at the reference momentum by $(q_{\rm ref}/q_{\min})^4\propto\mchi^4$, partly compensated by the $1/\mchi$ of the number density. Existing nuclear-recoil experiments probe momentum transfers above their recoil thresholds, $q_{\rm th}=(2m_NE_{\rm th})^{1/2}\sim1$--$30~{\rm MeV}$, and are therefore blind to the slow populations, even more so than for a heavy mediator, since the $q^{-4}$ weighting favours the smallest accessible $q$. A quantitative comparison with their limits would require recasting each experiment to the light-mediator convention used here, which we leave for future work.\\
%%%%%%%%%%%%%%%%%%%%%%%%%%%%%%%%%%%%%%%%%%%%%%
\section{Conclusions}\label{sec:conclusions}

The standard MW halo DM particles do not constitute  the only DM component crossing the Earth. In this work we have focused on two additional potential low velocity populations: DM particles forming a dark disk and DM particles that the Solar System has temporarily
captured into quasi-stationary eccentric orbits. The physics of the latter population can be understood in the following way:  collisionless particles cannot be created in phase space, only rearranged, so Galactic tides can push a fraction of the halo onto bound heliocentric orbits but cannot make that bound population denser, in phase space, than the reservoir it came from. Yet it has real consequences for low-threshold DM direct detection experiments.

The population of halo Milky-Way DM particles that have been trapped by the Solar System is small, a factor $1.9\times 10^{-3}$ smaller in energy density than the Halo population at Earth. This makes it irrelevant. However, if a sub-dominant dark-disk component exists, its much lower velocity dispersion makes the same capture mechanism far more efficiently than for the `hot' halo. 
For disk-to-halo density fractions in the range still permitted by Gaia EDR3 astrometry, we found the resulting trapped density at Earth can exceed the halo's trapped contribution by two to three orders of magnitude, a factor $250$--$750$ for our benchmarks dark disks (Table~\ref{tab:dark_disk}).

What makes both the dark disk and trapped population worth taking seriously experimentally is that the event rate scales with the inverse of the incoming speed, i.e.~the low velocity population signals are boosted with respect to the standard halo "hot" population.
Thus to detect the trapped population we need a very low threshold experimental setup, such as the ones which plan to consider a superfluid $^4$He target.
In the above, we determined, as far as we are aware for the first time, the projected
sensitivity for a superfluid-helium target built from a measured  response function (of Dmowski et al.~\cite{Dmowski2017}) not only for the trapped population but also for the standard DM halo and dark disk populations.
Convoluting these detector response with the DM densities and velocity distributions of each population, and with a cross section mediated by a heavy or a light mediator, the rates and sensitivities one can expect for these $^4$He experiments are given in Figs.~~\ref{fig:He_rates} and \ref{fig:He_limits}. These figures have considered a dark disk at the \textit{Gaia} EDR3 limit, with $f_{\rm DD}\equiv\rho_{\rm DD}/\rho_{\rm MW}=1.9$ ($h_{\rm DD}=50$~pc) or $1.1$ ($h_{\rm DD}=100$~pc) with a background-free $1~{\rm kg\,yr}$ superfluid-$^4$He exposure. These figures show the following:
\begin{itemize}
  \item[1.] For a heavy mediator, the event rate 
for energy deposit above 0.62~meV hardly increases when one adds the contribution from the dark disk and associated trapped population: the enhancement factor is $F=1.41$ ($1.20$). This stems from the fact in this case the event rate is dominated by the "high" velocity particles from the halo, associated to  the single-atom recoil process whose rate is proportional to the velocity, giving $F\simeq \sum_i\rho_i\langle v\rangle_i/\rho_{\rm MW}\langle v\rangle_{\rm MW}$. A DM discovery is therefore to be expected in this case from the contribution of the standard halo population.

\item[2.] However, still for the heavy mediator case, the low energy deposit region is largely dominated by the dark disk and associated trapped contributions. Considering only the $[0.62-4]$~meV range, the enhancement factor is $F=26.5$ ($12.9$). This large factor arises from the fact that the rate in this case scales as $\sum_i\rho_i\langle v^{-1}\rangle_i$, essentially associated to the roton processes. 
Considering low energy deposit values, one could therefore have a direct detection evidence for these 2 populations, and test their properties.
Where this $\langle v^{-1}\rangle$ scaling sets the rate, the ambient dark disk supplies $55\%$ ($64\%$) and the trapped dark disk $41\%$ ($28\%$) of the events, against $3.8\%$ ($7.8\%$) from the halo and $0.06\%$ ($0.1\%$) from DM trapped from the halo, whose density is too small for its $\langle v^{-1}\rangle$ advantage to matter.
The slow populations also end at much lower energy deposits than the halo, $\lesssim0.1~{\rm eV}$ against $8.5~{\rm eV}$ at $\mchi=50~{\rm MeV}$, which gives them a distinct spectral signature.

\item[3.] For the light mediator case the $q^{-4}$ scaling of the cross section largely boosts the low velocity contributions and  qualitatively change the picture. In other words, the low velocity populations boost the total event rate, and thus the overall direct detection DM discovery sensitivities by these factors. The enhancement factor, $F$, rises from $14$ ($7.1$) at $\mchi=10~{\rm MeV}$ to $26.5$ ($12.9$) for $\mchi\gtrsim0.3~{\rm GeV}$ (Table~\ref{tab:gain}). The dark disk and its trapped component therefore increase the discovery potential of a superfluid-$^4$He experiment by more than an order of magnitude for $\mchi\gtrsim10$ ($20$)~MeV.

\item[4.] For a heavy mediator the projected $^4$He sensitivity lies below the envelope of current spin-independent limits up to $\mchi\simeq2$~GeV, by about eight orders of magnitude at $30~{\rm MeV}$ and still by a factor $50$--$60$ at $1~{\rm GeV}$. Current experiments, with eV-to-keV thresholds, are in any case insensitive to the slow populations, whose kinetic energies are below $\sim10~{\rm eV}$ for $\mchi\lesssim0.3~{\rm GeV}$.

\item[5.] The large enhancement factor obtained above hold for the 2 benchmark dark disks we have considered. These correspond to thin dark disk with $h_{DD}$ thickness equal to 50~pc and 100~pc and density saturating the most recent Gaia bounds. Reducing their density by a factor larger than the enhancement factors above would obviously render the contributions of the slow populations sub-leading with respect to the halo contribution. Considering a thinner disk, typically with $h_{DD}$ below $\sim 20$~pc  would also make them sub-leading, as a result of both a smaller DM density at the Sun position and   a lower expected  velocity dispersion, suppressing both the trapping rate (exponentially) and the direct detection rate for realistic values of deposited energies. Also note that, a thick disk is not expected to lead to any observable signal because its contribution would be essentially contained already in the measured local DM density.

\end{itemize}

Slow populations could also leave other imprints, which we did not consider here. The first is an annual modulation. For the halo, the Earth's orbital velocity, $29.8~{\rm km\,s^{-1}}$, is a small perturbation on the mean DM speed in the lab, $\sim250~{\rm km\,s^{-1}}$, and the rate modulates by a few per cent~\cite{Freese:2012xd,Lee:2013xxa}. For the dark disk, the orbital velocity is comparable to the relative speed itself, i.e. the modulation is large and its phase is set by the Sun's peculiar motion with respect to the disk rather~\cite{Bruch:2008rx}. For benchmarks considered in this work, the mean inverse velocity $\langle v^{-1}\rangle_{\rm DD}$ varies by $\pm 32\%$ ($\pm 30\%$) neglecting solar focusing, which shifts the phase substantially over the year. For the trapped population, isotropic in the heliocentric frame in our model, the lab-frame speed distribution depends only on the velocity of the detector with respect to the Sun $|\mathbf w_{\rm lab}|$, which varies by only $\pm1.7\%$ over the orbit, so this population is essentially unmodulated. Gravitational focusing by the Sun, which shifts the phase of the halo modulation, is strongest for slow particles~\cite{Lee:2013wza}.  
Finally, slow DM is captured much more efficiently by the Earth, whose escape speed is $11.2~{\rm km\,s^{-1}}$~\cite{Gould:1987ir,Gould:1987ww}. DM scattered by the Sun onto bound orbits was proposed to form a Solar-System population that enhances both Earth capture and direct-detection signals~\cite{Damour:1998rh,Damour:1998vg}, a population later found to be strongly reduced by solar depletion and gravitational diffusion~\cite{Lundberg:2004dn,Peter:2009mi,Peter:2009mk,Peter:2009mm,Sivertsson:2012qj}. A dark disk likewise enhances Earth capture and the resulting neutrino flux from DM annihilation in the Earth~\cite{Bruch:2009rp,Choi:2013eda}.

There is interesting room for future work. On the theory side, the dark-disk-sourced trapped population deserves a dedicated orbit-integration treatment rather than the phase-space-conservation argument we have used, particularly once Jupiter and the other giant planets are included self-consistently. 
In addition,  the low-$\omega$ multiphonon response of ${\rm He^4}$ controls sensitivity to the slowest, most interesting part of this population. And because the trapped and halo components carry different kinematics, they should modulate differently over the year. Working out that differential modulation signature in detail could be a promising way for discriminating the different populations apart experimentally, and we leave it for future work.

\section*{Acknowledgments}
We thank Nicolas Esser and Peter Tinyakov for fruitful discussions. R.G. acknowledges support from grant number  ANRF/ECRG/2025/000418/PMS, and partial support by grant PID2023-151418NB-I00, funded by MICIU/AEI/10.13039/501100011033/ and by FEDER, UE.  The work of T.H. is supported by the Belgian IISN convention 4.4503.15 and by the Brussels Laboratory of the
Universe - BLU-ULB.

\bibliographystyle{unsrt}
\bibliography{biblio}

\appendix
\section{Dark disk dark matter}\label{app:dark_disk}

This appendix collects the theory and the numbers behind the dark disk models discussed in Sec.~\ref{subsec:dark_disk}. We overview their plausible formation process and properties in~\ref{app:dd_formation}. Current limits from \textit{Gaia}, kinematics and benchmark values used in the work and discussed in  \ref{app:dd_limits}. The Solar-System-bound population dark disk can source is quantified in~\ref{app:dd_trapped}.

\subsection{Formation and expected size}
\label{app:dd_formation}

\noindent\underline{\it Accreted dark disk:}
In collisionless CDM, massive satellites that fall in at low inclination are dragged towards the disk plane by dynamical friction and disrupt there. Their DM forms a {\it thick}, co-rotating disk, while their stars form part of the stellar thick disk~\cite{Read:2008fh,Read:2009iv}.  Simulations of accretion onto Milky Way analogues
tuned to the observed thick disk find that the quiet merger history of the Milky Way allows only $\rho_{\rm DD}/\rho_{\rm halo}\lesssim0.2$~\cite{Purcell:2009yp}. Fully hydrodynamical simulations find even less. The co-rotating component of the Eris simulation carries $9\%$ of the local DM density~\cite{Pillepich:2014jfa}.
In the APOSTLE simulations only one of 24 Milky Way analogues has a detectable DD, which raises the local DM density by $35\%$~\cite{Schaller:2016uot}. Chemodynamical data from the Gaia-ESO survey show no evidence for an accreted stellar disk~\cite{Ruchti2015}. Since the satellites that would build an accreted DD should also deposit stars, this disfavours a significant accreted DD, unless the accreted satellites were
very poor in stars. We therefore take $f_{\rm DD}\lesssim0.2$ for the
thick DD.\\

\noindent\underline{\it Dissipative dark disk:}
If a subdominant DM component has dissipative self-interactions, for example through a massless dark photon, it can cool and collapse into a thin disk like the baryons~\cite{Fan:2013tia,Fan:2013yva}. Its surface density and scale height depend on the dark-sector parameters, the cooling history and the heating by the baryonic disk. These are not entirely predicted. Even a small
cosmological fraction can produce a large local density if the disk is thin. Since the DD is much colder than the halo, its particles are slow relative to
the Sun. For this reason conventional, keV-threshold direct-detection experiments are insensitive to it~\cite{Fan:2013tia}.

Dynamical measurements constrain the pair $(\Sigma_{\rm DD},h_{\rm DD})$. The particle physics
enters only through whether the dark sector can cool efficiently enough to realize a given scale height. A recent Jeans analysis of \textit{Gaia} DR3 kinematics over kpc scales prefers a flattened DM distribution co-rotating with the disk over a spherical halo~\cite{gaiadr3dd:2026}. This result concerns the global geometry of the DM distribution rather than a thin DD near the Sun, and it awaits confirmation. We do not use it below.

Some of the properties of the dark disk can be understood by studying the vertical profile of stars. For a dark disk population that is isothermal and dispersion-supported in $z$, the vertical Jeans equation integrates to
\begin{equation}
  \rho_{\rm DD}(z)\,\sigma_z^2(z)=\int_z^\infty{\rm d}z'\,\rho_{\rm DD}(z')\,K_z(z'),
  \label{eq:dd_jeans}
\end{equation}
where $K_z=\partial\Phi/\partial z$ is the vertical force per unit mass. We
neglect the tilt term, which couples radial and vertical motions and is small
near the midplane. Two parts contribute to $K_z$,
\begin{itemize}
  \item The DD itself. For the profile of Eq.~\eqref{eq:dd_profile}, $K_z^{\rm DD}=2\pi G\Sigma_{\rm DD}\tanh(z/2h_{\rm DD})$.
  \item The background of stars, gas and halo DM. Near the plane, $K_z^{\rm bg}\simeq4\pi G\rho_{\rm bg}z$ with  $\rho_{\rm bg}=0.097~M_\odot\,{\rm pc^{-3}}$~\cite{McKee2015}. This is  valid as long as $h_{\rm DD}$ is small compared with the scale height of
        the background, $\gtrsim100$~pc.
\end{itemize}

With $u=z/2h_{\rm DD}$, the two integrals are elementary, and give Eq.~\eqref{eq:dark_disk_sigma}. At the midplane,
\begin{equation}
  \sigma_z^2(0)=2\pi G\Sigma_{\rm DD}h_{\rm DD}+16\pi G\rho_{\rm bg}h_{\rm DD}^2\ln2 ,
  \label{eq:dd_sigma0}
\end{equation}
which is the self-gravitating disk result derived in Ref.~\cite{Kramer:2016dqu} plus the background term. Numerically,
\begin{equation}
  \sigma_z(0)\simeq\left[\left(1.3~{\rm km\,s^{-1}}\right)^2
  \frac{\Sigma_{\rm DD}}{6~M_\odot\,{\rm pc^{-2}}}\,\frac{h_{\rm DD}}{10~{\rm pc}}
  +\left(1.2~{\rm km\,s^{-1}}\,\frac{h_{\rm DD}}{10~{\rm pc}}\right)^2\right]^{1/2}.
\end{equation}
The background term grows as $h_{\rm DD}^2$ and the self-gravity term as $\Sigma_{\rm DD}h_{\rm DD}$. At the \textit{Gaia} limits the two are equal for $h_{\rm DD}\simeq10$~pc, and above that the background dominates.

Strictly, Eq.~\eqref{eq:dark_disk_sigma} holds the sech$^2$ shape fixed, which is self-consistent only in the self-gravitating limit. For a non-self-gravitating isothermal tracer in a uniform background the exact profile is a Gaussian, $\rho\propto\exp(-z^2/2z_0^2)$ with $z_0=\sigma_z/(4\pi G\rho_{\rm bg})^{1/2}$. Matching its second moment, $z_0^2=\langle z^2\rangle=\pi^2h_{\rm DD}^2/3$, gives a dispersion $9\%$ larger than Eq.~\eqref{eq:dd_sigma0}. The sech$^2$ form is therefore adequate at the $10\%$ level, which is well below the other uncertainties.\\

\noindent\underline{\it Height of the Sun:}
The Sun lies at $z_\odot=20.8\pm0.3$~pc above the midplane~\cite{BennettBovy2019}. An independent estimate reports $17\pm5$~pc~\cite{KarimMamajek2017}. Nevertheless, the Sun is not at a fixed height. In the background potential it oscillates vertically with frequency $\nu=(4\pi G\rho_{\rm bg})^{1/2}=0.072~{\rm km\,s^{-1}\,pc^{-1}}$, i.e.\ with a period of $85$~Myr. With $u_{\odot,z}=7.25~{\rm km\,s^{-1}}$ and $z_\odot=20.8$~pc the amplitude is $(z_\odot^2+u_{\odot,z}^2/\nu^2)^{1/2}\simeq100$~pc.
The Sun crossed the midplane about $3$~Myr ago and is now near the density maximum of any thin DD. Averaged over the vertical orbit, a DD with $h_{\rm DD}=10$, $20$ and $50$~pc is within $|z|<2h_{\rm DD}$ of the Sun $13\%$, $25\%$ and $87\%$ of the time. The present DD density at the Sun is
therefore close to its maximum. This matters for the bound population if it does not reach a steady state within
$\sim40$~Myr.

\subsection{Observational limits}
\label{app:dd_limits}

\noindent\underline{\it Thin dark disk:}
All current limits on a thin DD use the vertical motion of stars to measure the vertical potential of the Galactic disk within a few hundred pc of the Sun. A DD is then constrained by values of surface density that is not accounted for by the baryons. The analyses differ in how tracers are modeled, see below.
\begin{itemize}
  \item Ref.~\cite{Schutz:2017tfp} (\textit{Gaia} DR1/TGAS) treats each tracer population as isothermal near the plane, so that its density follows $\nu(z)=\nu_0e^{-\Phi(z)/\sigma^2}$. It finds $\Sigma_{\rm DD}\lesssim6~M_\odot\,{\rm pc^{-2}}$ for $h_{\rm DD}=10$~pc.
  
  \item Ref.~\cite{Buch:2018qdr} (\textit{Gaia} DR2) builds the equilibrium  number density of the tracers from their measured vertical velocity  distribution in a time-independent potential. It excludes $\Sigma_{\rm DD}\simeq5$--$12~M_\odot\,{\rm pc^{-2}}$ for  $h_{\rm DD}\lesssim100$~pc at $95\%$ CL.
  
  \item Ref.~\cite{Widmark:2021gqx} (\textit{Gaia} EDR3) does not assume  equilibrium. It infers the potential from the winding of the vertical  phase-space spiral, a perturbation of the disk, and gives the most stringent limits: $\Sigma_{\rm DD}<4.1$, $\simeq5$ and  $5.6~M_\odot\,{\rm pc^{-2}}$ for $h_{\rm DD}=20$, $50$ and $100$~pc.
\end{itemize}

All three analyses describe DD by sech$^2$ profile given in
Eq.~\eqref{eq:dd_profile}, or an equivalent, and use only its gravitational effect. None of them makes an assumption about the DD velocity distribution, so the Maxwellian and epicyclic model, this is an additional assumption of this work.
The uncertainty of the limits is dominated by the model of the baryonic disk~\cite{Widmark:2021gqx}. Departures from equilibrium, such as those traced by the phase-space spiral, are a further systematic for the equilibrium analyses.\\

\noindent\underline{\it Thick dark disk:}
A DD with $h_{\rm DD}\gtrsim300$~pc cannot be distinguished from the halo with local vertical dynamics. It is part of the measured local DM density, $\rho_{\rm DM}=0.0085\pm0.0039~M_\odot\,{\rm pc^{-3}}=0.32\pm0.15~{\rm GeV\,cm^{-3}}$ from the same EDR3 analysis~\cite{Widmark:2021gqx}, or $0.44\pm0.13~{\rm GeV\,cm^{-3}}$ from Gaia DR3 vertical Jeans modelling~\cite{Soding2025}. Its abundance is constrained only indirectly, by simulations and by the absence of an accreted stellar disk.

%%%%%
\subsubsection{In-plane kinematics}
\label{app:dd_kinematics}

\noindent\underline{\it Epicyclic ratio:}
For orbits close to circular in the plane, the radial and azimuthal oscillations are coupled at the epicyclic frequency $\kappa$~\cite{BinneyTremaine2008}, and
\begin{equation}
  \frac{\sigma_\phi^2}{\sigma_R^2}=\frac{\kappa^2}{4\Omega^2}=\frac{-B}{A-B},
  \label{eq:dd_epicycle}
\end{equation}
with $A$ and $B$ the Oort constants. For $A=15.3$ and $B=-11.9~{\rm km\,s^{-1}\,kpc^{-1}}$~\cite{Bovy2017}, $\sigma_\phi/\sigma_R=0.66$. A flat rotation curve, $A=-B$, gives $1/\sqrt2=0.71$.  The relation requires the epicycle amplitude to be small compared with the scale on which the rotation curve changes, i.e.\ $\sigma_R\ll u_{\rm circ}$, and vertical excursions small enough that the rotation does not depend on height. Both hold for a thin DD. They fail for a thick DD, whose particles reach $|z|\sim1$~kpc, and for that case we take the measured dispersions of the
stellar thick disk instead.\\

\noindent\underline{\it Asymmetric drift:}
A population with random motions rotates more slowly than the circular velocity, because part of its radial support comes from pressure. The radial
Jeans equation gives~\cite{BinneyTremaine2008}
\begin{equation}
  v_{\rm lag}\simeq\frac{\sigma_R^2}{2u_{\rm circ}}
  \left[\frac{\sigma_\phi^2}{\sigma_R^2}-\frac{\partial\ln(\rho\sigma_R^2)}{\partial\ln R} -1 \right].
\end{equation}
Empirically, the stellar disk follows $v_{\rm lag}=S^2/k$ with $S^2=\sigma_R^2+\sigma_\phi^2+\sigma_z^2$ and $k\simeq80~{\rm km\,s^{-1}}$~\cite{DehnenBinney1998}. For the thin-DD benchmarks this gives $v_{\rm lag}=0.3$--$14~{\rm km\,s^{-1}}$ (Table~\ref{tab:dark_disk_df}). The thick-disk value, $40$--$50~{\rm km\,s^{-1}}$~\cite{Read:2009iv,Bruch:2008rx}, reflects both the larger dispersions and the decrease of rotation with height.\\

\noindent\underline{\it Anisotropy and heating:}
After a dissipative collapse the DD is cold in all directions, and there is no reason for strong anisotropy, i.e. $\sigma_R\simeq\sigma_z$. The DD particles
are then heated by the same mechanisms that heat the stars, namely spiral arms, giant molecular clouds and the bar, if they interact only gravitationally with the baryons. In the stellar thin disk this heating produces
$\sigma_R\simeq2\sigma_z$ after a few Gyr~\cite{DehnenBinney1998}. Since the heating also raises $\sigma_z$, a heated DD would have a larger $h_{\rm DD}$ for fixed $\Sigma_{\rm DD}$. Our two choices, $\sigma_R=\sigma_z$ and $2\sigma_z$, envelope these cases.\\

\noindent\underline{\it Circular orbits:}
The simplest model, all DD particles on circular orbits in the plane, corresponds to $\sigma_R=\sigma_\phi=0$ and $v_{\rm lag}=0$. It reproduces the mean flow of a cold DD, and with it the inverse-speed moments relevant for scattering, which are dominated by the relative velocity of the Sun (Table~\ref{tab:dark_disk_df}). It cannot describe the bound population, however. In this limit the DD velocity distribution at the Sun is a $\delta$-function at $-\mathbf v_\odot$, which is $18~{\rm km\,s^{-1}}$ away from the Sun's velocity, so $f_0^{\rm DD}=0$. This is why we keep finite in-plane dispersions.\\

\noindent\underline{\it Gravitational focusing:} For a cold DD the speed relative to the Sun, $\simeq18$--$30~{\rm km\,s^{-1}}$, is below the escape speed from the Sun at 1~AU, $42~{\rm km\,s^{-1}}$, so unbound DD particles are strongly focused. As discussed in Sec.~\ref{subsec:dark_disk}, we neglect this effect. Including it would increase the DD density at the Earth by $\mathcal{O}(1)$ and the DD contribution to the rates by about $20\%$. Our DD results are therefore conservative. In addition, it would modify the DD velocity distribution and its annual modulation, a quantitative treatment is left to future work.\\

As mentioned above, the DD density is not predicted precisely, so we bracket it. Table~\ref{tab:dd_bench_summary}
summarizes the cases. The largest values are upper limits that saturate the \textit{Gaia} bounds, not preferred values.

\begin{table}[h]
\centering
\begin{tabular}{l c c c l}
Case & $h_{\rm DD}$ [pc] & $f_{\rm DD}$ & $(\rho_{\rm MW}+\rho_{\rm DD})/\rho_{\rm MW}$ & comment \\
\hline
accreted, thick       & $\sim10^3$ & $0.2$ & $1.2$ & conservative \\
thin, Gaia-saturating & $50$       & $1.9$ & $2.9$ & baseline \\
thin, Gaia-saturating & $20$       & $3.2$ & $4.2$ & maximal; no trapped component \\
thin, $\Sigma_{\rm DD}=5$--$6~M_\odot\,{\rm pc^{-2}}$ & $10$ & $4.0$--$4.8$ & $5.0$--$5.8$ & extreme \\
\hline
\end{tabular}
\caption{\justifying DD benchmarks. $f_{\text{DD}}$ is evaluated at
$z_\odot=20.8$~pc with $\rho_{\rm MW}=0.47~{\rm GeV\,cm^{-3}}$. For
$h_{\rm DD}=10$~pc we use the EDR3 limit for $h_{\rm DD}\leq50$~pc and the
DR1 limit~\cite{Schutz:2017tfp}.}
\label{tab:dd_bench_summary}
\end{table}

%%%%%%%%%%%%%%%%%%%%%%%%

\subsection{Solar-System-bound population sourced by the dark disk}
\label{app:dd_trapped}

The Galactic tidal field continuously injects ambient particles onto weakly
bound heliocentric orbits and strips them again~\cite{Penarrubia:2022fyt}. In
steady state the bound particles form a density spike
$\rho_{\rm tr}\propto r^{-3/2}$ with dispersion $\sigma_{\rm tr}\propto r^{-1/2}$.
For the SHM, Ref.~\cite{Penarrubia:2022fyt} estimates a bound DM mass of
$\sim10^{-13}M_\odot$ within $0.1$~pc, neglecting planets and Galactic
substructure.

\noindent\underline{\it Liouville estimate:}
Capture by collisionless dynamics cannot raise the phase-space density.
Filling the bound region at radius $r$, $w<w_{\rm esc}(r)=(2GM_\odot/r)^{1/2}$,
to the phase-space density of the parent at the Sun's velocity, $f_0$, gives
the upper bound
\begin{equation}
  \delta(r)\equiv\frac{\rho_{\rm tr}(r)}{\rho_{\rm parent}}
  =\frac{4\pi}{3}\,w_{\rm esc}^3(r)\,\frac{f_0}{n_{\rm parent}}
  \equiv\left(\frac{r_\epsilon}{r}\right)^{3/2},
  \label{eq:dd_delta}
\end{equation}
which reproduces the $r^{-3/2}$ spike. For the DD, $f_0=f_0^{\rm DD}$ of
Eq.~\eqref{eq:f0_DD}. For an isotropic Maxwellian parent with one-dimensional
dispersion $\sigma$ that moves at $V_{\rm rel}$ relative to the Sun,
\begin{equation}
  r_\epsilon=\left(\frac{4}{3\sqrt\pi}\right)^{2/3}
  \exp\!\left(-\frac{V_{\rm rel}^2}{3\sigma^2}\right)\frac{GM_\odot}{\sigma^2}
  =0.827\,\exp\!\left(-\frac{V_{\rm rel}^2}{3\sigma^2}\right)\frac{GM_\odot}{\sigma^2},
  \label{eq:dd_repsilon}
\end{equation}
which is Eq.~\eqref{eq:repsilon_main}. Ref.~\cite{Penarrubia:2022fyt} quotes the thermal critical radius as $r_\epsilon\simeq0.8\exp[-V_{\rm rel}^2/(2\sigma^2)]\,GM_\odot/\sigma^2$, the inner radius above which the $r^{-3/2}$ spike agrees with $N$-body experiments. The two expressions have the same structure but differ in definition. Eq.~\eqref{eq:dd_repsilon} is the radius at which the Liouville bound reaches the parent density, $\delta(r_\epsilon)=1$; the exponent
$-V_{\rm rel}^2/3\sigma^2$ is $\frac23$ of the Maxwellian exponent, because $\delta\propto r_\epsilon^{3/2}$. The two agree for $V_{\rm rel}=0$ and differ by a factor $0.97\exp(-V_{\rm rel}^2/6\sigma^2)\simeq0.7$ for the halo. We use Eq.~\eqref{eq:dd_repsilon} throughout, because it fixes the normalization of the spike.

For an anisotropic DD, Eq.~\eqref{eq:dd_repsilon} is replaced by
Eqs.~\eqref{eq:f0_DD} and~\eqref{eq:dd_delta}. The trapped density depends on
the parent through
\begin{equation}
  \frac{\rho_{\rm tr}^{\rm DD}}{\rho_{\rm tr}^{\rm MW}}
  =f_{\text{DD}}\,\frac{\delta_{\rm DD}}{\delta_{\rm MW}}
  =f_{\text{DD}}\left(\frac{r_{\epsilon,{\rm DD}}}{r_{\epsilon,{\rm MW}}}\right)^{3/2},
  \label{eq:trap_enhancement}
\end{equation}
so it is enhanced both by the density and by the larger phase-space density at
low relative velocity. Table~\ref{tab:dark_disk} gives the numbers. For the
halo, $\delta_{\rm MW}(1\,{\rm AU})=1.9\times10^{-3}$,
$r_{\epsilon,{\rm MW}}=0.015$~AU and
$\rho_{\rm tr}^{\rm MW}(1\,{\rm AU})\simeq9\times10^{-4}~{\rm GeV\,cm^{-3}}$.\\

The bound density ranges over ten orders of magnitude between the benchmarks.
It is negligible for $h_{\rm DD}\lesssim20$~pc with an isotropic DD, where the
Sun moves through the DD at $V_{\rm rel}\simeq6\sigma$. It reaches
$0.1$--$2~{\rm GeV\,cm^{-3}}$ for $h_{\rm DD}\gtrsim50$~pc, where
$V_{\rm rel}\simeq1.5$--$3\sigma$. These values are Liouville upper bounds,
reached only if all bound orbits through 1~AU are populated at $f_0^{\rm DD}$.
Whether they are depends on Solar-System dynamics (Appendix~\ref{app:jupiter}).

\section{Effect of Jupiter on the trapped population}\label{app:jupiter}

The phase-space treatment of Sec.~\ref{sec:solar_system_trapped_dm} includes only the Sun and the Galactic field. 
Here we estimate how Jupiter, by far the most massive planet, perturbs or modifies the trapped population at the Earth. We first show that Jupiter reshuffles the orbits that reach it on Myr timescales. We then argue that this reshuffling does not lower the phase-space density on these orbits. We then identify the part of the population at the Earth that depends on the steady-state assumption of Eq.~\eqref{eq:trapped_phase_space_constant}. We use $M_\odot/M_J=1047.6$, $a_J=5.20$~AU, and Jupiter's heliocentric speed $v_J=(GM_\odot/a_J)^{1/2}=13.1~{\rm km\,s^{-1}}$.\\

We treat Jupiter as a massive body moving through the trapped DM distributions. The Chandrasekhar dynamical friction force on it is~\cite{BinneyTremaine2008}
\begin{equation}
  F_{\rm DF}\simeq 4\pi G^2M_J^2\,\rho_{\rm tr}(a_J)\,\frac{\ln\Lambda}{v_J^2}\,{\cal F},
  \label{eq:jup_DF}
\end{equation}
where ${\cal F}$ is the fraction of background particles slower than Jupiter in a frame in which the background is isotropic. 
For a Maxwellian background ${\cal F}={\rm erf}(X)-2Xe^{-X^2}/\sqrt\pi$ with $X=v_J/\sqrt2\sigma$. The trapped population is not Maxwellian. Its phase-space density is uniform inside the sphere $w<w_{\rm esc}(a_J)=\sqrt2\,v_J$ in the heliocentric frame [Eq.~\eqref{eq:trapped_phase_space_constant}], so that
\begin{equation}
  {\cal F}=\left(\frac{v_J}{w_{\rm esc}(a_J)}\right)^3=2^{-3/2}\simeq0.35 .
\end{equation}
The Coulomb logarithm is $\ln\Lambda=\ln(b_{\max}/b_{90})$, with $b_{90}=GM_J/v_J^2=a_J\,M_J/M_\odot$. Taking $b_{\max}$  $r_{\rm Hill}=a_J(M_J/3M_\odot)^{1/3}\simeq0.36$~AU, and $a_J$ gives $\ln\Lambda\simeq4.3$-$7.0$.

The instantaneous power transferred from Jupiter to the trapped population is $P_J=F_{\rm DF}v_J$. To get a condition we compare it with the binding energy of the trapped matter inside Jupiter's orbit.
For a uniform phase-space density the mean energy per unit mass at radius $r$ is $\langle w^2/2\rangle-GM_\odot/r=\tfrac{3}{10}w_{\rm esc}^2(r)-GM_\odot/r=-\tfrac25\,GM_\odot/r$. With $\rho_{\rm tr}(r)=\rho_{\rm tr}(a_J)\,(r/a_J)^{-3/2}$, see eq.~\eqref{eq:density_spike},
\begin{equation}
  E_{\rm tr}(<a_J)=\int_0^{a_J}{\rm d}r\,4\pi r^2\rho_{\rm tr}(r)\,\frac{2GM_\odot}{5r}
  =\frac{16\pi}{5}\,GM_\odot\,\rho_{\rm tr}(a_J)\,a_J^2~.
\end{equation}
Using this ratio we can define a heating time,
\begin{equation}
  t_{J,{\rm heat}}\equiv\frac{E_{\rm tr}(<a_J)}{P_J}
  =\frac45\left(\frac{M_\odot}{M_J}\right)^2\frac{\Omega_J^{-1}}{\ln\Lambda\,{\cal F}}
  \simeq(0.7\text{--}1.1)\times10^6~{\rm yr}~.
  \label{eq:jup_theat}
\end{equation}
We have used $v_J^2=GM_\odot/a_J$ and $\Omega_J^{-1}=P_J^{\rm orb}/2\pi=1.89$~yr. The density normalization cancels, so Eq.~\eqref{eq:jup_theat} applies equally to the population trapped from the halo and to the one trapped from the dark disk.

Another estimate can be obtained by considering the orbital energy of a single particle. A particle whose orbit reaches Jupiter's distance receives at each passage a kick in its inverse semi-major axis $x\equiv1/a$ of order
\begin{equation}
  \Delta x\sim\frac{M_J}{M_\odot}\,\frac{1}{a_J}\simeq2\times10^{-4}~{\rm AU^{-1}}.
  \label{eq:jup_kick}
\end{equation}
After $(x/\Delta x)^2$ passages its energy has changed by order unity, which takes
\begin{equation}
  t_{\rm diff}(a)\simeq\left(\frac{x}{\Delta x}\right)^2P^{\rm orb}(a)
  \simeq30~{\rm Myr}\left(\frac{a}{1~{\rm AU}}\right)^{-1/2},
  \qquad a\lesssim5\times10^3~{\rm AU}~,
  \label{eq:jup_tdiff}
\end{equation}
and about one orbital period for more weakly bound orbits. This gives $18$~Myr at $a=2.6$~AU, $3$~Myr at $100$~AU and $\simeq1$~Myr for $a=10^3$--$10^4$~AU. Both estimates show that Jupiter reshuffles the orbits that reach it on $1$--$20$~Myr, far shorter than the age of the Solar System and than the time on which the 
Galactic tide changes orbits with $a\lesssim10^3$~AU. \\

At $r_{\rm lab}=1$~AU, a particle with heliocentric speed $w$ moving at an angle $\psi$ to the radial direction has
\begin{equation}
  a=\frac{r_{\rm lab}}{2\left(1-w^2/w_{\rm esc}^2\right)},\qquad
  1-e^2=\frac{r_{\rm lab}^2\,w^2\sin^2\psi}{GM_\odot\,a},
\end{equation}
with $w_{\rm esc}\equiv w_{\rm esc}(r_{\rm lab})=42.1~{\rm km\,s^{-1}}$. Its orbit reaches Jupiter if the aphelion $Q=a(1+e)\geq a_J$. Therefore, a necessary condition, saturated by radial orbits, is $a>a_J/2$, or equivalently, 
\begin{equation}
  \frac{w}{w_{\rm esc}}>\left(1-\frac{r_{\rm lab}}{a_J}\right)^{1/2}\simeq0.90,
\end{equation}
i.e.\ $w\gtrsim38~{\rm km\,s^{-1}}$. For the uniform distribution of Eq.~\eqref{eq:trapped_phase_space_constant} this condition selects $27\%$ of the trapped particles. 
Imposing $Q\geq a_J$ for all directions $\psi$ gives the fraction of Jupiter-crossing orbits,
\begin{equation}
  f_J\equiv\frac{n_{\rm tr}(Q\geq a_J)}{n_{\rm tr}}\simeq0.25~.
  \label{eq:jup_fJ}
\end{equation}
For comparison, $14\%$ of the orbits reach Saturn and only $0.7\%$ pass inside the Sun. 
The Jupiter-crossing particles are the fastest trapped particles, in the detector frame, including the Earth's orbital motion, $\langle v^{-1}\rangle^{-1}=41~{\rm km\,s^{-1}}$ for them and $32~{\rm km\,s^{-1}}$ for the rest. They therefore carry a smaller share of the inverse-speed integral than of the density,
\begin{equation}
  s_J\equiv\frac{\langle v^{-1}\rangle_{\rm tr}\big|_{Q\geq a_J}}{\langle v^{-1}\rangle_{\rm tr}}\simeq0.20~.
\end{equation}

\subsection{Phase-space density of Jupiter-crossing orbits}

Equation~\eqref{eq:jup_theat} measures how fast Jupiter would heat a closed population. The trapped population is not closed (it is quasi-static), however, and the heating estimate can in principle overstate depletion. 
Jupiter's field is time dependent but Hamiltonian, so the phase-space density is conserved along every trajectory. Jupiter cannot lower $f$; it can only exchange particles between orbits. Jupiter-crossing bound orbits are connected by scattering to unbound orbits, and a kick $\Delta x$ can bind a particle only if its speed at infinity satisfies $v_\infty^2\lesssim GM_\odot\Delta x$, i.e.\ $v_\infty\lesssim0.4~{\rm km\,s^{-1}}$. 
The phase-space density of these unbound particles is that of the parent population at the Sun's velocity, $f_0$ of Eq.~\eqref{f0value} for the halo, and $f_0^{\rm DD}$ of Eq.~\eqref{eq:f0_DD} for the dark disk, whose dispersion is much larger than $0.4~{\rm km\,s^{-1}}$. Capture and ejection by Jupiter then balance, and the phase-space density on Jupiter-crossing orbits is driven to the same value $f_0$ assumed in Sec.~\ref{sec:solar_system_trapped_dm}. 
This is the argument of Edsj\"o and Peter~\cite{Edsjo:2010bm}. They confirmed that this detailed balance holds, and showed that neglecting ejection overestimates the bound density by orders of magnitude~\cite{Xu:2008ep,Khriplovich:2010hn}. Peter's simulations of a Sun-Jupiter system~\cite{Peter:2009qj} found that the detailed-balance distribution reproduces the simulated one at low speeds but not at high speeds, where the assumption of a single relaxation timescale fails.

Jupiter therefore does not remove the Jupiter-crossing fraction $f_J$ of the trapped population. Rather, it maintains it at the phase-space density of the parent, independently of the tidal mechanism. 
If only these orbits were populated, the population trapped from the halo would carry $f_J\,\delta_\chi(1\,{\rm AU})\simeq5\times10^{-4}$ of the halo density and $\simeq0.3\%$ of the halo event rate at large $\mchi$. This is consistent with Peter's conclusion that gravitationally captured DM contributes negligibly to direct-detection rates~\cite{Peter:2009qj}.\\

Now consider the  remaining $1-f_J\simeq75\%$ of the trapped particles at the Earth which are on orbits with $Q<a_J$. These orbits are essentially decoupled from Jupiter. In the circular restricted three-body problem the Tisserand parameter with respect to Jupiter is conserved, which keeps the aphelion of a Jupiter-crossing orbit close to or beyond $a_J$. Jupiter alone therefore cannot transfer particles onto orbits well inside its own; this requires the inner planets or secular resonances. They are also decoupled from the Galactic tide, which acts on orbits with $a\gtrsim10^3$~AU. Such orbits occupy only $7\times10^{-4}$ of the bound velocity sphere at 1~AU. Whether the orbits with $Q<a_J$ are filled to $f_0$, as assumed in Eq.~\eqref{eq:trapped_phase_space_constant}, therefore depends on slower transport, such as scattering by Venus and the Earth~\cite{Lundberg:2004dn}, and on losses, such as the solar depletion found in Ref.~\cite{Lundberg:2004dn}. We parametrize this uncertainty by a factor $\epsilon\in[0,1]$ of the orbits with $Q<a_J$. Therefore, 
\begin{equation}
  \rho_{\rm lab}^{\rm tr}=\rho_{\rm lab}^{\rm tr,0}\big[f_J+(1-f_J)\,\epsilon\big],
  \qquad
  \langle v^{-1}\rangle_{\rm tr}=\langle v^{-1}\rangle_{\rm tr}^{0}\big[s_J+(1-s_J)\,\epsilon\big],
  \label{eq:jup_filling}
\end{equation}
where the superscript $0$ denotes the uniform steady state used in the main text ($\epsilon=1$). In the high-mass limit the rate of each trapped component scales with the second bracket. 
For $\epsilon=0$ the plateau value of the gain decreases from $4.84$ to $3.94$ for $f_{\text{DD}}=0.3$, and from $11.5$ to $5.3$ for the saturating high-disk case. Without any trapped population it would be $3.71$. The contribution of the ambient dark disk is not affected. The trapped dark-disk contribution will be affected, and is therefore the part of our results that depends on $\epsilon$.\\

Note that these estimates bracket the effect of the planets but do not quantitatively determine it. Fixing $\epsilon$ requires following test particles injected from the halo and from the dark disk, with their full phase-space distributions, in the combined field of the Galactic tide, the Sun, Jupiter, Saturn and the inner planets, over the age of the Solar System. Such simulations would combine the tidal capture studied in Ref.~\cite{Penarrubia:2022fyt} with the planetary scattering and solar-capture studies of Refs.~\cite{Damour:1998vg,Lundberg:2004dn,Peter:2009mi,Peter:2009qj}. They would also determine the anisotropy and time dependence of the trapped distribution at the Earth.  It is interesting that
Jupiter crossing and non-crossing orbits have different velocity structure, which would show up in the annual modulation. We leave this to future work.

\end{document}